\documentclass[aps,prx,10pt,twocolumn,superscriptaddress,nofootinbib,floatfix]{revtex4-2}
\usepackage{amsmath,amsthm,mathtools}
\usepackage[T1]{fontenc}
\usepackage{lmodern}
\usepackage{amssymb}
\usepackage{graphicx}
\usepackage{booktabs}
\usepackage[hidelinks]{hyperref}
\usepackage{enumitem}
\usepackage{placeins}
\newcommand{\ket}[1]{|#1\rangle}
\newcommand{\bra}[1]{\langle #1|}
\newcommand{\e}{\mathrm{e}}
\newcommand{\ii}{\mathrm{i}}
\newcommand{\dd}{\delta}
\newcommand{\one}{\mathbf 1}
\newcommand{\id}{\mathbb{I}}
\newcommand{\Jc}{\mathsf{J}}

\begin{document}

\title{Programmable multiports from fractional revival on spin junctions}

\author{Lucía Morey}
\affiliation{Centre de recherches mathématiques, Université de Montréal, Montréal (Québec) H3C 3J7, Canada}
\author{Rafael I. Nepomechie}
\affiliation{Department of Physics, University of Miami, Coral Gables, Florida 33124, USA}
\author{Christino Tamon}
\affiliation{Department of Computer Science, Clarkson University, Potsdam, New York 13699, USA}
\author{Luc Vinet}
\affiliation{Centre de recherches mathématiques, Université de Montréal, Montréal (Québec) H3C 3J7, Canada}
\affiliation{Département de physique, Université de Montréal, Montréal (Québec) H3C 3J7, Canada}

\date{\today}

\begin{abstract}
Permanently coupled spin networks offer a natural means of processing quantum information across distant qubits through their free evolution. We study junctions formed by connecting $m$ identical XX chains to a common hub. An excitation initially localized at any end revives on the ends if and only if two effective chains, corresponding to an arm and its extension by the hub, exhibit simultaneous periodicity, up to individual phases. We solve the associated inverse spectral problem in closed form using Hahn polynomials. At each revival, the junction implements a permutation-invariant quantum multiport. Interleaving revivals with local phase gates makes this multiport fully programmable: for $m\geq3$, any unitary transformation in the single-excitation subspace of the ends can be implemented, provided the revival operator is not proportional to the identity. A single revival can generate a balanced W state only for $m\leq4$. This limitation transcends the junction architecture, following from symmetry and unitarity in any network whose symmetry group acts two-transitively on the target sites. Local phase gates overcome this bound, enabling the generation of balanced W states from any end in the minimum number of revival periods, as well as perfect routing between arbitrary ends, a beam splitter of adjustable ratio between any two ends of a four-arm junction, and first-order cancellation of timing errors. For a junction with three arms of two sites each, we predict a W-state preparation time of $50$\,ns with a maximum coupling strength of $2\pi\times10$\,MHz, and obtain numerically a mean fidelity of $0.977$ under $5\%$ static disorder.
\end{abstract}

\maketitle

\section{Introduction}\label{sec:intro}
The W state of $m$ qubits, denoted by $\mathrm W_m$, is the coherent superposition with equal amplitudes of the $m$ computational basis states containing exactly one excitation \cite{DVC2000}. It is a valuable resource for distributed quantum information processing, with applications ranging from leader election \cite{DP2006} to the anonymous transmission of quantum messages \cite{LMW2018}. An appealing way to prepare such a state is to exploit the natural dynamics of a network of connected qubits. By suitably engineering the couplings, an initially localized excitation can be made to spread with amplitudes of equal modulus over prescribed target qubits at a given time. A single step of free evolution can thus replace a sequence of two-qubit gates. This approach has been demonstrated on superconducting processors: with three equally coupled qubits \cite{Neeley2010}, on the four corner qubits of a $3\times3$ grid \cite{Wang2026}, and on chains of up to seven qubits and a $3\times2$ lattice \cite{Romeiro2026}. Our interest here is in the generation of W states among spatially separated qubits, using intermediate qubits to spread the excitation without retaining any population at the preparation time.

This protocol builds on the theory of perfect state transfer (PST) in spin networks, where suitably engineered permanent couplings allow quantum states to be transferred between distant sites without external control \cite{Bose2007,Christandl2004,Albanese2004,Kay2010}. In XX spin chains, the design of such couplings amounts to an inverse spectral problem for which the theory of orthogonal polynomials can provide a powerful framework: the recurrence coefficients determine the couplings and local fields, and families such as the Krawtchouk, dual Hahn, para-Krawtchouk and dual $-1$ Hahn polynomials yield explicit analytic models \cite{Albanese2004,VZ2012how,VZ2012para,VZ2012dm1H}. PST has also been demonstrated experimentally in arrays of optical waveguides \cite{PerezLeija2013,Chapman2016}. Closely related to PST is the phenomenon of fractional revival (FR), whereby an excitation initially localized at one end of a chain evolves into a superposition supported on both ends, giving rise to a Bell state when the revival is balanced \cite{GVZ2016,Banchi2015}. Wang \emph{et al.}\ recently demonstrated the preparation of such a Bell state at the ends of a five-qubit chain \cite{Wang2026}. Their ``zig-zag'' chain is an instance of the dual $-1$ Hahn chain \cite{VZ2012dm1H}, while their ``dome'' chains \cite{Wang2025} correspond to dual Hahn chains \cite{Albanese2004,companion}. The two-dimensional networks considered in these experiments, as well as in Ref.~\cite{Romeiro2026}, are Cartesian products of chains. Their dynamics inherit the transfer and revival properties of the constituent chains, thereby restricting the support of the resulting W states to Cartesian products of their respective target sites.

Various strategies have been proposed to extend fractional revival beyond two target sites. Kay investigated the engineering of chains in which a localized excitation evolves into a prescribed superposition with real amplitudes, achieving exact preparation in certain cases and arbitrary accuracy in general. He also raised the question of which uniformly coupled networks, beyond stars of single spins, can generate W states \cite{Kay2017gen,Kay2017fr}.  An initially localized excitation can also be transformed into an arbitrary single-excitation state by adding auxiliary sites to the network and applying local control pulses at prescribed times \cite{MK2019}. A particularly elegant construction, due to D'Amico, Lovett and Spiller \cite{DLS2007}, consists in splitting a Krawtchouk chain into $p$ identical branches and rescaling the couplings at the branching point by a factor of $1/\sqrt p$. The dynamics are confined to the sector symmetric under permutations of the branches, where the effective Hamiltonian reduces to that of the original chain \cite{Christandl2005}. Perfect state transfer along this effective chain then produces a W state on the $p$ ends. The construction, however, relies on an input site that is distinguished from the output sites by the architecture itself. Related questions arise in the theory of continuous-time quantum walks, where the simultaneous revival of walks initiated at any of the target vertices is referred to as fractional revival on a set of vertices \cite{Chan2019,Chan2020}. The stronger requirement that a walk initiated at any vertex spread uniformly over the entire graph at a common time is known as instantaneous uniform mixing \cite{MooreRussell2002}. This phenomenon is rather exceptional \cite{Ahmadi2003,Carlson2007,Mullin2013,GMR2017,GodsilZhan2017,Chan2020CHM}, and the preparation of W states is one of the motivations for its study \cite{Levine2026}.

Rather than preparing a W state from a designated input site, we
seek a collective operation among distant qubits that can serve
interchangeably as inputs and outputs, without reconfiguring the
network. To this end, we consider junctions formed by connecting
$m$ identical XX chains to a common hub. We ask under what conditions an excitation initially
localized at any end revives exclusively on the end sites, with all
intermediate spins returning to their ground states. At each such
revival, the junction implements a unitary multiport invariant under
all permutations of its terminals. The return of the intermediate
spins to their ground states allows successive revivals to be
interleaved with local operations on the end qubits, thereby opening
the way to programmable quantum dynamics. Our main results are as
follows.

\begin{enumerate}[label=(\roman*),leftmargin=2em,itemsep=2pt]

\item \emph{Revival criterion.}
Symmetry reduces the revival problem to the simultaneous periodicity
of two effective chains, corresponding to an arm and its extension
by the hub. Hahn polynomials with negative parameters provide
closed-form solutions to the associated inverse spectral problem
for arbitrary arm lengths and any number $m$ of arms
(Secs.~\ref{sec:junctions} and \ref{sec:hahn}).
A second exactly solvable family of junctions, without a hub, is
also obtained (Sec.~\ref{sec:nohub}).

\item \emph{Programmable multiport.}
Local phase gates interleaved with revivals make the junction
universal without any modification of its couplings. For $m\ge3$,
provided the revival operator is not proportional to the identity,
any unitary transformation in the single-excitation subspace of
the end qubits can be implemented using forward evolution alone,
with a uniform upper bound on the number of periods required.
At least $m$ periods are needed in general, while $m+1$ sufficed
for all Haar-random unitaries tested numerically for $m\le5$.
This universality result extends to any network implementing the
same symmetric multiport on its target qubits
(Sec.~\ref{sec:gates}).

\item \emph{One-period bound.}
A balanced W state can be generated from any end in a single period
only for $m\le4$. This fundamental limitation follows from symmetry
and unitarity and holds more generally for any network whose
symmetry group acts two-transitively on the target qubits.
The bound can be circumvented by coupling one arm more strongly
to the hub: a W state $\mathrm W_m$ can then be generated in a single
period for any $m$, albeit from the distinguished arm only.
For a particular choice of couplings, this construction recovers
the branched chain of Ref.~\cite{DLS2007}
(Sec.~\ref{sec:bound}).

\item \emph{Optimal W-state generation.}
Interleaving revivals with local phase gates overcomes the
one-period bound while preserving the symmetry of the junction.
The minimum number of periods required to generate a W state
from any end coincides with the query complexity of an exact
quantum search for a single marked item among $m$ candidates
\cite{Long2001,DH2009}. Hahn junctions attain this
bound for every $m$. The resulting dynamics on the end qubits
can be viewed as an alternating quantum walk on the complete
graph $K_m$
\cite{MarshWang2021,MarshWangPRA2021,WangJiangLi2025},
and the bound holds for all such walks, irrespective of the
evolution times and phases employed. This result is the subject
of the companion Letter \cite{Letter}; we present here its
derivation and elucidate its connection with quantum signal
processing (Sec.~\ref{sec:wseveral}).

\item \emph{Routing and selective multiports.}
By applying identical phase gates to two selected end qubits
after each revival, an excitation can be transferred exactly
from one to the other. With the junction chosen to satisfy
a phase-matching condition, this transfer is achieved in
$\lceil\pi/(2\arcsin\sqrt{2/m})\rceil$ periods.
Numerical investigations indicate that this number is optimal
for $m\le16$.
More generally, identical phase gates applied to a subset
of the end qubits can decouple this subset from the other
ends and make the junction act on it as a symmetric multiport.
On the four-arm junction that generates a $\mathrm W_4$ state
in one period, two periods then act as a beam splitter of
adjustable ratio between any two ends, and generate a Bell
pair in particular. Four periods give every unitary
transformation of two chosen ends, the other two being left
unchanged, and hence an explicit synthesis of every
transformation of the four ends (Sec.~\ref{sec:routing}).

\item \emph{Robustness.}
Local phase gates also provide a means of protecting the
multiport against timing imperfections. Suitably chosen gates
applied to the end qubits between two successive revival periods
cancel to first order the effect of a timing error common to
both periods, independently of the initial state in the
single-excitation subspace of the end qubits
(Sec.~\ref{sec:exp}).

\end{enumerate}

The paper is organized as follows.
Section~\ref{sec:junctions} establishes the revival criterion
and characterizes the resulting multiport.
Section~\ref{sec:gates} shows how phase gates interleaved with
revivals confer universality on the multiport and examines
the number of periods required.
Section~\ref{sec:bound} derives the one-period bound $m\leq4$
from symmetry and unitarity and explores its implications
for other network architectures.
Explicit constructions of Hahn junctions and hubless junctions
are presented in Secs.~\ref{sec:hahn} and \ref{sec:nohub},
respectively.
Section~\ref{sec:wseveral} addresses optimal W-state generation
and establishes the connection with quantum signal processing,
while Sec.~\ref{sec:routing} develops protocols for perfect
routing between end qubits and for multiports acting
on chosen subsets of them.
Section~\ref{sec:exp} discusses implementation times, physical
resources, the realization of phase gates, robustness, and
the extension to two excitations.
The appendices provide the block decomposition of the Hamiltonian,
the proof of universality, further details on the network
architectures of Sec.~\ref{sec:bound}, the weights and recurrence
coefficients of the Hahn polynomials, phase matching and selective multiports, and the numerical methods.

\section{Junctions and the revival condition}\label{sec:junctions}
\subsection{Junctions}\label{sec:model}
\begin{figure}[t]
\centering\includegraphics{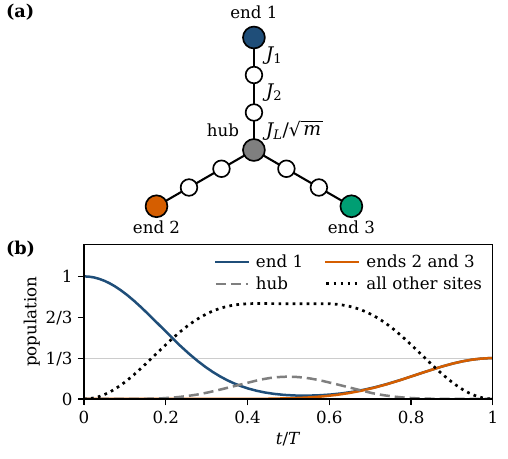}
\caption{(a) A junction with $m=3$ arms of $L=3$ sites. (b) Populations as functions of time for the Hahn junction with $L=3$, $\dd=1/3$: at $T$ the excitation launched from end $1$ is found on the three ends with probability $1/3$ each, and nowhere else. The same figure is Fig.~1 of the companion Letter \cite{Letter}. Drawn by a Python script written with AI
assistance (see the AI Use Disclosure).}
\label{fig1}
\end{figure}

We consider a star-shaped network of spins in which $m$ identical arms, each a linear chain of $L$ sites, are attached to a common hub $c$. The network thus has $mL+1$ sites, as drawn in Fig.~\ref{fig1}(a) for $m=3$ and $L=3$. On each arm, the label $n=0,\dots,L-1$ runs from the free endpoint, $n=0$, to the site next to the hub, $n=L-1$.

The spins interact through the XX Hamiltonian
\begin{equation}\label{H}
\hat{H}=\frac12\sum_{\langle ij\rangle}J_{ij}\big(\sigma^x_i\sigma^x_j+\sigma^y_i\sigma^y_j\big)+\frac12\sum_i B_i\big(\sigma^z_i+1\big),
\end{equation}
in which the first sum runs over the pairs $\langle ij\rangle$ of connected sites, with the couplings $J_{ij}$, and $B_i$ is the local magnetic field. On each arm, $J_n$ couples the sites $n-1$ and $n$, for $n=1,\dots,L-1$, and $B_n$ acts on site $n$. The hub carries the field $B_L$ and is coupled to the last site of every arm with the strength $J_L/\sqrt{m}$, a normalization chosen for convenience, as the symmetry reduction below shows.

Since $\hat{H}$ conserves the total number of excitations, it can be restricted to the states with a single spin up. On the basis states $\ket{j}$, with spin $j$ up and all the others down, it acts as the $(mL+1)\times(mL+1)$ matrix
\begin{equation}
H=\sum_j B_j\,|j\rangle\langle j|+\sum_{\langle ij\rangle}J_{ij}\big(|i\rangle\langle j|+|j\rangle\langle i|\big).
\label{H1excitation}
\end{equation}

Let $\ket{n^{(a)}}$ denote the state in which site $n$ of arm $a$ carries the excitation, where $a=1,\dots,m$, and let $\ket{c}$ be the state in which the hub carries it. Since the arms are identical and equally coupled to the hub, the Hamiltonian is invariant under their permutations. To obtain a block decomposition of $H$, it is sufficient to exploit the cyclic permutation $C$ of the arms, $a\to a+1$ modulo $m$, which leaves the hub fixed.

Introducing the Fourier basis
\begin{equation}
\ket{n}_k=\frac{1}{\sqrt{m}}\sum_{a=1}^m
\omega^{-k(a-1)}\ket{n^{(a)}},
\qquad
\omega=\e^{2\pi\ii/m},
\end{equation}
with $k=0,\dots,m-1$, we have
\begin{equation}
C\ket{n}_k=\omega^k\ket{n}_k.
\end{equation}
Since $H$ commutes with $C$, it leaves the eigenspaces of $C$ invariant (Appendix~\ref{app:block}): the symmetric sector $\mathcal H_0$, spanned by $\ket{0}_0,\dots,\ket{L-1}_0$ and $\ket{c}$, and the sectors $\mathcal H_k$, $k\neq0$, spanned by $\ket{0}_k,\dots,\ket{L-1}_k$.

In the symmetric sector $k=0$, the states $\ket{0}_0,\dots,\ket{L-1}_0,\ket{c}$ form an effective linear chain of $L+1$ sites, in which the $m$ arms add up coherently at the hub to the effective coupling
\begin{equation}
\bra{c}H\ket{L-1}_0
=\frac{1}{\sqrt{m}}\sum_{a=1}^m\frac{J_L}{\sqrt{m}}
=J_L.
\end{equation}
We denote by $J_+$ the matrix of this effective chain, with the fields $(B_0,\dots,B_L)$ on its diagonal and the couplings $(J_1,\dots,J_L)$ next to it.

A real symmetric tridiagonal matrix with positive off-diagonal
entries, such as $J_+$, is called a Jacobi matrix.
Two of its properties play a central role in this paper
(Appendix~\ref{app:block}).
First, its eigenvalues $\lambda_s$ are simple and the first
component of every eigenvector $\ket{\lambda_s}$ is nonzero,
so that the spectral weights $w_s=|\langle0|\lambda_s\rangle|^2$
are strictly positive.
Second, the eigenvalues and spectral weights uniquely determine
the matrix: its entries are the recurrence coefficients of the
polynomials orthogonal with respect to the discrete measure
supported on the eigenvalues $\lambda_s$ with weights $w_s$
[Eqs.~\eqref{Prec} and \eqref{orthogonality}] \cite{Chihara}.
The design of a spin chain can thus be formulated as an inverse
spectral problem. By choosing a spectrum and spectral weights
associated with a known family of orthogonal polynomials,
one can obtain explicit expressions for the couplings and
local fields.

In each of the remaining sectors, $k\neq0$, the hub decouples, because
\begin{equation}
\sum_{a=1}^m\omega^{-k(a-1)}=0.
\end{equation}
The states $\ket{0}_k,\dots,\ket{L-1}_k$ are then the sites of an effective chain of length $L$, whose Jacobi matrix $J_-$ is $J_+$ without its last row and column.

The Hamiltonian of the junction is therefore unitarily equivalent to the direct sum
\begin{equation}
H\simeq J_+\oplus J_-^{\oplus(m-1)}.
\end{equation}
The cyclic Fourier basis is only a convenient choice. Since the arms are identical and only their uniform combination couples to the hub, any orthonormal basis of the arm-label space containing the uniform vector gives the same decomposition; for $m=2^r$, the Walsh--Hadamard basis is another natural choice.
This reduction to two distinct one-dimensional Hamiltonians is the key to the analysis of fractional revival on the junction.

In the Fourier basis, the excitation launched from the endpoint of arm 1 has components of equal norm on all $m$ symmetry sectors,
\begin{equation}
\ket{0^{(1)}}=\frac{1}{\sqrt{m}}\sum_{k=0}^{m-1}\ket{0}_k,
\label{split}
\end{equation}
and the state $\ket{0}_0$ of the symmetric sector,
\begin{equation}
\ket{0}_0=\frac{1}{\sqrt{m}}\sum_{a=1}^m\ket{0^{(a)}},
\end{equation}
is precisely the W state on the $m$ endpoints, all the intermediate spins being in their ground states.

\subsection{The revival condition}\label{sec:revival}

Our objective is to engineer the couplings and local fields of the
junction so that an excitation initially localized at any one of its
ends is found exclusively on the end sites at a prescribed time $T>0$.
The intermediate spins thus participate in the propagation of the
excitation but return to their ground states at time $T$.

Since all the arms are equivalent, we may take the launching site to be the endpoint of arm 1. The initial state $\ket{0^{(1)}}$ is invariant under permutations of the remaining $m-1$ arms. As these permutations commute with the Hamiltonian, this invariance is preserved by the evolution. Consequently, if the excitation revives on the endpoints at time $T$, its amplitudes on arms $2,\dots,m$ must all be equal.

The fractional revival condition therefore takes the form
\begin{equation}\label{FRcond}
\e^{-\ii TH}\ket{0^{(1)}}
=\alpha\ket{0^{(1)}}+
\beta\sum_{a=2}^m\ket{0^{(a)}},
\end{equation}
where $\alpha$ and $\beta$ are complex amplitudes satisfying
\begin{equation}
|\alpha|^2+(m-1)|\beta|^2=1.
\end{equation}
Here $|\alpha|^2$ is the probability of finding the excitation at the launching endpoint, while $|\beta|^2$ is the probability of finding it at any of the other endpoints.

\medskip
\noindent\textit{Reduction to two endpoint returns.}---The block decomposition of the Hamiltonian obtained in the preceding subsection allows us to express the revival condition entirely in terms of the two effective chains with Hamiltonians $J_+$ and $J_-$.

Recall the decomposition \eqref{split} of the initial state. The time evolution acts independently in each symmetry sector. Writing $U(T)=\e^{-\ii TH}$, we thus have
\begin{equation}
\begin{split}
U(T)\ket{0^{(1)}}
={}&\frac{1}{\sqrt m}\e^{-\ii TJ_+}\ket{0}_0\\
&+\frac{1}{\sqrt m}\sum_{k=1}^{m-1}
\e^{-\ii TJ_-}\ket{0}_k.
\end{split}
\end{equation}

On the other hand, using
\begin{equation}
\sum_{a=1}^m\ket{0^{(a)}}=\sqrt m\,\ket{0}_0,
\end{equation}
the desired output state can be expressed in the same symmetry-adapted basis as
\begin{equation}
\begin{split}
&\alpha\ket{0^{(1)}}+
\beta\sum_{a=2}^m\ket{0^{(a)}}\\
&\quad=
\frac{\alpha+(m-1)\beta}{\sqrt m}\ket{0}_0
+\frac{\alpha-\beta}{\sqrt m}
\sum_{k=1}^{m-1}\ket{0}_k.
\end{split}
\end{equation}

Since the symmetry sectors are mutually orthogonal, the two expressions coincide if and only if
\begin{align}
\e^{-\ii TJ_+}\ket{0}_0
&=\big[\alpha+(m-1)\beta\big]\ket{0}_0,\\
\e^{-\ii TJ_-}\ket{0}_k
&=(\alpha-\beta)\ket{0}_k,
\qquad k=1,\dots,m-1.
\end{align}

Thus, fractional revival on the endpoints of the junction requires that the excitation return to its initial site in each of the effective chains, possibly with different phases in the symmetric and nonsymmetric sectors. Conversely, if these two endpoint returns occur at the same time, their interference upon transforming back to the original site basis produces fractional revival on the junction.

\medskip
\noindent\textit{Endpoint return and periodicity of a Jacobi chain.}---A key property of the effective chains is that their Hamiltonians
are Jacobi matrices. For such chains, the return of an excitation
to the end from which it was launched implies the periodicity
of the entire chain, up to an overall phase.
To see this, consider a Jacobi matrix $J$ with eigenvalues
$\lambda_s$ and normalized eigenvectors $\ket{\lambda_s}$,
and let $\ket{0}$ denote the state with the excitation
localized at the first site of the chain.
As stated in Sec.~\ref{sec:model} and shown in Appendix~\ref{app:block}, every eigenvector of $J$ has a nonzero first component. Indeed, if this component were zero, the eigenvalue equation for the first site would force the second component to vanish, and the three-term recurrence would then make all the components vanish, which is impossible for an eigenvector.

Choosing the phases of the eigenvectors appropriately, we may therefore write
\begin{equation}
\ket{0}=\sum_s\sqrt{w_s}\,\ket{\lambda_s},
\qquad w_s>0,\qquad \sum_s w_s=1.
\end{equation}
The coefficients $w_s$ are the spectral weights of Sec.~\ref{sec:model}.

Suppose now that the excitation returns to the first site at time $T$, up to a phase:
\begin{equation}
\e^{-\ii TJ}\ket{0}=\e^{-\ii\theta}\ket{0}.
\end{equation}
Expanding both sides in the eigenbasis of $J$ gives
\begin{equation}
\sum_s\sqrt{w_s}\,\e^{-\ii T\lambda_s}\ket{\lambda_s}
=\e^{-\ii\theta}\sum_s\sqrt{w_s}\,\ket{\lambda_s}.
\end{equation}

Since all the spectral weights are nonzero, comparison of the coefficients yields
\begin{equation}
\e^{-\ii T\lambda_s}=\e^{-\ii\theta}
\qquad\text{for every }s.
\end{equation}
All the eigenstates thus acquire the same phase, and the evolution operator at time $T$ is proportional to the identity:
\begin{equation}
\e^{-\ii TJ}=\e^{-\ii\theta}\,\id.
\end{equation}
The converse is immediate. Hence, for a Jacobi chain with nonzero couplings, the return of an excitation initially localized at an endpoint is equivalent to the periodicity of the entire chain, up to an overall phase.

Applying this result to the two effective chains, we conclude that fractional revival on the endpoints of the junction occurs at time $T$ if and only if, for two phases $\theta_0$ and $\theta_1$,
\begin{equation}
\e^{-\ii TJ_+}=\e^{-\ii\theta_0}\,\id,
\qquad
\e^{-\ii TJ_-}=\e^{-\ii\theta_1}\,\id.
\end{equation}
Equivalently, the spectra lie on two lattices,
\begin{align}
\operatorname{spec}J_+
&\subset\frac{\theta_0}{T}+\frac{2\pi}{T}\mathbb Z,\\
\operatorname{spec}J_-
&\subset\frac{\theta_1}{T}+\frac{2\pi}{T}\mathbb Z.
\end{align}
The two lattices have the same spacing, which sets a revival time, and generally different offsets, whose difference determines the distribution of the excitation among the endpoints. We call an interval of free evolution of duration $T$ a revival period, or simply a period.

From the expressions obtained above, the amplitudes $\alpha$ and $\beta$ are related to the two revival phases by
\begin{align}
\alpha+(m-1)\beta&=\e^{-\ii\theta_0},\label{phase0}\\
\alpha-\beta&=\e^{-\ii\theta_1}.\label{phase1}
\end{align}
Solving these equations gives
\begin{equation}\label{amp}
\beta=\frac{\e^{-\ii\theta_0}-\e^{-\ii\theta_1}}{m},
\qquad
\alpha=\e^{-\ii\theta_1}+\beta.
\end{equation}

These expressions reveal the interference mechanism underlying fractional revival on the junction. The symmetric and nonsymmetric components of the initial excitation evolve independently and return to their respective endpoints with different phases. Their recombination determines the amplitude retained at the launching endpoint and the amplitude transferred to each of the other endpoints. If the two phases coincide modulo $2\pi$, the excitation returns entirely to the launching site; any other relative phase shares the excitation among the endpoints.

The design of a junction exhibiting fractional revival has therefore been reduced to an inverse spectral problem for two one-dimensional chains. Importantly, these chains cannot be designed independently: $J_-$ is $J_+$ without its last row and column. We shall show in Sec.~\ref{sec:hahn} how this inverse problem can be solved analytically for arbitrary arm lengths.

Before addressing this construction, we examine the conditions under which the revival amplitudes in \eqref{amp} give a balanced W state.

\subsection{The balance condition}\label{sec:balance}

Having established the conditions for fractional revival on the endpoints of the junction, we now examine under which circumstances the excitation is distributed equally among them.

Let
\begin{equation}
\Delta=\theta_0-\theta_1
\end{equation}
denote the relative phase acquired by the symmetric and nonsymmetric sectors during a revival period. The amplitudes in \eqref{amp} can then be written as
\begin{equation}
\beta=\frac{\e^{-\ii\theta_1}}{m}
\big(\e^{-\ii\Delta}-1\big),
\qquad
\alpha=\e^{-\ii\theta_1}
\left[1+\frac{\e^{-\ii\Delta}-1}{m}\right].
\end{equation}
Apart from an overall phase, the output state therefore depends only on $\Delta$ and on the number $m$ of arms.

The probability of finding the excitation at any endpoint other than the launching one is
\begin{equation}
|\beta|^2=\frac{4}{m^2}\sin^2\left(\frac{\Delta}{2}\right).
\end{equation}
Since the evolution is unitary and the excitation is entirely supported on the endpoints at the revival time, the probability of finding it at the launching endpoint is
\begin{equation}
|\alpha|^2=1-(m-1)|\beta|^2.
\end{equation}

A balanced W state is obtained, up to local phases, when all the endpoints have the same population:
\begin{equation}
|\alpha|^2=|\beta|^2=\frac{1}{m}.
\end{equation}
By normalization, it is sufficient to impose $|\beta|^2=1/m$. We thus arrive at the balance condition
\begin{equation}\label{balance}
\sin^2\left(\frac{\Delta}{2}\right)=\frac{m}{4}.
\end{equation}

Since the left-hand side cannot exceed unity, this equation has solutions only for $m\leq 4$. For junctions with two, three and four arms, the required relative phases are, respectively,
\begin{equation}\label{balancephases}
\begin{array}{c|c}
m & \Delta\pmod{2\pi}\\ \hline
2 & \pm\pi/2\\
3 & \pm2\pi/3\\
4 & \pi
\end{array}
\end{equation}
The case $m=2$ recovers the balanced fractional revival at the endpoints of a linear chain, as realized by the bi-lattice models of Ref.~\cite{GVZ2016}.

For $m\geq 5$, no choice of the relative phase can produce a balanced W state in a single revival period. Indeed, the population transferred to any other endpoint is bounded by
\begin{equation}
|\beta|^2\leq\frac{4}{m^2}<\frac{1}{m}.
\end{equation}
The maximum transfer is attained for $\Delta=\pi$, when the symmetric and nonsymmetric sectors acquire opposite phases. The population remaining at the launching endpoint is then
\begin{equation}
|\alpha|^2=\left(1-\frac{2}{m}\right)^2,
\end{equation}
which approaches unity as the number of arms increases.

This limitation is independent of the length of the arms and of the particular choice of couplings and fields, provided that the permutation symmetry of the junction and the revival condition are satisfied. It is therefore not a limitation of a particular solution of the inverse spectral problem.

As we shall see in Sec.~\ref{sec:bound}, the restriction $m\leq 4$ has a more general origin in symmetry and unitarity. It also raises a natural question that we address in Secs.~\ref{sec:gates} and \ref{sec:wseveral}: how can balanced W states be generated for arbitrary $m$ without modifying the symmetric couplings of the network?

\subsection{The $m$-port}\label{sec:mport}

An important feature of the revival condition established above is that it allows the junction to perform a coherent transformation not only on an excitation initially localized at one of its endpoints, but also on an arbitrary superposition of single-excitation states supported on the endpoints. The junction can thus be viewed as an $m$-port, a quantum multiport whose $m$ endpoints serve as both input and output ports.

Let us first examine the evolution operator on the entire single-excitation space. Denote by $\Pi_0$ the orthogonal projector onto the symmetric sector $\mathcal H_0$. When the revival condition is satisfied, the evolution operator at time $T$ acts as multiplication by $\e^{-\ii\theta_0}$ on this sector and by $\e^{-\ii\theta_1}$ on its orthogonal complement. Hence,
\begin{equation}
U(T)=\e^{-\ii\theta_0}\Pi_0+
\e^{-\ii\theta_1}(\id-\Pi_0).
\end{equation}
Introducing the relative phase $\Delta=\theta_0-\theta_1$, we can also write
\begin{equation}
U(T)=\e^{-\ii\theta_1}
\left[\id+(\e^{-\ii\Delta}-1)\Pi_0\right].
\end{equation}

The projector $\Pi_0$ has a simple expression in terms of the cyclic permutation operator $C$ introduced in Sec.~\ref{sec:model}:
\begin{equation}
\Pi_0=\frac{1}{m}\sum_{j=0}^{m-1}C^j.
\end{equation}
Indeed, on a state $\ket{n}_k$ belonging to the sector $k$, the right-hand side acts as multiplication by
\begin{equation}
\frac{1}{m}\sum_{j=0}^{m-1}\omega^{jk}
=\delta_{k,0},
\end{equation}
while it leaves the hub state $\ket{c}$ unchanged.

Using the expression for $\beta$ in \eqref{amp}, we therefore obtain
\begin{equation}
U(T)=\e^{-\ii\theta_1}\id+
\beta\sum_{j=0}^{m-1}C^j.
\end{equation}
This expression shows that the revival is not restricted to the endpoints. An excitation initially localized at site $n$ of any arm revives on the sites at the same depth $n$ of all the arms, with amplitudes $\alpha$ and $\beta$ independent of $n$.

Ordering the sites by depth rather than by arm, the evolution operator at the revival time therefore takes the block-diagonal form
\begin{equation}\label{alldepths}
U(T)=\underbrace{M\oplus\cdots\oplus M}_{L\text{ times}}\oplus\,\e^{-\ii\theta_0},
\end{equation}
where $M$ is the $m\times m$ matrix with diagonal entries $\alpha$ and off-diagonal entries $\beta$, acting on the $m$ sites at a given depth, and $\e^{-\ii\theta_0}$ is the phase acquired by an excitation at the hub. The same transformation thus acts at every depth: a single-excitation state supported on one arm is shared among the arms without any change of its profile along the arm.

We shall refer to the endpoints of the junction as the
target sites and denote the corresponding single-excitation
states by
\begin{equation}
\ket{t_a}=\ket{0^{(a)}},\qquad a=1,\dots,m.
\end{equation}
We shall henceforth focus on the subspace
\begin{equation}\label{Espan}
\mathcal E=\operatorname{span}
\{\ket{t_1},\dots,\ket{t_m}\}.
\end{equation}
At the revival time, this subspace is invariant under
the evolution operator. The restriction of $\Pi_0$
to $\mathcal E$ is the rank-one projector
\begin{equation}
P=\ket{\mathrm W_m}\bra{\mathrm W_m},
\end{equation}
where
\begin{equation}
\ket{\mathrm W_m}=\frac{1}{\sqrt m}
\sum_{a=1}^m\ket{t_a}.
\end{equation}

In the basis of the endpoint states, we have $P=\mathbf{1}\mathbf{1}^{\mathsf T}/m$, with $\mathbf{1}=(1,\dots,1)^{\mathsf T}$.

The unitary transformation realized on the endpoints by the junction during one revival period is consequently
\begin{equation}\label{mport}
U(T)|_{\mathcal E}
=\e^{-\ii\theta_1}
\left[\id+(\e^{-\ii\Delta}-1)P\right].
\end{equation}
Up to an overall phase, we shall denote this transformation by
\begin{equation}\label{Vdef}
V=\id+(\e^{-\ii\Delta}-1)P.
\end{equation}

In the endpoint basis, $U(T)|_{\mathcal E}$ is the block $M$ of \eqref{alldepths}: its diagonal entries are all equal to $\alpha$, and its off-diagonal entries are all equal to $\beta$. The multiport is therefore invariant under arbitrary permutations of its ports. Its action is particularly simple in the basis adapted to this symmetry: the uniform state $\ket{\mathrm W_m}$ acquires the phase $\e^{-\ii\Delta}$ relative to all the states orthogonal to it.

Up to a global phase, the transformation $V$ is the one generated by a Hamiltonian describing $m$ equally coupled optical modes, with the relative phase $\Delta$ proportional to the evolution time \cite{Jex1995}; the balance condition is then Eq.~(17) of Ref.~\cite{Jex1995}, $\cos\Delta=1-m/2$. Indeed, when every pair of modes is coupled with the same strength $g$, the Hamiltonian in the single-photon sector is $g(\mathbf{1}\mathbf{1}^{\mathsf T}-\id)=g(mP-\id)$, and
\begin{equation}\label{optical}
\e^{-\ii tg(mP-\id)}=\e^{\ii gt}\left[\id+(\e^{-\ii mgt}-1)P\right],
\end{equation}
which is $V$, up to a phase, with $\Delta=mgt$. The distinction here is that the ports need not be directly coupled to one another. The same transformation is realized between spatially separated qubits through the dynamics of the intermediate spins.

For the values of $\Delta$ satisfying the balance condition of Sec.~\ref{sec:balance}, the junction acts as a balanced beam splitter for $m=2$, a tritter for $m=3$, and a balanced four-port for $m=4$. An excitation launched from any one of the ports is then distributed with equal probability among all the ports.

Of particular interest is the case $\Delta=\pi$, for which
\begin{equation}
V=\id-2P.
\end{equation}
This operator is a reflection that reverses the sign of the uniform state and leaves its orthogonal complement unchanged. Up to an overall sign, it is the diffusion operator of Grover's algorithm \cite{Grover1997}. Geller \emph{et al.}\ considered realizing it with one excitation in a network of superconducting qubits all coupled to one another \cite{Geller2015}. Here, the reflection is implemented on spatially separated endpoint qubits through the free evolution of a network of spin chains.

The absence of residual excitation on the intermediate sites at the revival time is essential for the subsequent use of the junction. It allows the multiport transformation to be applied repeatedly and combined with local operations on the endpoint qubits. The junction thus provides a unitary operation that can be reused, rather than a single state transfer, and a W state is prepared by letting it act on an excitation localized at one of the ports. In the next section, we exploit this property to construct arbitrary unitary transformations on $\mathcal E$; Section~\ref{sec:wseveral} uses it to prepare W states in the least number of periods.

\section{Phase gates between revivals}\label{sec:gates}
\subsection{Phase gates}\label{sec:phasegates}
At the end of each period the excitation has returned to the ends. A phase gate
\begin{equation}\label{gate}
\e^{\ii\varphi_j(\sigma^z_j+1)/2}
\end{equation}
on the end qubit $j$ multiplies by $\e^{\ii\varphi_j}$ the state $\ket{t_j}$ with the excitation on end $j$ and leaves the other one-excitation states unchanged. Phase gates on the ends, applied after a period, therefore multiply the amplitudes of the excitation by
\begin{equation}\label{Dgate}
D=\mathrm{diag}(\e^{\ii\varphi_1},\dots,\e^{\ii\varphi_m}),
\end{equation}
and alternating them with periods gives the products
\begin{equation}\label{products}
D_kV\cdots VD_1VD_0,
\end{equation}
where $V$, Eq.~\eqref{Vdef}, is the $m$-port \eqref{mport} without its global phase. The gates are taken instantaneous here; Sec.~\ref{sec:durations} describes their realization and its cost.

\subsection{Universality}\label{sec:universality}
The central result of this paper is that the products \eqref{products} give every unitary transformation of the single-excitation states of the ends.

\paragraph{Theorem.} \emph{For $m\ge3$ and $\Delta\notin2\pi\mathbb Z$, or for $m=2$ and $\Delta\notin\pi\mathbb Z$, every unitary transformation of the target subspace $\mathcal E$, Eq.~\eqref{Espan}, is a product of the form \eqref{products}, with forward periods only and, for fixed $m$ and $\Delta$, a number of periods bounded independently of the transformation.}

\medskip
Write $E_j=\ket{t_j}\bra{t_j}$ for the projector on end $j$, so that a gate on end $j$ is $\e^{\ii\varphi_jE_j}$. The proof (Appendix~\ref{app:universality}) rests on two facts.

\emph{Phase changes in two bases.} A layer of gates $D=\exp\big(\ii\sum_j\varphi_jE_j\big)$ changes the phases of the excitation on the ends, that is, in the basis $\{\ket{t_j}\}$. Placed between a period and its inverse, the same layer gives
\begin{equation}\label{conjD}
VDV^{-1}=\exp\Big(\ii\sum_j\varphi_j\,VE_jV^{-1}\Big),
\end{equation}
which changes the phases in the rotated basis $\{V\ket{t_j}\}$. For a single qubit, rotations about the $z$ axis and about a second axis, not parallel to it, combine into every rotation, as with Euler angles. In the same way, phase changes in the two bases combine into every unitary transformation of the ends, provided the rotated basis mixes the ends. It suffices that one state $V\ket{t_j}$ have nonzero components on all the ends; under the conditions of the theorem, they all do. If instead the ends split into groups with every state $V\ket{t_j}$ within one group, the two kinds of phase changes would act separately on the groups, and only transformations that do not couple them would be reached. In technical terms, the generators $\ii E_j$ and $\ii VE_jV^{-1}$ generate the Lie algebra $\mathfrak u(m)$, and the theory of control on Lie groups \cite{JurdjevicSussmann1972,DAlessandro2002} then gives every element of $U(m)$ exactly, as a product of a uniformly bounded number of gates and conjugated gates.

\emph{No backward evolution.} The conjugated gates \eqref{conjD} seem to require running the junction backwards, to implement $V^{-1}$. They do not. With the layer of phase gates $\Phi=\mathrm{diag}(1,\omega,\dots,\omega^{m-1})$, the states $\Phi^k\ket{\mathrm W_m}$, $k=0,\dots,m-1$, are the Fourier states of the targets, that is, the end states $\ket{0}_{-k}$ of the sectors of Sec.~\ref{sec:model}, with the labels taken mod $m$. They form an orthonormal basis of $\mathcal E$, and the projectors $P_k=\Phi^kP\Phi^{-k}$ on these states are mutually orthogonal and sum to the identity. The operators
\begin{equation}\label{PhiV}
\Phi^kV\Phi^{-k}=\id+(\e^{-\ii\Delta}-1)P_k
\end{equation}
therefore commute, and
\begin{equation}\label{prodPhiV}
\prod_{k=0}^{m-1}\Phi^kV\Phi^{-k}=\id+(\e^{-\ii\Delta}-1)\sum_{k=0}^{m-1}P_k=\e^{-\ii\Delta}\id.
\end{equation}
The factor $k=0$ is $V$, so that
\begin{equation}\label{Vinverse}
V^{-1}=\e^{\ii\Delta}\prod_{k=1}^{m-1}\Phi^kV\Phi^{-k}
\end{equation}
is a product of $m-1$ forward periods and phase gates, for every $\Delta$. Each factor gives one Fourier state the phase that $V$ gives the uniform state. Instead of undoing this phase on $\ket{\mathrm W_m}$, the $m-1$ factors of \eqref{Vinverse} impart it to the orthogonal complement, which amounts to the same up to the global phase $\e^{-\ii\Delta}$. Since the factors commute and $\Phi^m=\id$, Eq.~\eqref{Vinverse} can also be written
\begin{equation}\label{Vinverselayer}
V^{-1}=\e^{\ii\Delta}\big(\Phi^{-1}V\big)^{m-1}\Phi^{-1},
\end{equation}
so that the same layer $\Phi^{-1}$, which gives end $j$ the phase $-2\pi(j-1)/m$, is applied before, between and after the $m-1$ periods.

\medskip
For $m=2$ and $\Delta\equiv\pi$, $V$ exchanges the two targets up to a sign, and the products are the monomial unitaries only. For $\Delta\in2\pi\mathbb Z$, $V=\id$.

The theorem uses only the form of $V$. It therefore holds on every network on which a period acts on the targets as the symmetric multiport \eqref{mport}: the junctions without a hub of Sec.~\ref{sec:nohub}, the complete graph, whose sites are all targets, and the bipartite networks of Appendix~\ref{app:bipartite} on which a period acts as a reflection. A fixed network of permanently coupled spins, together with phase gates on its targets, is then a programmable multiport. Besides the W state, the programs include the transfer of the excitation from any
end to any other and multiports on chosen subsets of the ends (Sec.~\ref{sec:routing}), the discrete Fourier transform of the ends, and any other
permutation or mixing of the ends, each specified by a list of phases. The theorem concerns one excitation. For two or
more, the dynamics on junctions with $m\ge3$ arms is no longer that of free
fermions and the proof does not apply: on a Hahn junction with three arms, two excitations launched from two ends do not even revive at $T$ (Sec.~\ref{sec:two}).

Optical processors that alternate a fixed multiport with layers of phases, known
as programmable multiports,
rely on the same principle \cite{Saygin2020,Pereira2020,LopezPastor2021,Zelaya2024}. With the discrete Fourier transform as the fixed multiport, an explicit decomposition uses $2N+5$ layers of phases for %an even number
$N$ modes \cite{GirouardQuesada}. With the discrete fractional Fourier transform, which is the evolution of the Krawtchouk chain over half its transfer time, $N+1$ layers suffice numerically \cite{MarkowitzMiri2023}, and universality has been proved for one-parameter propagators of a lattice Hamiltonian alternating with layers of phases \cite{Markowitz2025}. On graphs, a similar Lie-algebraic argument shows that alternating, for adjustable times, the adjacency matrix $A$ of a graph on $n$ vertices with the rank-one matrix $zz^{\mathsf T}$, where $z$ is the characteristic vector of a set of vertices, generates a dense subgroup of the unitary group when the walk matrix $[z,Az,\dots,A^{n-1}z]$ is invertible \cite{GodsilSeverini2010}. On the junction, the multiport is fixed, it acts on qubits with no direct coupling, and the intermediate spins return to their ground states at each revival. On spin networks, local phases applied at intermediate times to interior sites have already been used to route an excitation and to prepare W states \cite{Alsulami2024}; here the phases act on the targets only, between revivals, and the same fixed network performs every program.

\subsection{Number of periods}\label{sec:nperiods}

The universality theorem establishes the existence
of a uniform upper bound on the number of periods
for fixed $m$ and $\Delta$, but does not provide
its value.
Unlike the Solovay--Kitaev algorithm, which
approximates unitary transformations using a finite
set of gates \cite{DawsonNielsen2006}, our synthesis
is exact.
It does not rely either on the simultaneous
approximation of spectral phases through Kronecker's
theorem, as in pretty good and almost perfect state
transfer \cite{GKSS2012,VZ2012apst}.
The exact synthesis and the uniform bound follow
from the generation of $\mathfrak u(m)$ and the
uniform finite generation of compact Lie groups
\cite{JurdjevicSussmann1972,DAlessandro2002}.

For meshes of beam splitters, the decomposition of a unitary into two-level rotations, as in its QR decomposition, gives the number of layers explicitly \cite{Reck1994,Clements2016}. Here every period couples all the ends. On the four-arm junction with $\Delta=\pi$, four periods give a two-level rotation on any pair of ends, hence an explicit bound of $24$ periods (Sec.~\ref{sec:selective}). For more arms, the selective multiports with the same phase after every period in general also act on the other ends, Eq.~\eqref{selective}, and we know of no such decomposition.

A lower bound
follows from counting parameters. A product \eqref{products} with $k$ periods has
$k+1$ layers of $m$ phases. A common phase on a layer commutes with $V$ and can be
moved to the end, so the $k+1$ common phases reduce to a single global phase, and
the product depends on $(k+1)m-k$ parameters. To cover $U(m)$, a manifold of
dimension $m^2$, it needs
\begin{equation}\label{countparams}
(k+1)m-k\ge m^2,\qquad\text{that is,}\qquad k\ge m .
\end{equation}
This condition is necessary, not sufficient. The number of periods also depends on $\Delta$. Since $\|V-\id\|=2|\sin(\Delta/2)|$ in operator norm, replacing the periods one at a time by the identity shows that a product \eqref{products} with $k$ periods lies within $2k|\sin(\Delta/2)|$ of the layer of phases $D_k\cdots D_0$. A fixed transformation that is not a layer of phases therefore needs a number of periods that grows at least as $1/|\Delta|$ when $\Delta\to0$.

\begin{figure}[tb]
\centering\includegraphics{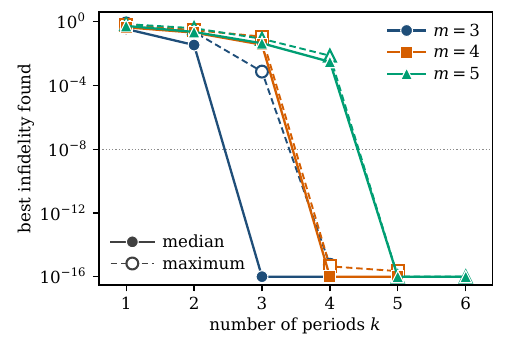}
\caption{Best infidelity $1-|\operatorname{tr}(W^\dagger U)|^2/m^2$ found when Haar-random targets $W\in U(m)$ are fitted by products $U$ of $k$ periods with $\Delta=\pi$ and phase gates on the ends \eqref{products}, for $m=3$, $4$ and $5$ ($30$, $25$ and $20$ targets): median (filled) and maximum (open) over the targets, each the best of up to $30$ starts of a quasi-Newton optimizer. The dotted line marks the threshold $10^{-8}$; values at $10^{-16}$ are at the rounding level.}
\label{figsynth}
\end{figure}

At the values of $\Delta$ tested, $m$ or $m+1$ periods appear to suffice. We fitted Haar-random target unitaries
by products of $k$ periods, optimizing the phases. With $m+1$ periods every target
was reached, to an infidelity below $10^{-8}$: $40$ targets for $m=3$ at
$\Delta=2\pi/3$ and at $\Delta=\pi$, $30$ for $m=4$ and $20$ for $m=5$ at
$\Delta=\pi$. With $m$ periods, the optimizer missed $6$ and $1$ of the $40$ targets
for $m=3$, at $\Delta=2\pi/3$ and $\pi$, and none for $m=4$ and $5$; a missed target
is not proven out of reach. Figure~\ref{figsynth} shows the best infidelity found
as a function of $k$ for an independent sample: it stays far from zero below $m$ periods, consistent with the necessary condition \eqref{countparams}, and reaches the rounding level at $m$ periods for all the targets but one
with $m=3$, and at $m+1$ periods for every target.

Fourier transforms interlaced with layers of phases behave alike in optics: $d$ transforms of dimension $d$ appear to miss some unitaries, and $d+1$ to reach all of them \cite{Pereira2020}; for $d=4$, four transforms are provably not enough, and six suffice \cite{AlvarezVizosoBarral}. The same work stresses that neither the count of parameters nor the synthesis of sampled targets establishes universality at a given depth.
\section{The one-period bound}\label{sec:bound}

The bound $m\le4$ on the number of targets on which
a balanced W state can be generated in a single revival
is not specific to junctions. As we now show, it follows
from the symmetry of the targets and from unitarity,
irrespective of the topology of the underlying network.

\subsection{The symmetry argument}\label{sec:symmetry}

Let $H$ be the one-excitation Hamiltonian of an XX
network and let $t_1,\dots,t_m$, with $m\ge2$, be
a subset of its sites, which we call the targets.
We make two assumptions.
\begin{enumerate}[label=(\alph*),leftmargin=2em,itemsep=0pt]
\item The symmetries of $H$ act two-transitively on
the targets: for any two ordered pairs of distinct
targets, there exists a permutation of the sites
that commutes with $H$, preserves the set of targets
and sends the first pair to the second.
\item At time $T$, an excitation initially localized
at $t_1$ is found exclusively on the targets.
\end{enumerate}
Two-transitivity is required on the targets only, not on the whole network; the targets may be uncoupled from one another, as the ends of a junction are.

Let $U=\e^{-\ii TH}$. Since a permutation $\sigma$
of the sites that leaves $H$ invariant also commutes
with $U$, we have
\begin{equation}\label{sigmaU}
\langle\sigma(x)|U|\sigma(y)\rangle
=\langle x|U|y\rangle
\end{equation}
for all sites $x$ and $y$.
By assumption (a), the transition amplitudes between
distinct targets therefore all have the same value,
say $\beta$, while the return amplitudes at the targets
all have the same value, say $\alpha$.

Moreover, since every target can be mapped to $t_1$
by a symmetry preserving the set of targets,
assumption (b) implies that an excitation launched
from any target is found exclusively on the targets
at time $T$. Hence
\begin{equation}\label{Utargets}
U\ket{t_j}
=\alpha\ket{t_j}+\beta\sum_{k\neq j}\ket{t_k},
\qquad j=1,\dots,m.
\end{equation}

The target subspace $\mathcal E$ is thus invariant
under $U$, and the restriction of $U$ to this
subspace is unitary. Its eigenvalues are
$\alpha+(m-1)\beta$ on the symmetric state
$\ket{\mathrm W_m}$ and $\alpha-\beta$ on its
orthogonal complement. Both must have unit modulus:
\begin{equation}\label{Utargetsphases}
\alpha-\beta=\e^{-\ii\theta_1},\qquad
\alpha+(m-1)\beta=\e^{-\ii\theta_0},
\end{equation}
for some phases $\theta_0$ and $\theta_1$.

We thus recover the same multiport as for the
junction, with $\alpha$ and $\beta$ given by
Eq.~\eqref{amp}. In particular, $|\beta|\le2/m$,
and the balance condition of Sec.~\ref{sec:balance}
implies that a balanced W state can be generated
in a single revival only if $m\le4$.

The origin of this bound can also be understood
directly from the orthogonality of the states
obtained by launching an excitation from two
different targets. From Eq.~\eqref{Utargets},
this orthogonality reads
\begin{equation}\label{orthooutputs}
2\,\mathrm{Re}(\bar\alpha\beta)
+(m-2)|\beta|^2=0.
\end{equation}
The contributions from the $m-2$ other targets
are all positive and must be cancelled by those
from the two launching sites. When all the
amplitudes have modulus $1/\sqrt m$, this requires
\begin{equation}\label{cosarg}
\cos\arg(\bar\alpha\beta)=-\frac{m-2}{2},
\end{equation}
which is impossible for $m>4$.

For the junction of Fig.~\ref{fig1}(a), the
symmetries are the permutations $\sigma$ of the
arms, acting on the sites by
$n^{(a)}\mapsto n^{(\sigma(a))}$ and fixing the hub.
They commute with $H$ because the arms are identical.
On the ends of the junction, or on the $m$ sites
at any fixed depth $n$, they act as the full
symmetric group $S_m$, which is two-transitive.

It is worth noting that the first part of the
argument does not require a revival: two-transitivity
alone ensures that the matrix of transition amplitudes
between the targets has constant diagonal and
constant off-diagonal entries at all times.

Two-transitivity is a sufficient but not a necessary
condition for this property. For instance, consider
a cyclic symmetry acting on three targets.
Although the cyclic group $\mathbb Z_3$ is not
two-transitive, the same conclusion holds when
$H$ is real. Indeed, $U$ is then symmetric, and
the matrix $M_{ij}=\langle t_i|U|t_j\rangle$
satisfies
\begin{equation}\label{cyclicM}
M_{i+1,j+1}=M_{ij},
\end{equation}
with indices taken modulo $3$. A symmetric
$3\times3$ matrix with this property has constant
diagonal and constant off-diagonal entries.
For $m\ge4$, however, cyclic symmetry and
$M^{\mathsf T}=M$ no longer suffice to enforce
this form.

The simplest example of a network with a
two-transitive symmetry is the uniformly coupled
complete graph $K_m$, with all its vertices
taken as targets. In this case, the bound $m\le4$
recovers the four-mode limit for equally coupled
optical modes \cite{Jex1995} and, in the language
of continuous-time quantum walks, the fact that
instantaneous uniform mixing on complete graphs
occurs only for two, three and four vertices
\cite{Ahmadi2003}.

More generally, the transformation effected on
the targets of any network satisfying assumptions
(a) and (b) is, up to a global phase, the
continuous-time quantum walk on the complete
graph $K_m$. Indeed, since its adjacency matrix
is $A(K_m)=\one\one^{\mathsf T}-\id=mP-\id$,
the multiport can be written as
\begin{equation}\label{VKm}
V=\e^{-\ii\Delta/m}\,
\e^{-\ii(\Delta/m)A(K_m)}.
\end{equation}
The balance condition is therefore precisely
the condition for instantaneous uniform mixing
on $K_m$, realized here on a set of targets
that need not be directly coupled to one another.

\subsection{Scope of the bound}\label{sec:others}

The one-period bound relies ultimately on the form
of the evolution on the target subspace.
We examine here how this form can arise without
two-transitive symmetry and under what circumstances
the bound can be lifted.

\paragraph{Bipartite networks.}
The symmetric multiport can also be realized on
bipartite networks in which the targets are coupled
only to mediating sites, with uniform couplings
and fields $d$ on the targets and $-d$ on the
mediators.
When each target is coupled to the same number
of mediators and any two targets share the same
number of them, the matrix of transition amplitudes
between the targets is at all times a linear
combination of $\id$ and $P$.
Appendix~\ref{app:bipartite} shows how to obtain
a revival period implementing the multiport
with $\Delta=\pi$.
A simple example is the cube, with four mutually
nonadjacent vertices as targets and the remaining
four as mediators%[Fig.~\ref{figbip}(a)]
.
One period generates a balanced $\mathrm W_4$
state, up to local phases, from any target.
%These examples illustrate the applicability of
%the multiport framework beyond junctions,
%without lifting the one-period bound.
Appendix~\ref{app:bipartite} gives further examples, one of which has no
two-transitive symmetry. The one-period bound holds on all of them
nonetheless, since the argument of Sec.~\ref{sec:symmetry} rests only on the
form $(\alpha-\beta)\id+\beta\,\one\one^{\mathsf T}$ of the evolution on the
targets, which the incidence condition guarantees here in place of the
symmetry.

\paragraph{Signed couplings.}
Transitivity alone does not imply the one-period
bound. A counterexample is provided by a signed
complete graph, in which every pair of sites
is directly coupled with strength $+\Jc$ or
$-\Jc$.
For five sites, positive couplings along a
pentagon and negative couplings along the
inscribed pentagram %[Fig.~\ref{figbip}(d)]
allow a balanced W state to be generated
from any site in a single step of free evolution.
The resulting multiport, at one of the
uniform-mixing times, reproduces, up to complex
conjugation, that of Ref.~\cite{Markiewicz2021}.
Appendix~\ref{app:paley} extends this construction
to arbitrarily large numbers of sites.
All the input sites remain equivalent, but
the transition amplitudes between distinct
sites are no longer identical.
Unlike junctions, however, these networks
require direct couplings between every pair
of targets.

\paragraph{Launching from the hub.}
The bound does not apply to an excitation launched
from the hub, which lies in the symmetric sector:
with $J_+$ designed for perfect state transfer
between its ends, it reaches $\ket{\mathrm W_m}$ in
one step for any $m$. The hub is then a designated
input, and the obstruction comes from requiring the
targets themselves to serve as equivalent inputs.

\paragraph{Breaking the symmetry.}
The bound can also be lifted while retaining
the geometry of a junction.
Suitably redistributing the couplings of the
arms to the hub leaves the revival condition
unchanged and allows a balanced W state to be
generated on all the $m$ ends in a single
period, for any $m$.
The price paid is the loss of equivalent input
ports: for $m>2$, the excitation must be launched
from the distinguished end
(Appendix~\ref{app:arm}).
The construction also encompasses the branched
Krawtchouk chain of D'Amico, Lovett and Spiller
\cite{DLS2007}, in which the launching site
empties and the excitation is shared equally
among the other $m-1$ ends.

These examples highlight the architectural
trade-offs involved in lifting the one-period
bound. Symmetric junctions combine equivalent
input ports and sparse connectivity with
arbitrary arm lengths and a tunable revival
phase. As we shall show in Sec.~\ref{sec:wseveral},
interleaving revivals with local phase gates
allows the bound to be overcome while retaining
all these properties.

\section{Hahn junctions}\label{sec:hahn}

We now construct a family of junctions that
implement the multiport $V$ for any number of
arms $m$, any arm length $L$, and any relative
revival phase $0<\Delta<2\pi$.
The construction provides explicit expressions
for all the couplings and local fields in terms
of the recurrence coefficients of Hahn polynomials.

\subsection{Spectra and weights}\label{sec:spectra}

As shown in Sec.~\ref{sec:revival}, the design of
a junction exhibiting fractional revival amounts
to solving an inverse spectral problem.
The eigenvalues of the two effective chains
$J_+$ and $J_-$ must lie on two lattices with
the same spacing, whose relative offset
determines the distribution of the excitation
among the targets.

We take the lattice spacing as the unit of
energy, so that $T=2\pi$, and choose
\begin{equation}\label{spectra}
\operatorname{spec}J_+=\{0,1,\dots,L\},
\qquad
\operatorname{spec}J_-=\{k-\dd\}_{k=1}^{L},
\end{equation}
with $0<\dd<1$.
The corresponding revival phases are
\begin{equation}\label{hahnphases}
\theta_0=0,\qquad
\theta_1=-2\pi\dd,\qquad
\Delta=2\pi\dd.
\end{equation}
The parameter $\dd$ thus allows us to tune
the relative revival phase independently of
the number and length of the arms.

Since $J_-$ is obtained from $J_+$ by removing
its last row and column, their spectra must
interlace. This is precisely the case for
the choice \eqref{spectra}:
\begin{equation}\label{interlace}
0<1-\dd<1<2-\dd<\cdots<L-\dd<L.
\end{equation}
By the inverse spectral theorem for Jacobi
matrices \cite{Hochstadt1974}, these two spectra
determine a unique Jacobi matrix $J_+$ with
positive off-diagonal entries.

To construct this matrix explicitly, we use
the orthogonal polynomials associated with
$J_+$. Let
\begin{equation}\label{charpols}
P_{L+1}(x)=\prod_{k=0}^{L}(x-k),\quad
P_L(x)=\prod_{k=1}^{L}(x-k+\dd)
\end{equation}
be the characteristic polynomials of $J_+$
and $J_-$, respectively.
As shown in Appendix~\ref{app:block}, the
spectral weights at site $0$ are given by
\begin{equation}\label{weightsP}
w_s\propto
\frac{1}{P_L(s)P'_{L+1}(s)}.
\end{equation}
Evaluating these products gives
\begin{equation}\label{weights}
w_s\propto\binom{L}{s}
\frac{1}{\Gamma(s+\dd)\,
\Gamma(L-s+1-\dd)},
\qquad s=0,\dots,L.
\end{equation}

These are precisely the orthogonality weights
of the Hahn polynomials $Q_n(x;a,b,L)$
\cite{KLS} with parameters
\begin{equation}\label{hahnab}
a=-L-1+\dd,\qquad b=-L-\dd.
\end{equation}
Although both parameters are negative, they
belong to the range $a,b<-L$, in which the
Hahn weights have a constant sign and can
be normalized to give a positive measure
(Appendix~\ref{app:hahn}).

The couplings and fields of $J_+$ can therefore
be read off from the recurrence coefficients
of these Hahn polynomials.

\subsection{Couplings and fields}\label{sec:couplings}
The fields of the arm, on its sites $n=0,\dots,L-1$,
and its couplings $J_n$, $1\le n\le L-1$, are
\begin{align}
B_n&=\frac{(2L-n)(L-n-\dd)}{2(2L-2n-1)}
+\frac{n(L-n+\dd)}{2(2L-2n+1)},\label{Bn}\\
J_n^2&=\frac{n\,(2L-n+1)(L-n+\dd)(L-n+1-\dd)}
{4(2L-2n+1)^2},\label{Jn}
\end{align}
and at the hub, $n=L$ (Appendix~\ref{app:hahn}),
\begin{equation}\label{hub}
B_L=L\dd,\qquad
J_L^2=\tfrac12\,\dd(1-\dd)\,L(L+1),
\end{equation}
the physical hub coupling being $J_L/\sqrt m$.

\begin{figure}[tb]
\centering
\includegraphics{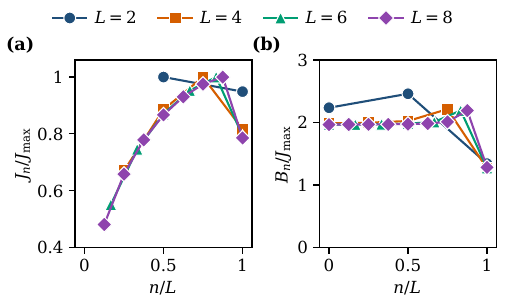}
\caption{(a) Couplings along the arm, the last
point being the hub coupling $J_L/\sqrt3$,
and (b) fields, the last point being the hub
field $B_L$, for $\dd=1/3$ and $L=2,4,6,8$,
in units of the largest coupling.}
\label{figS2}
\end{figure}

Figure~\ref{figS2} shows the couplings and fields
along the arm of the $\mathrm W_3$ junctions,
from \eqref{Bn}--\eqref{hub} with $\dd=1/3$,
for $L=2,4,6,8$; those with $L=2$ and $3$
are listed in Table~\ref{tab1}.

\begin{table}[tb]
\caption{The $\mathrm W_3$ junctions with $L=2$
and $L=3$ ($\dd=1/3$, $T=2\pi$).
Couplings and fields in the units of
\eqref{Bn}--\eqref{hub}; the last row is the
duration in units of the largest coupling.}
\label{tab1}
\centering\footnotesize\setlength{\tabcolsep}{4pt}
\begin{tabular}{@{}lcc@{}}
\toprule
 & $L=2$ & $L=3$\\
\midrule
couplings $J_1,\dots,J_{L-1}$ & $0.4969$ & $0.6110,\ 0.7857$\\
hub coupling $J_L/\sqrt3$ & $0.4714$ & $0.6667$\\
fields $B_0,\dots,B_{L-1}$ & $1.1111,\ 1.2222$ & $1.6000,\ 1.6222,\ 1.7778$\\
hub field $B_L$ & $0.6667$ & $1.0000$\\
$TJ_{\max}$ & $3.12$ & $4.94$\\
\bottomrule
\end{tabular}
\end{table}

\subsection{W states}\label{sec:wstates}
For $\dd=1/3$ and $m=3$ the junction produces
at $T=2\pi$ the state
\begin{equation}\label{W3output}
\frac{1}{\sqrt3}
\big(\ii,\e^{-\ii\pi/6},\e^{-\ii\pi/6}\big)
\end{equation}
on its three ends, a W state up to local phases,
whatever the arm length.
Figure~\ref{fig1}(b) shows the populations for $L=3$.
Similarly, with $\dd=1/2$ and four arms the
junction produces a $\mathrm W_4$ state, and
with $\dd=1/4$ and two arms a balanced Bell
state, both up to local phases.

\begin{figure}[tb]
\centering\includegraphics{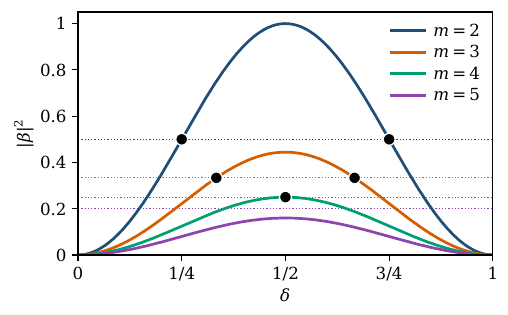}
\caption{Probability $|\beta|^2$ reaching each other end in one period as a function of $\dd$ for $m=2,\dots,5$ arms; the dotted lines are the balanced values $1/m$, reached (dots) at $\dd=1/4,1/3,1/2$ and at $1-\dd$ for $m=2,3,4$, and never for $m\ge5$. The maximum $4/m^2$, at $\dd=1/2$, is reached with Grover's reflection $2P-\id$ on the ends.}
\label{figbeta}
\end{figure}

With $\dd=1/2$ and any number of arms,
$\Delta=\pi$, and the evolution on the ends
is exactly $2P-\id$: the launching end keeps
the amplitude $2/m-1$, and each other end
receives $2/m$. Since
\begin{equation}\label{betadelta}
|\beta|^2=\frac{4}{m^2}\sin^2\pi\dd,
\end{equation}
whenever $\dd$ gives a balanced revival,
so does $1-\dd$ (Fig.~\ref{figbeta}).

\subsection{Relation to known chains}\label{sec:known}

The fields and couplings along the arms depend
on $L$ and $\dd$ but not on $m$. The number of
arms enters only through the physical hub coupling
$J_L/\sqrt m$. For given $L$ and $\dd$, the $m$-arm
junction can thus be constructed by assembling
$m$ halves of the corresponding two-arm junction,
with a common hub and appropriately rescaled
couplings to it.

The two-arm junction is a mirror-symmetric chain
of $2L+1$ sites exhibiting fractional revival
for every $0<\dd<1$. The revival is balanced
for $\dd=1/4$ or $3/4$, and becomes PST for
$\dd=1/2$.
The eigenvalues in its symmetric and antisymmetric
sectors are $\{0,\dots,L\}$ and
$\{k-\dd\}_{k=1}^L$, respectively.
Doubling the energies gives the bi-lattice
\begin{equation}\label{bilattice}
\{0,2,\dots,2L\}\cup
\{2-2\dd+2j\}_{j=0}^{L-1},
\end{equation}
which is precisely the spectrum of a
para-Krawtchouk chain in the normalization
of Refs.~\cite{VZ2012para,GVZ2016}.
Since a mirror-symmetric chain is uniquely
determined by its spectrum (Appendix~\ref{app:block}),
the two-arm junction is this para-Krawtchouk
chain with its energies divided by $2$.
Its revival at the two ends is characterized
by $|\beta|^2=\sin^2\pi\dd$, as follows
from \eqref{amp} with $m=2$.

In contrast to the full two-arm chain, its
symmetric sector $J_+$ does not exhibit PST
between its ends for $L\ge2$.
Indeed, PST requires mirror symmetry
\cite{Kay2010}, and a mirror-symmetric chain
with the spectrum $\{0,\dots,L\}$ has the
binomial weights $\binom Ls/2^L$.
The weights of $J_+$ instead satisfy
\begin{equation}\label{weightratio}
\frac{w_{s+1}}{w_s}
=\frac{(L-s)(L-s-\dd)}{(s+1)(s+\dd)},
\end{equation}
which cannot coincide with the binomial ratio
$(L-s)/(s+1)$ for all $s$ when $L\ge2$.

For the special case $\dd=1/2$, the Hahn
parameters are $a=b=-L-1/2$ and the weights
reduce to
\begin{equation}\label{weighthalf}
w_s=\binom{2L}{2s}\Big/2^{2L-1}.
\end{equation}
These weights are symmetric under $s\to L-s$,
so that the fields are uniform, $B_n=L/2$,
while \eqref{Jn}--\eqref{hub} give
\begin{equation}\label{Jhalf}
J_n^2=\frac{n(2L-n+1)}{16}\quad(n<L),
\qquad J_L^2=\frac{L(L+1)}{8}.
\end{equation}
The bi-lattice \eqref{bilattice} becomes the
uniform lattice $\{0,1,\dots,2L\}$, and the
two-arm junction reduces to the Krawtchouk
chain of $2L+1$ sites, with PST at $T=2\pi$
($\alpha=0$, $|\beta|=1$).

The $\mathrm W_4$ junction ($m=4$, $\dd=1/2$)
is thus assembled from four halves of a
Krawtchouk chain, while the $\mathrm W_3$
junction ($m=3$, $\dd=1/3$) is assembled
from three halves of a para-Krawtchouk chain.
Interestingly, the revival of the latter
chain at its two ends is not balanced:
$|\alpha|^2=1/4$ and $|\beta|^2=3/4$.

The arm itself is a Hahn chain:
$J_--(1-\dd)\id$ is the Jacobi matrix of
the Hahn polynomials $Q_n(x;b,a,L-1)$,
with the parameters $a$ and $b$ exchanged
and $L-1$ in place of $L$
(Appendix~\ref{app:hahn}).
The two effective chains $J_+$ and $J_-$
thus realize the two Hahn modules into
which the representation associated with
the para-Krawtchouk polynomials decomposes
\cite{Para}. In the $m$-arm junction,
the first occurs once and the second with
multiplicity $m-1$.

Finally, for $L=1$ the junction reduces to
a star of single spins.
Equations~\eqref{Bn}--\eqref{hub} give the
field $1-\dd$ on the ends, the field $\dd$
on the hub, and the coupling
$\sqrt{\dd(1-\dd)/m}$ between each end
and the hub.
Such a star has been studied as a switch
for state transfer \cite{Yung2011}.
For $m=4$ and $\dd=1/2$, the fields are
uniform, and an excitation initially
localized on any of the four outer spins
is shared equally among them at
$TJ=\pi/2$, yielding a $\mathrm W_4$
state up to signs.

\section{Junctions without a hub}\label{sec:nohub}

\begin{figure}[tb]
\centering\includegraphics{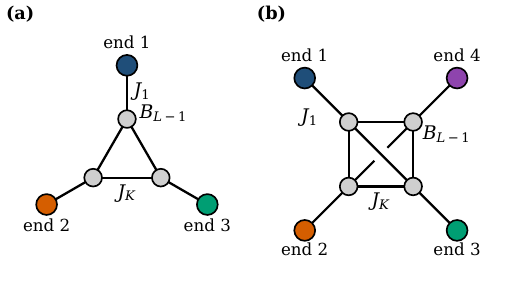}
\caption{Junctions without a hub, with arms of $L=2$ sites: (a) $m=3$, the last sites
forming a triangle, and (b) $m=4$, every pair of last sites coupled (the two
diagonals cross without a site). All arm couplings are $J_1$, all couplings between
last sites are $J_K$, and the last sites (gray) carry the field $B_{L-1}$; all other sites carry no field.}
\label{figS1}
\end{figure}

We now show that the same multiport can be realized
without a hub qubit. The network again consists of
$m$ identical arms of $L$ sites, but their last
sites are directly coupled to one another with
the same strength $J_K$, forming a complete
graph (Fig.~\ref{figS1}).
For $m=3$ the last sites form a triangle,
as in the star graphs with three legs of
Refs.~\cite{CT13,star}.
The couplings $J_n$ and fields $B_n$ along
the arms, determined below, differ from
those of the junctions with a hub,
Eqs.~\eqref{Bn}--\eqref{hub}.

\paragraph{Sectors.}
The rotation $C$ is still a symmetry.
For $L\ge2$, since the last site of arm $a$
is coupled to the last sites of all the
other arms, we have
\begin{equation}\label{nohubHlast}
\begin{split}H\ket{(L-1)^{(a)}}={}&B_{L-1}\ket{(L-1)^{(a)}}+J_{L-1}\ket{(L-2)^{(a)}}\\&+J_K\sum_{b\neq a}\ket{(L-1)^{(b)}},\end{split}
\end{equation}
and the identity
\begin{equation}\label{omegasum}
\sum_{a\neq b}\omega^{-k(a-1)}=m\,\delta_{k,0}-\omega^{-k(b-1)}
\end{equation}
gives
\begin{equation}\label{nohubHk}
\begin{split}
H\ket{L-1}_k={}&\big(B_{L-1}+(m\,\delta_{k,0}-1)J_K\big)\ket{L-1}_k\\
&+J_{L-1}\ket{L-2}_k\,,
\end{split}
\end{equation}
while the other sites are as in Appendix~\ref{app:block}. In each sector the network is therefore the arm, with the field $(m-1)J_K$ ($k=0$) or $-J_K$ ($k\neq0$) added on its last site. We denote these two chains of $L$ sites by $\mathcal J_+$ and $\mathcal J_-$. They differ by a rank-one term,
\begin{equation}\label{rankone}
\mathcal J_+=\mathcal J_-+
mJ_K\,\ket{L-1}\bra{L-1}\,.
\end{equation}
This relation also holds for $L=1$.
The first basis vector of each sector is again
$\ket{0}_k$, and the proofs of the revival and
balance conditions apply unchanged, with
$\mathcal J_\pm$ in place of $J_\pm$.
The network is invariant under all permutations
of the arms, so the symmetry argument applies
as well.

\paragraph{Spectra.}
As for the junctions with a hub, we take the
lattice spacing as the unit of energy, so that
$T=2\pi$, and choose
\begin{equation}\label{nohubspectra}
\operatorname{spec}\mathcal J_-=
\{\mu_s=s-\dd\}_{s=1}^L\,,\qquad
\operatorname{spec}\mathcal J_+=
\{\lambda_s=s\}_{s=1}^L\,,
\end{equation}
with $0<\dd<1$.
The two spectra interlace,
$\mu_1<\lambda_1<\mu_2<\dots<\mu_L<\lambda_L$,
as required by the positive rank-one perturbation
\eqref{rankone}.
Since $\mathcal J_+-\mathcal J_-$ has trace $mJ_K$,
\begin{equation}\label{JK}
mJ_K=\sum_{s=1}^L(\lambda_s-\mu_s)=L\dd\,,
\qquad J_K=\frac{L\dd}{m}\,.
\end{equation}
A uniform field can subsequently be removed
without changing the relative revival phase
$\Delta$.

\paragraph{Couplings and fields.}
The two chains differ only on their last site,
so the inverse problem is naturally posed there:
a chain is determined by its spectrum and the
spectral weights of either of its end sites.
With the spectra \eqref{nohubspectra}, the weights
of the last site of $\mathcal J_-$ are those of
the Hahn polynomials $Q_n(x;-\dd,\dd,L-1)$
\cite{KLS}, here with parameters larger than $-1$
and a positive weight, and $\mathcal J_-$, with
its sites numbered from the last one, is the
Jacobi matrix of these polynomials plus
$(1-\dd)\id$ (Appendix~\ref{app:hahn}).
In the labelling of Sec.~\ref{sec:junctions},
where $n=0$ is the free end, the coupling between
the sites $n-1$ and $n$ of each arm is therefore
\begin{equation}\label{nohubJ}
J_n^2=
\frac{n(2L-n)\big((L-n)^2-\dd^2\big)}
{4(2L-2n-1)(2L-2n+1)}\,,
\end{equation}
for $n=1,\dots,L-1$.
After removal of a uniform field, the local
fields vanish on all sites except the last
site of each arm, where
\begin{equation}\label{nohubB}
B_{L-1}=-\frac{(m-2)L\dd}{2m}.
\end{equation}
The shift does not change $\Delta=2\pi\dd$
at $T=2\pi$, as for the hub junction, so
$\dd=1/4,1/3,1/2$ give balanced W states
for $m=2,3,4$.

For $m=3$, $\dd=1/3$ and $L=2$, the network
has six qubits, with the coupling $0.4714$
along each arm, $J_K=2/9$ and the field
$-1/9$ on the triangle, and the W state
forms at $TJ_{\max}=2.96$.

\paragraph{One-site arms.}
For $L=1$ there are no arm couplings:
the network is the complete graph on $m$ sites,
with couplings $J_K=\dd/m$ and a uniform field.
This is the system of equally coupled modes
of \eqref{optical}, with $g=J_K$ and
$\Delta=mJ_KT$.
For $m=3$ and $\dd=1/3$, we recover the
three equally coupled qubits of
Ref.~\cite{Neeley2010}.
The balanced revival occurs at $J_KT=2\pi/9$,
that is, at $4/9$ of the duration
$\pi/(2J_K)$ of a two-qubit iSWAP gate,
in agreement with their experimental
W-state preparation protocol.
Reference~\cite{Jex1995} found the same time
for three equally coupled optical modes.
It also corresponds to instantaneous uniform
mixing for the quantum walk on $K_3$
\cite{Ahmadi2003}.

\paragraph{Two arms.}
For $m=2$ the field on the last sites vanishes,
and the network is a mirror-symmetric chain
of $2L$ sites without fields, with the couplings
given above on each half and $J_K=L\dd/2$
in the middle.
Its symmetric and antisymmetric sectors
are obtained by adding the fields $\pm J_K$
to the last site of the arm, as in the even
case of the mirror-symmetric chains of
Appendix~\ref{app:block}.
Doubling the energies, as in
Sec.~\ref{sec:known}, and shifting the
lowest eigenvalue to zero gives the bi-lattice
\begin{equation}\label{nohubbilattice}
\{0,2,\dots,2L-2\}\cup
\{2\dd,2+2\dd,\dots,2L-2+2\dd\}.
\end{equation}
Since a mirror-symmetric chain is uniquely
determined by its spectrum, we recover,
up to an overall energy shift, the
para-Krawtchouk chain with $N=2L-1$
and parameter $2\dd$, Eq.~(6.9) of
\cite{GVZ2016}, with its energies divided
by $2$.

The two constructions illustrate the flexibility
of the inverse spectral approach: the same
programmable multiport can be realized with
different network architectures.
While junctions with a hub retain a particularly
simple connectivity as the number of arms
increases, those without a hub offer an
alternative realization with a simpler
local field profile.

\section{W states in several periods}\label{sec:wseveral}

Repeating revival periods alone cannot overcome the
one-period bound, since
\begin{equation}\label{Vk}
V^k=\id+(\e^{-\ii k\Delta}-1)P
\end{equation}
has the same structure as $V$. Intervening phase gates
change the relative phases of the amplitudes, and hence
their interference during the next period.
Interleaving revival periods with local phase gates
allows balanced W states to be generated for any
number of targets while retaining the symmetry of
the junction. We determine here the minimum number
of periods required and show how this minimum can
be attained. It coincides with the
optimal query count for exact quantum search,
a correspondence highlighted in the companion
Letter \cite{Letter}.

\subsection{The least number of periods}\label{sec:price}

For an excitation launched from $t_1$, we define
the angle $\xi$ by
\begin{equation}\label{xi}
\cos\xi=|\psi_1|,\qquad 0\le\xi\le\pi/2,
\end{equation}
where $\psi_1=\langle t_1|\psi\rangle$ is the
amplitude on $t_1$.
This angle is the Fubini--Study distance
$d(\psi,t_1)$ between the states $\ket{\psi}$
and $\ket{t_1}$ \cite{BZ2017}; it satisfies
the triangle inequality, and phase gates
leave it unchanged, although they affect its
increase during the next period.

A period moves $\ket{t_1}$ itself by the angle
$\arccos|\langle t_1|V|t_1\rangle|$, where
\begin{gather}
|\langle t_1|V|t_1\rangle|
=\frac{|m-1+\e^{-\ii\Delta}|}{m}
\ge1-\frac2m=\cos2\vartheta,\label{t1Vt1}\\
\sin\vartheta=\frac1{\sqrt m},\qquad
\cos\vartheta=\sqrt{\frac{m-1}{m}}\,,\label{theta}
\end{gather}
with equality for $\Delta\equiv\pi$ modulo $2\pi$.
The triangle inequality and the invariance of
the distance under $V$ give
\begin{equation}\label{triangle}
\begin{split}
d(V\psi,t_1)
&\le d(V\psi,Vt_1)+d(Vt_1,t_1)\\
&=d(\psi,t_1)+d(Vt_1,t_1).
\end{split}
\end{equation}
Each period can therefore increase the angle
$\xi$ by at most $2\vartheta$, and after $k$
periods
\begin{equation}\label{psi1bound}
|\psi_1|\ge
\cos\big(\min(2k\vartheta,\pi/2)\big).
\end{equation}

A balanced state has
$|\psi_1|=\sin\vartheta=\cos(\pi/2-\vartheta)$,
so that $2k\vartheta\ge\pi/2-\vartheta$.
Its preparation thus requires at least
\begin{equation}\label{kappa}
\kappa(m)=
\Big\lceil\frac{\pi}{4\vartheta}-\frac12\Big\rceil
\end{equation}
periods, regardless of the choice of phase gates.

An exact quantum search for a single
marked item among $m$ candidates requires the
same minimum number of queries
\cite{Long2001,DH2009,BHMT2002}, a correspondence
developed in Ref.~\cite{Letter}.
The two counts coincide even though the free
operations differ: a search is charged for its
calls to the oracle, arbitrary unitaries between
them being free, whereas here the revival periods
are counted and the free gates leave
$\ket{t_1}$ invariant up to a phase.

Since $\kappa(m)=1$ exactly when $m\le4$,
the one-period bound is recovered as a special
case of \eqref{kappa}.
For large $m$,
$\kappa(m)\simeq(\pi/4)\sqrt m$.

The derivation relies only on
$|\langle t_1|V|t_1\rangle|$ and on the
invariance of $|\psi_1|$ under the intervening
gates. The bound therefore holds for every
network satisfying assumptions (a) and (b)
of Sec.~\ref{sec:symmetry}.
It remains valid even if arbitrary unitary
transformations are allowed on the other
targets between periods, together with a
phase gate on $t_1$.

We shall now show that this lower bound
is attained by Hahn junctions using phase
gates on the launching site alone.

\subsection{The junction with $\dd=1/2$}\label{sec:attain}
For every $m$ a Hahn junction attains this bound. For $m=2$, $3$ and $4$, $\kappa=1$, reached with $\dd=1/4$, $1/3$ and $1/2$. For $m\ge5$, the junction with $\dd=1/2$, for which $V=\id-2P$, attains it with phase gates on $t_1$ only. Since the gates act on $t_1$ only and a period treats all the ends alike, the protocol commutes with every permutation of the other targets. Their amplitudes, equal at the start (all zero), therefore remain equal, and the state remains in the plane spanned by $\ket{t_1}$ and by the uniform state $\ket{\mathrm W'}$ on the other targets, where
\begin{equation}\label{Wplane}
\ket{\mathrm W_m}=\sin\vartheta\ket{t_1}+\cos\vartheta\ket{\mathrm W'}.
\end{equation}

\begin{figure}[tb]
\centering\includegraphics{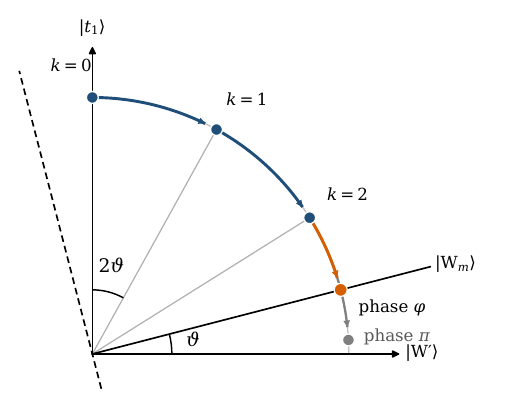}
\caption{The protocol \eqref{protocol} in the plane of $\ket{t_1}$ and
$\ket{\mathrm W'}$, for $m=16$ ($\vartheta=\arcsin\frac14$, $\kappa=3$). The
period $V=\id-2P$ reflects about the line orthogonal to $\ket{\mathrm W_m}$
(dashed), and the gate $O$ of phase $\pi$ about the line of $\ket{\mathrm W'}$, so
that each period followed by $O$ turns the state by $2\vartheta$. The dots show the
state, up to sign, after $k=0,1,2$ periods, each followed by the gate $O$. A third step with the phase $\pi$ would
overshoot the desired angle (gray).
The phase $\varphi$ of Eq.~\eqref{cosphikappa}
adjusts the last step so that
$|\psi_1|=\sin\vartheta$, yielding a balanced
W state up to local phases.
Since the phase $\varphi$ takes the state
out of the real plane, the last arc represents
only the change in the angle $\xi$.}
\label{figgrover}
\end{figure}
In this plane (Fig.~\ref{figgrover}), $V$ reflects about the line orthogonal to $\ket{\mathrm W_m}$, while the gate 
\begin{equation} 
O=\id-2\ket{t_1}\bra{t_1} \,,
\label{oracle}
\end{equation}
of phase $\pi$, reflects about the line of $\ket{\mathrm W'}$. The two lines make the angle $\pi/2-\vartheta$, so that the product of the two reflections turns the plane by $\pi-2\vartheta$, that is, by $2\vartheta$ up to a sign.
With phases $\pi$ the bound \eqref{psi1bound} is therefore saturated as long as $2k\vartheta\le\pi/2$, and after $k$ periods
\begin{equation}\label{psi1grover}
|\psi_1|=|\cos2k\vartheta|.
\end{equation}
As in exact amplitude amplification \cite{BHMT2002}, the last step is adjusted so that the balanced state is reached exactly; here only the phase gate is adjusted, $V$ being fixed by the junction. Let $\kappa=\kappa(m)\ge2$, give the phase $\pi$ to the gates that follow the first $\kappa-2$ periods, and use the gate
\begin{equation}
G_\varphi=\id +(\e^{\ii\varphi}-1)\,|t_1\rangle\langle t_1|
\label{Gphi}
\end{equation}
to give the phase $\varphi$ after period $\kappa-1$. (Note that $O=G_\pi$.) The output is
\begin{equation}\label{protocol}
V G_\varphi (VO)^{\kappa-2} V\ket{t_1}.
\end{equation}
After the first $\kappa-1$ periods, the state
is, up to a global phase,
$\cos\eta\ket{t_1}-\sin\eta\ket{\mathrm W'}$,
where $\eta=2(\kappa-1)\vartheta$.
Applying $G_\varphi$ followed by $V$ gives
the amplitude
\begin{equation}\label{psi1last}
\psi_1=\e^{\ii\varphi}\cos2\vartheta\cos\eta
+\sin2\vartheta\sin\eta.
\end{equation}
The condition $|\psi_1|^2=\sin^2\vartheta$
for a balanced revival then gives
\begin{equation}\label{cosphikappa}
\cos\varphi=
-\frac{\cos2\vartheta+\cos4\vartheta\,\cos2\eta}
{\sin4\vartheta\,\sin2\eta}\,;
\end{equation}
the other targets, being equivalent, share the remaining population equally. With $\varphi=\pi$ in \eqref{protocol}, the last period overshoots: by \eqref{psi1grover}, $|\psi_1|=|\cos2\kappa\vartheta|\le\sin\vartheta$, since $\pi/2-\vartheta\le2\kappa\vartheta<\pi/2+\vartheta$ by \eqref{kappa}. With $\varphi=0$, the last two periods cancel, since $V^2=\id$, and $|\psi_1|=\cos\big(2(\kappa-2)\vartheta\big)>\sin\vartheta$. Since $|\psi_1|$ depends continuously on $\varphi$, it equals $\sin\vartheta$ for some $\varphi$ between $0$ and $\pi$: the right-hand side of \eqref{cosphikappa} lies in $[-1,1]$, and the phase $\varphi$ exists for every $m\ge5$. For two periods ($5\le m\le10$), $\eta=2\vartheta$ and
\begin{equation}\label{cosphi2}
\cos\varphi=-\frac{m^3-8m^2+32m-32}{8(m-2)^2}\,,
\end{equation}
so that $\varphi\simeq2.398$ for $m=5$ and $\varphi\simeq2.605$ for $m=9$. Two periods are enough for $5\le m\le10$, three for $m\le20$, and eight for $m=100$ (Fig.~2 of Ref.~\cite{Letter}).

Even without adjusting the last phase, the
protocol yields a good approximation to a
balanced W state.
With phases $\pi$ only, the fidelity with
the closest W state up to local phases is
\begin{equation}\label{Fclosest}
\frac1m\Big(\sum_j|\psi_j|\Big)^2
=\sin^2(\xi+\vartheta).
\end{equation}
Choosing the period whose angle
$\xi=2k\vartheta$ is closest to
$\pi/2-\vartheta$ ensures a fidelity
of at least $\cos^2\vartheta=1-1/m$,
since successive angles are separated
by $2\vartheta$.
Thus the fidelity approaches unity as
the number of targets increases, even
without tuning the last phase.

We simulated the protocol on the Hahn junctions of parameter $\dd=1/2$, with $L=2$ and $3$, and $m=5$, $9$ and $16$, with the full Hamiltonian and the gate applied at $t=T,2T,\dots$: after $\kappa(m)$ periods the populations of the ends are $1/m$ and those of the other sites vanish, to rounding accuracy. Table~\ref{tabS1} gives the fidelity of the protocols with $m=5$ and $9$ ($L=2$) under disorder, timing errors and dephasing. For these protocols, which have a single gate between two periods, a Gaussian error of zero mean and standard deviation $\sigma$ on its phase gives the mean fidelity
\begin{equation}\label{Fphaseerror}
F=1-2p(1-p)\big(1-\e^{-\sigma^2/2}\big),\qquad p=\Big(1-\frac2m\Big)^2,
\end{equation}
where $p$ is the population of the launching end at the gate: $F=0.9994$ for $\sigma=0.05$, and $F=0.9977$ ($m=5$) and $0.9976$ ($m=9$) for $\sigma=0.1$.

\paragraph{Phase matching.} Instead of the last phase, one may adjust the parameter $\dd$ of the junction. Let the gate be $G_{-\Delta}$ of Eq.~\eqref{Gphi}, which multiplies the amplitude
on $t_1$ by $\e^{-\ii\Delta}$, the phase that a period gives to $\ket{\mathrm W_m}$.  In the plane \eqref{Wplane}, the period $V=\e^{-\ii\Delta P}$ and the gate $G_{-\Delta}=\e^{-\ii\Delta E_1}$ are then, up to global phases, rotations of the Bloch sphere by the same angle $\Delta$, about the axes of $\ket{\mathrm W_m}$ and of $\ket{t_1}$. Their product $G_{-\Delta}V$ is a rotation by $4\tilde\vartheta$ (Appendix~\ref{app:rotation}), where
\begin{equation}\label{thetatilde}
\sin\tilde\vartheta=\sin\frac\Delta2\,\sin\vartheta.
\end{equation}
For $\Delta=\pi$, $\tilde\vartheta=\vartheta$; a smaller $\sin(\Delta/2)$ slows the rotation down.

After $\kappa$ periods, each followed by the gate, the state
\begin{equation}\label{protocolLong}
\big(G_{-\Delta}V\big)^{\kappa}\ket{t_1}
\end{equation}
is $\ket{\mathrm W_m}$, up to a global phase, when\begin{equation}\label{thetamatch}
(2\kappa+1)\tilde\vartheta=\frac\pi2,
\end{equation}
that is, when
\begin{equation}\label{phasematching}
\sin^2\frac\Delta2=m\,\sin^2\frac{\pi}{4\kappa+2}.
\end{equation}
This condition, derived in Appendix~\ref{app:rotation}, is the phase matching of Long's exact search \cite{Long2001}, run backwards. The populations are already $1/m$ before the last gate, which only makes the phases of the ends equal.

Equation \eqref{phasematching} has a solution if and only if $\kappa\ge\kappa(m)$, and for $\kappa=1$ it is the balance condition \eqref{balance}: the balance condition is the first of a sequence of conditions, one for each number of periods. For $m=5$ and $9$, $\kappa=2$ and $\dd=0.243$ and $0.378$.

We simulated this protocol on Hahn junctions with $L=1$, $2$ and $3$ and up to $25$ arms, with the full Hamiltonian: after $\kappa$ periods the populations of the ends are $1/m$ and those of the other sites vanish, to rounding accuracy. For $m=5$ and $L=2$, the two periods are $1.5\%$ shorter at the same largest coupling, and the fidelities under the disorder $\sigma=0.05$, a timing error of $+5\%$ and the dephasing $\gamma T=0.25$ of Table~\ref{tabS1} are $0.947$, $0.937$ and $0.739$, instead of $0.959$, $0.935$ and $0.715$ for $\dd=1/2$.

\paragraph{Amplitude amplification.} The period $V=\e^{-\ii\Delta P}$ changes the phase of $\ket{\mathrm W_m}$ and the gate $G_\varphi=\e^{\ii\varphi E_1}$ that of $\ket{t_1}$. These are the two operations that amplitude amplification alternates \cite{BHMT2002}, on the initial state of a search and on its marked item. Run backwards, the protocol \eqref{protocol}, completed by a last gate on $t_1$ that makes the phases of the ends equal, and the protocol \eqref{protocolLong} are exact searches for $t_1$ \cite{Letter}, the first with Grover's phases \cite{Grover1997} except the adjusted one, the second with the phase matching of Long's search \cite{Long2001}. As in the search of Ref.~\cite{Roy2022}, the first protocol restricts one of the two operations to a sign change, here the period $V=\id-2P$. More general exact-search protocols with one fixed phase have been developed in Ref.~\cite{LiLi2023}. On the ends, the protocols are also exact uniform samplings by an alternating quantum walk on $K_m$ \cite{MarshWang2021,WangJiangLi2025}, the walk \eqref{VKm} being realized by the junction, and by \eqref{kappa} their optimality is exact rather than asymptotic: no alternation of walks on $K_m$ and phase gates, whatever the walk times and phases, takes an excitation from one vertex to the W state with fewer walks.

\subsection{Quantum signal processing}\label{sec:qsp}

The alternation of revival periods and local phase
gates also provides a physical realization of
quantum signal processing (QSP)
\cite{Low2016,LowChuang2017,Martyn2021}.
In QSP, a fixed $2\times2$ unitary, the signal
operator, depends on a parameter $a\in[-1,1]$,
and alternates with adjustable phase rotations.
The phases determine the polynomial transformation
of the signal effected by the sequence.

With phase gates on $t_1$ only, every $D_j$
in the products \eqref{products} is a gate
$G_{\varphi_j}$, and the dynamics is confined
to the two-dimensional subspace of
Eq.~\eqref{Wplane}.
For $\dd=1/2$, the correspondence with QSP
is exact. In the basis formed by $\ket{t_1}$
and $-\ket{\mathrm W'}$, a period is the
reflection
\begin{gather}
V=\begin{pmatrix}
a&\sqrt{1-a^2}\\
\sqrt{1-a^2}&-a
\end{pmatrix},\label{QSPV}\\
a=\langle t_1|V|t_1\rangle
=1-\frac2m=\cos2\vartheta,\label{QSPa}
\end{gather}
which is precisely the signal operator of QSP
in its reflection convention \cite{Martyn2021}.
The phase gates on $t_1$ implement, up to a
global phase, the rotations about the
corresponding Bloch axis.
Every QSP sequence with this signal operator
can thus be realized by a sequence of periods
and gates, up to a global phase, and conversely.
In our realization, the signal is set by the
number $m$ of arms.

For a fixed sequence of phases, the amplitude
$\langle t_1|\psi\rangle$ after $k$ periods
is a polynomial of degree at most $k$ in $a$.
With phases $\pi$, it is, in agreement with
\eqref{psi1grover}, the Chebyshev polynomial
\begin{equation}\label{chebyshev}
\pm T_k(a)=\pm\cos2k\vartheta.
\end{equation}

For general values of $\Delta$, the alternation
of periods and gates can be interpreted within
the framework of quantum singular value
transformation (QSVT)
\cite{GSLW2019,Martyn2021}.
The two operations are phase rotations associated
with the projectors $P$ and $E_1$,
namely $V=\e^{-\ii\Delta P}$ and
$G_\varphi=\e^{\ii\varphi E_1}$.
The operator
\begin{equation}\label{PE1}
PE_1=\frac1{\sqrt m}
\ket{\mathrm W_m}\bra{t_1}
\end{equation}
has a single nonzero singular value,
$s=1/\sqrt m$, which is the overlap between
the two states.
Our sequences implement a polynomial
transformation of this singular value,
with the rotations associated with $P$
restricted to a fixed phase $\Delta$.
The junction determines $s$ through the
number of arms $m$, and $\Delta$ through
the parameter $\dd$, while the local gates
provide the adjustable phases $\varphi_j$.

The amplitude $\psi_1=\langle t_1|\psi\rangle$
after $k$ periods, separated by gates
$G_{\varphi_j}$, remains a polynomial of
degree at most $k$ in $a$,
\begin{equation}\label{polya}
\psi_1=p(a),\qquad a=1-\frac2m,
\end{equation}
whose coefficients depend on $\Delta$ and
on the phases.
Similarly, the amplitude
$\langle\mathrm W_m|\psi\rangle$ after
$k$ periods, each followed by a gate,
is an odd polynomial of degree at most
$2k+1$ in $s=1/\sqrt m=\sin\vartheta$.

To see this, write this amplitude as
\begin{equation}\label{Wamplitude}
\bra{\mathrm W_m}
G_{\varphi_k}V\cdots G_{\varphi_1}V
\ket{t_1},
\end{equation}
and expand each period as
$V=\id+(\e^{-\ii\Delta}-1)P$
and each gate as
$G_\varphi=\id+(\e^{\ii\varphi}-1)E_1$.
Each term is then a product of the projectors
$P$ and $E_1$ between $\bra{\mathrm W_m}$
and $\ket{t_1}$.
It contains one factor
$\langle\mathrm W_m|t_1\rangle=s$
for each switch between the two states
along the product.

A product from $\ket{t_1}$ to
$\bra{\mathrm W_m}$ involves an odd number
of switches, at most $2k+1$.
In the same way, a product from $\ket{t_1}$
back to $\bra{t_1}$ involves an even number
of switches, at most $2k$, giving a polynomial
of degree at most $k$ in $s^2$, or equivalently
in $a=1-2s^2$, as in \eqref{polya}.

For $\Delta=\pi$ and phases $\pi$
(Fig.~\ref{figgrover}), the amplitude
\eqref{Wamplitude} is
\begin{equation}\label{chebyshevodd}
\pm T_{2k+1}\big(1/\sqrt m\big)
=\pm\sin\big((2k+1)\vartheta\big),
\end{equation}
which, up to a sign, is the success amplitude
of Grover's search after $k$ queries.

The state $\ket{\mathrm W_m}$ is reached,
up to a global phase, when this polynomial
transformation of the overlap has modulus one.
The two protocols of Sec.~\ref{sec:attain}
achieve this with the least number of periods,
the first one requiring a final phase gate
on $t_1$ to equalize the phases on the targets.

\paragraph{The bound and Chebyshev polynomials.}
In the plane, the bound \eqref{psi1bound} is
an extremal property of the Chebyshev polynomials.
The polynomial $p$ of \eqref{polya} satisfies
$|p(x)|\le1$ for $-1\le x\le1$, since the same
product of periods and gates, with the same phases,
remains unitary if
$|\langle t_1|\mathrm W_m\rangle|^2\equiv(1-x)/2$
takes any value between $0$ and $1$ (instead of
$1/m$).
Moreover, $|p(1)|=1$, since for $x=1$ the state
$\ket{t_1}$ is orthogonal to $\ket{\mathrm W_m}$,
and a period does not move it.
Let
\begin{equation}\label{qtheta}
q(\theta)=\mathrm{Re}\,
\frac{p(\cos\theta)}{p(1)},
\end{equation}
a real trigonometric polynomial of degree at
most $k$, with $|q|\le1$ and $q(0)=1$.
By the inequality of Bernstein and Szeg\H{o}
\cite{BE1995},
\begin{equation}\label{BS}
q'(\theta)^2+k^2q(\theta)^2\le k^2.
\end{equation}
Writing $f(\theta)=\arccos q(\theta)$, we have
$f(0)=0$ and, wherever $|q(\theta)|<1$,
\begin{equation}\label{fprime}
|f'(\theta)|
=\frac{|q'(\theta)|}{\sqrt{1-q(\theta)^2}}
\le k.
\end{equation}
For a nonconstant trigonometric polynomial,
the points where $|q(\theta)|=1$ are isolated.
By continuity, the resulting bound
$f(\theta)\le k\theta$ holds for all
$\theta\ge0$. Hence
\begin{equation}\label{Chebbound}
\begin{split}
|p(\cos\theta)|
&=\Big|\frac{p(\cos\theta)}{p(1)}\Big|\\
&\ge q(\theta)\ge\cos k\theta,
\qquad 0\le k\theta\le\frac\pi2,
\end{split}
\end{equation}
with equality for $p=T_k$.
At $\theta=2\vartheta$, this recovers
\eqref{psi1bound}, the bound being trivial
when $2k\vartheta\ge\pi/2$.
The argument of Sec.~\ref{sec:price} provides
a geometric counterpart of this extremal
property and extends it beyond the plane,
allowing independent phases on all the targets.

\paragraph{Errors on $\Delta$.}
The polynomial structure of QSP can also be
exploited to design sequences that are insensitive
to systematic errors, as in composite-pulse
techniques \cite{Low2016}.
Here the amplitudes after $k$ periods are
polynomials of degree at most $k$ in
$\e^{-\ii\Delta}$, and a sequence whose output
is stationary in $\Delta$, up to a global phase,
cancels at first order an error that changes
$\Delta$ and nothing else.

An error on the duration or on the common
coupling is of this kind on the complete graph,
the junction without a hub with one-site arms
(Sec.~\ref{sec:nohub}), where $\Delta=mgt$
by \eqref{optical}.
For three equally coupled qubits
\cite{Neeley2010}, an error of $\pm5\%$ gives
$1-F=2.4\times10^{-3}$ after the single period
with $\Delta=2\pi/3$.
A sequence of three periods with
$\Delta=3.327369$, separated by the phases
$2.210559$ and $4.213411$ on the launching
qubit, also generates a balanced W state
and cancels the error at first order.
The infidelity is at most $5.4\times10^{-5}$
for the same timing errors, at the expense
of a duration $4.8$ times longer.
This sequence was found numerically.

On junctions whose targets are not directly
coupled, however, a timing error does not
shift the relative revival phase $\Delta$
at first order. Instead, it produces leakage
from the target subspace.
Section~\ref{sec:robustness} shows how this
leakage can be cancelled at first order
by applying phase gates on all the targets.

\section{Routing and selective multiports}\label{sec:routing}

\subsection{Routing}\label{sec:route}

Universality ensures that arbitrary unitary
transformations can be implemented on the target
subspace (Sec.~\ref{sec:universality}).
Besides the preparation of W states, another
operation for which an explicit protocol can
be derived is routing: the transfer of an
excitation from one end, $t_1$, to another, $t_2$.
Since the state with no excitation is preserved
up to a phase, the protocol also transfers an
arbitrary qubit state from $t_1$ to $t_2$ when
all the other qubits are initially in their
ground state.
A final phase gate on $t_2$ compensates for
the known relative phase acquired during the
transfer.
The same junction thus operates as a quantum
router between any two of its ends, selected
solely by the phase gates.
A star of single spins has been proposed as such a switch,
the two nodes being selected by local potentials
\cite{Yung2011}.

For $m\ge3$, we use phase matching, as for
the preparation of W states (Sec.~\ref{sec:attain}).
After each period, we apply a phase $-\Delta$
to both $t_1$ and $t_2$, and no gate to the
other ends.
The protocol then commutes with the exchange
of $t_1$ and $t_2$ and with the permutations
of the other ends.
We introduce the states
\begin{equation}\label{pm}
\ket{\pm}=
\frac{\ket{t_1}\pm\ket{t_2}}{\sqrt2}
\end{equation}
and the uniform state $\ket{\mathrm W''}$
on the other $m-2$ ends, in terms of which
\begin{equation}\label{Wplus}
\ket{\mathrm W_m}=
\sin\vartheta_2\ket{+}
+\cos\vartheta_2\ket{\mathrm W''},
\qquad
\sin\vartheta_2=\sqrt{\frac2m}.
\end{equation}

Since $\ket{-}$ is orthogonal to
$\ket{\mathrm W_m}$, a period leaves it
unchanged, and after $k$ periods the gates
have multiplied it by $\e^{-\ii k\Delta}$.
In the plane of $\ket{+}$ and $\ket{\mathrm W''}$,
the period $V=\e^{-\ii\Delta P}$ and the gates,
which act there as
$\e^{-\ii\Delta\ket{+}\bra{+}}$,
are rotations of the Bloch sphere by the same
angle $\Delta$, about the axes of
$\ket{\mathrm W_m}$ and $\ket{+}$, respectively,
as in the phase-matching protocol.

Up to the factor $\e^{-\ii\Delta}$, their
product is a rotation by $4\tilde\vartheta_2$,
where
\begin{equation}\label{thetatilde2}
\sin\tilde\vartheta_2
=\sin(\Delta/2)\sin\vartheta_2
\end{equation}
(Appendix~\ref{app:rotation}, with
$\vartheta_2$ in place of $\vartheta$).
If $4k\tilde\vartheta_2=2\pi$, the product
of $k$ such rotations is a rotation by $2\pi$,
which is $-\id$ on the plane.
After $k$ periods, the plane has therefore
been multiplied by $-\e^{-\ii k\Delta}$,
and $\ket{-}$ by $\e^{-\ii k\Delta}$.
The state $\ket{t_1}=(\ket{+}+\ket{-})/\sqrt2$
is then mapped to
\begin{equation}\label{routed}
-\e^{-\ii k\Delta}
\frac{\ket{+}-\ket{-}}{\sqrt2}
=-\e^{-\ii k\Delta}\ket{t_2}.
\end{equation}
The excitation has thus been transferred
from $t_1$ to $t_2$, and likewise from
$t_2$ to $t_1$.
The transfer results from the relative phase
of $\pi$ acquired by the symmetric and
antisymmetric components.

On the ends, the protocol is a search with two marked
vertices, the sender and the receiver, on the complete
graph $K_m$ of Eq.~\eqref{VKm}.
Quantum-walk searches with two marked vertices are known
to transfer a state from one to the other
\cite{HeinTanner2009,StefanakSkoupy2016}, exactly so for
coined walks on the complete graph with loops
\cite{StefanakSkoupy2016}.

The condition $4k\tilde\vartheta_2=2\pi$
reads
\begin{equation}\label{routingmatch}
\sin^2\frac\Delta2
=\frac m2\,\sin^2\frac{\pi}{2k},
\end{equation}
and it has a solution if and only if
$\sin(\pi/2k)\le\sin\vartheta_2$, that is,
$k\ge\pi/(2\vartheta_2)$.
The minimum number of periods for this
phase-matched protocol is therefore
\begin{equation}\label{kroute}
k_{\mathrm r}(m)=
\Big\lceil\frac{\pi}{2\vartheta_2}\Big\rceil.
\end{equation}
It is two for $m=3$ and $4$, three for
$5\le m\le8$, four for $9\le m\le13$,
five for $14\le m\le20$, and twelve for
$m=100$.

For $m=2$, Eqs.~\eqref{routingmatch}
and \eqref{kroute} also give the correct
result: $\dd=1/2$ and one period, corresponding
to perfect state transfer on the two-arm
chain (Sec.~\ref{sec:known}).
For $m=3$ and $4$, choosing $\dd=1/3$ and
$1/2$, respectively, gives the junctions
on which one period produces a balanced
W state.
The same junction thus prepares the W state
in one period and routes the excitation
in two.

For large $m$, the number of periods scales
as $k_{\mathrm r}(m)\sim(\pi/2\sqrt2)\sqrt m$.
Asymptotically, this routing protocol thus
requires only a factor $\sqrt2$ more periods
than the optimal protocol for the preparation
of W states.
It is then shorter by the same factor than a transfer
through the uniform state, by a sampling from $t_1$
followed by the inverse of a sampling from $t_2$, which
is how alternating walks transfer a state exactly between
two vertices of the graphs with integer Laplacian
eigenvalues in Ref.~\cite{WangJiangLi2025}.

The general bound of Sec.~\ref{sec:price}
gives only $k\ge\pi/(4\vartheta)$, since
the excitation must leave $t_1$ completely.
Whether \eqref{kroute} remains optimal
when independent phase gates on all the
targets are allowed is an open question.
Numerical optimization over these phases
and over $\Delta$, for $m\le16$, suggests
that this is indeed the case.

We simulated the phase-matched routing protocol
using the full Hamiltonian of Hahn junctions
with $L=1$, $2$ and $3$ and
$m=3$, $4$, $5$, $6$, $9$ and $16$.
After $k_{\mathrm r}(m)$ periods, the population
of $t_2$ is one and those of all the other
sites vanish, to rounding accuracy.

\subsection{Selective multiports}\label{sec:selective}

Routing is the first of a family of programs in which
the phase gates select a subset of the ends.
Let $S$ be a set of $r$ ends, with $1\le r<m$, and let
each period be followed by the same phase $\varphi$ on
the ends of $S$, and by no gate on the other ends.
This layer of gates is $\e^{\ii\varphi E_S}$, where
$E_S=\sum_{j\in S}E_j$ is the projector on the ends of $S$.

Let $\ket{\mathrm W_S}$ and $\ket{\mathrm W_{\bar S}}$ denote
the uniform states on the ends of $S$ and on the $m-r$
other ends, and $P_S$ and $P_{\bar S}$ the projectors on
these states.
Then
\begin{equation}\label{WS}
\ket{\mathrm W_m}=
\sin\vartheta_r\ket{\mathrm W_S}
+\cos\vartheta_r\ket{\mathrm W_{\bar S}},
\quad
\sin\vartheta_r=\sqrt{\frac rm},
\end{equation}
which is Eq.~\eqref{Wplane} for $r=1$ and
Eq.~\eqref{Wplus} for $r=2$. In the language of quantum search, the gates mark the $r$ ends of $S$, and
the plane of $\ket{\mathrm W_S}$ and $\ket{\mathrm W_{\bar S}}$ is that of
amplitude amplification with $r$ marked items among $m$ \cite{BHMT2002},
$\sin^2\vartheta_r=r/m$ being the fraction of marked items. The selective
multiports differ from a search in two respects: they act on every state of
the ends of $S$, not only on $\ket{\mathrm W_S}$, and after the $k$ periods
they bring every state of the plane back to itself, up to a sign, instead of
ending on the marked subspace.

As for routing, the ends split into three sectors.
The states on $S$ orthogonal to $\ket{\mathrm W_S}$ are
left unchanged by a period and multiplied by
$\e^{\ii\varphi}$ by the gates.
The states on the other ends orthogonal to
$\ket{\mathrm W_{\bar S}}$ are left unchanged by both.
In the plane of $\ket{\mathrm W_S}$ and
$\ket{\mathrm W_{\bar S}}$, the period and the gates are
rotations of the Bloch sphere, by $\Delta$ about the axis
of $\ket{\mathrm W_m}$ and by $-\varphi$ about that of
$\ket{\mathrm W_S}$.
Up to the factor $\e^{\ii(\varphi-\Delta)/2}$, their product
is a rotation by an angle $\gamma$ given by
(Appendix~\ref{app:rotation})
\begin{equation}\label{selgamma}
\cos\frac\gamma2
=\cos\frac\Delta2\cos\frac\varphi2
-\cos2\vartheta_r\,\sin\frac\Delta2\sin\frac\varphi2 .
\end{equation}

If $k\gamma=2\pi l$ for an integer $l$, the product of $k$
such rotations is $(-1)^l\,\id$ on the plane, and the two sets of ends are decoupled at the
end of the sequence:
\begin{equation}\label{selective}
\big(\e^{\ii\varphi E_S}V\big)^k
=\e^{\ii k\varphi}\,V_S(\Delta_S)
\oplus V_{\bar S}(\Delta_{\bar S}).
\end{equation}
Here $V_S(\Delta_S)=\id_S+(\e^{-\ii\Delta_S}-1)P_S$ is the
symmetric multiport \eqref{Vdef} of the $r$ ends of $S$,
$V_{\bar S}(\Delta_{\bar S})$ is that of the other ends, and
\begin{equation}\label{DeltaS}
\Delta_S=\frac{k(\Delta+\varphi)}2+l\pi,
\qquad
\Delta_{\bar S}=\frac{k(\Delta-\varphi)}2+l\pi .
\end{equation}
The ends of $S$ are then decoupled from the others, and
the junction acts on them as their symmetric multiport
with the relative phase $\Delta_S$, for every state of
these ends.
In terms of quantum signal processing
(Sec.~\ref{sec:qsp}), the gates are
phase rotations associated with the projector $E_S$,
and the singular value transformed is the unique
nonzero singular value
$\langle\mathrm W_m|\mathrm W_S\rangle=\sqrt{r/m}$
of the operator $PE_S$.

\paragraph{Reflections.}
With $\varphi=-\Delta$, the gates of the routing protocol,
Eq.~\eqref{selgamma} gives $\gamma=4\tilde\vartheta_r$, where
$\sin\tilde\vartheta_r=\sin(\Delta/2)\sin\vartheta_r$,
and $l=1$ gives $\Delta_S\equiv\pi$ modulo $2\pi$.
The junction then acts on $S$ as the reflection
$\id_S-2P_S$, up to the phase $\e^{-\ii k\Delta}$, provided
\begin{equation}\label{selmatch}
\sin^2\frac\Delta2=\frac mr\,\sin^2\frac{\pi}{2k},
\end{equation}
which requires $k\ge\pi/(2\vartheta_r)$ periods.
For $r=2$, this is the routing of Sec.~\ref{sec:route}.
For $r=4$, the reflection is balanced: an excitation
launched from one of four chosen ends is shared equally
among them, and all the other ends are left empty.
The junction with $\dd=1/2$ does so on any four of its
ends in two periods if it has eight arms, and in three
if it has sixteen.

A W state on $r$ of the $m$ ends, prepared from one of
them, has $|\psi_1|=1/\sqrt r$.
By the bound \eqref{psi1bound}, it requires at least
$\arccos(1/\sqrt r)/(2\vartheta)$ periods, whatever the
gates: three for four of sixteen ends.

\paragraph{Half of the ends.}
Consider a junction with an even number $m$ of arms
and $\dd=1/2$.
When $S$ contains half of the ends ($r=m/2$),
the relative phase $\Delta_S$ can be chosen at will.
In this case $\cos2\vartheta_r=0$ and $\cos(\Delta/2)=0$,
so that $\gamma=\pi$ for every $\varphi$ by
Eq.~\eqref{selgamma}, and two periods suffice.
Indeed, $V=\id-2P$ then exchanges $\ket{\mathrm W_S}$ and
$-\ket{\mathrm W_{\bar S}}$ and leaves the two other
sectors unchanged, so that $VE_SV=E_S-P_S+P_{\bar S}$ and
\begin{equation}\label{halfends}
V\,\e^{\ii\varphi E_S}\,V
=\e^{\ii\varphi}\,V_S(\varphi)\oplus V_{\bar S}(-\varphi).
\end{equation}

\begin{figure}[tb]
\centering\includegraphics{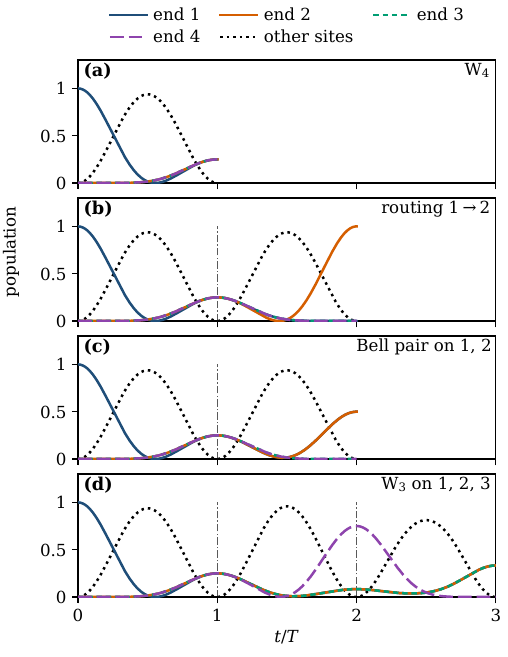}
\caption{One junction, four programs: populations of the ends
and of all the other sites (hub included) for the Hahn junction
with $m=4$, $L=2$ and $\dd=1/2$ (nine qubits), computed with
the full Hamiltonian, the excitation being launched from end~1.
Only the phase gates on the ends, applied at the revival times
(vertical lines), change from one panel to the next.
(a)~No gate: $\mathrm W_4$ state in one period.
(b)~Phase $\pi$ on ends 1 and 2: routing from end~1 to end~2.
(c)~Phase $\pi/2$ on ends 1 and 2: Bell pair on these ends.
(d)~Phases $\pi+\arccos\frac13$ on end~1 and $\pi$ on end~4
after the first period, and $\pi$ on end~1 and
$\pi-\arccos\frac13$ on end~4 after the second:
$\mathrm W_3$ state on ends 1, 2 and 3
(Appendix~\ref{app:rotation}).
Curves that coincide are drawn on top of one another.}
\label{figprograms}
\end{figure}

With four arms, this is the junction that generates the
$\mathrm W_4$ state in one period.
Two periods separated by the phase $\varphi$ on two of its
ends act as a beam splitter between these two ends: an
excitation launched from one of them stays there with
probability $\cos^2(\varphi/2)$ and is transferred to the
other with probability $\sin^2(\varphi/2)$.
The phase $\varphi=\pi$ gives the routing of
Sec.~\ref{sec:route}, and $\varphi=\pm\pi/2$ a Bell pair
on the two chosen ends, up to a local phase [Figs.~\ref{figprograms}(b) and (c)].
For a nontrivial beam splitter, no sequence of periods
and gates is shorter, since a single period spreads
the excitation equally over all the other ends.

With six arms, $\varphi=\pm2\pi/3$ gives a $\mathrm W_3$
state on any three ends, and with eight arms,
$\varphi=\pi$ gives the $\mathrm W_4$ state on any four
ends obtained above.

\paragraph{Two-level rotations.}
On the four-arm junction, the beam splitter between the two
ends of $S$ also acts on the two other ends, as
$V_{\bar S}(-\varphi)$ in Eq.~\eqref{halfends}. This action
can be cancelled. Let $D$ be the phase $\pi$ on one of the
two other ends. It exchanges $\ket{\mathrm W_{\bar S}}$ with
the antisymmetric state of these two ends: placed between
two such gates, a pair of periods gives the antisymmetric
state the phase that it otherwise gives to
$\ket{\mathrm W_{\bar S}}$. On $\bar S$, two pairs of
periods, one of them between two gates $D$, thus give both
states the same phase, while on $S$, where $D$ acts
trivially, they add up:
\begin{equation}\label{givens}
\big(V\e^{\ii\varphi E_S}V D\big)^2
=\e^{2\ii\varphi}\,V_S(2\varphi)\oplus\e^{\ii\varphi}\,\id_{\bar S}.
\end{equation}
Four periods thus act on the two ends of $S$ as a beam
splitter with transfer probability $\sin^2\varphi$, and on
the two other ends as a common phase, which phase gates
remove. Together with phase gates on the ends of $S$, they
give every unitary transformation of these two ends, the
two others being left unchanged. Any pair of ends can be
chosen, and the decomposition of a unitary into two-level
rotations \cite{Reck1994,Clements2016} then gives every
transformation of the four ends in at most $24$ periods.
This explicit bound is far above the four periods that
sufficed numerically for every target tested
(Sec.~\ref{sec:nperiods}).

\paragraph{Three and four arms.}
The junctions with three and four arms that generate a W
state in one period also generate one on every subset of
their ends, from any end of the subset.

On the junction with four arms and $\dd=1/2$, the W state
forms on the four ends in one period, on any two ends
in two, and on any three ends in three.
On the junction with three arms and $\dd=1/3$, it forms
on the three ends in one period, and a Bell pair forms on
any two ends in three.
In the two cases that take three periods, two do not
suffice; the gates and the proof are given in
Appendix~\ref{app:rotation}. Figure~\ref{figprograms} shows the programs on the junction
with four arms and $L=2$.

We simulated these programs using the full Hamiltonian of
Hahn junctions with $L=1$, $2$ and $3$.
The populations are those stated above, and those of all
the other sites vanish, to rounding accuracy.
For the Bell pair on the junction with four arms and
$L=2$, a network of nine qubits, the two periods last
$100$\,ns at $J_{\max}/2\pi=10$\,MHz.
Its fidelities under the disorder $\sigma=0.05$, a timing
error of $\pm5\%$ and the dephasing $\gamma T=0.25$ of
Table~\ref{tabS1} are $0.941$, $0.929$ and $0.717$,
respectively (Appendix~\ref{app:num}).

\section{Durations and robustness}\label{sec:exp}

\begin{table*}[tb]
\centering
\begin{tabular}{l|ccc|cc|ccc}
 & \multicolumn{3}{c|}{disorder $\sigma$}
 & \multicolumn{2}{c|}{timing $|\tau|$}
 & \multicolumn{3}{c}{dephasing $\gamma T$}\\
device & $0.05$ & $0.10$ & $0.20$ & $5\%$ & $10\%$
& $0.25$ & $0.5$ & $1$\\ \hline
junction, $L=2$   & 0.977 & 0.910 & 0.703 & 0.976 & 0.906 & 0.864 & 0.750 & 0.577\\
junction, $L=3$   & 0.968 & 0.881 & 0.622 & 0.964 & 0.862 & 0.851 & 0.727 & 0.540\\ \hline
5 arms, 2 periods & 0.959 & 0.850 & 0.545 & 0.935 & 0.769 & 0.715 & 0.523 & 0.301\\
9 arms, 2 periods & 0.970 & 0.890 & 0.629 & 0.958 & 0.850 & 0.731 & 0.545 & 0.324
\end{tabular}
\caption{Fidelity $F$ of the output with the ideal state
for the two $\mathrm W_3$ junctions ($m=3$, $\dd=1/3$,
one period) and for the protocols of
Sec.~\ref{sec:attain} with two periods
($\dd=1/2$, $L=2$).
Disorder values are averages over $4000$ realizations.
The timing values are the same for $\tau=\pm|\tau|$:
for the $\mathrm W_3$ junctions,
$F=|\sum_s w_s\e^{-\ii\tau T\lambda_s}|^2$
is even in $\tau$ ($w_s$ being the spectral weights
of the full Hamiltonian at the launching site),
and for the protocols this is checked numerically.
For the protocols, $\gamma T$ refers to one period.}
\label{tabS1}
\end{table*}

\subsection{Durations, resources and phase gates}
\label{sec:durations}

\paragraph{Durations.}
For the $\mathrm W_3$ junctions with $L=2$ and $3$,
whose parameters are listed in Table~\ref{tab1},
the evolution lasts
\begin{equation}\label{TJmax}
TJ_{\max}=3.1\quad\text{and}\quad4.9
\end{equation}
in units of the inverse largest coupling.
This is less than PST across the same number
of couplings on a Krawtchouk chain, which takes
\begin{equation}\label{TKrawtchouk}
TJ_{\max}=\frac{\pi}{2}\sqrt{L(L+1)}
=3.8\quad\text{and}\quad5.4.
\end{equation}
For a maximum coupling $J_{\max}/2\pi=10$\,MHz,
the W-state preparation times are $50$ and $79$\,ns,
respectively, comparable to the preparation time
of about $56$\,ns for the Bell state of Wang
\emph{et al.}\ \cite{Wang2026}.
The fields are of order $2\pi\times20$\,MHz,
but only their differences matter, and these
do not exceed $2\pi\times11.2$\,MHz.

\paragraph{Resources.}
The hub of a three-arm junction has three
neighbours, like the nodes of degree three
of the heavy-hexagon lattice \cite{Chamberland2020},
and the parameters of this junction are within
the range of couplings and detunings used in
Ref.~\cite{Wang2026}.
The hub of an $m$-arm junction has $m$ neighbours,
a connectivity provided by square grids for
$m\le4$.
More generally, a junction with $m$ arms of
$L$ sites has $mL+1$ spins and $mL$ couplings,
and its ends are $2L$ couplings apart.

For $\dd=1/2$, $m\ge3$ and $L\ge2$,
the largest physical coupling is
$J_{\max}=J_{L-1}$, and a period lasts
\begin{equation}\label{TJhalf}
TJ_{\max}=\frac{\pi}{2}\sqrt{(L-1)(L+2)},
\end{equation}
independently of $m$.
This gives $3.14$, $4.97$ and $6.66$ for
$L=2$, $3$ and $4$, respectively.
The total duration of the $\kappa(m)$ periods
of the protocol with $\dd=1/2$ of
Sec.~\ref{sec:attain} thus scales as
\begin{equation}\label{Ttotal}
T_{\mathrm{total}}\sim
\frac{\pi^2}{8}\frac{L\sqrt m}{J_{\max}},
\end{equation}
for large $L$ and $m$, neglecting the
duration of the phase gates.

\paragraph{Phase gates.}
A phase gate on an end is a rotation of its
qubit about the $z$ axis.
On a processor with fixed couplings, it can
be implemented by a detuning pulse: the field
on the end is shifted by $-\Omega$ during
$t_p=\varphi/\Omega$, while the Hamiltonian
of the junction continues to act.

For the two-period protocols of
Sec.~\ref{sec:attain} with $m=5$ and $9$
($L=2$), simulations with rectangular detuning
pulses on the launching end give
$1-F=1.2\times10^{-2}$, $2.0\times10^{-3}$
and $4.9\times10^{-4}$ for
$\Omega/J_{\max}=20$, $50$ and $100$,
respectively, that is,
$1-F\simeq5(J_{\max}/\Omega)^2$.
At $J_{\max}/2\pi=10$\,MHz and
$\Omega=50J_{\max}$, the pulse duration
is about $0.8$\,ns.

On a processor whose couplings are activated
by phase-controlled parametric drives
\cite{Roy2025}, the intermediate phase gates
can instead be implemented virtually. Indeed,
\begin{equation}\label{frame}
\begin{split}
\e^{-\ii tH}\,\e^{\ii\varphi E_j}
&=\e^{\ii\varphi E_j}\,\e^{-\ii tH_\varphi},\\
H_\varphi
&=\e^{-\ii\varphi E_j}H\,\e^{\ii\varphi E_j},
\end{split}
\end{equation}
and $H_\varphi$ differs from $H$ only by
the phase factors $\e^{\pm\ii\varphi}$ in
the coupling between end $j$ and its neighbour.

The phase gate can thus be absorbed into a
change of the drive phase for this coupling
during the subsequent periods.
The accumulated phases on the ends are
accounted for at the end of the sequence,
as in the implementation of virtual $Z$
gates on fixed-frequency qubits
\cite{McKay2017}.
We verified this equivalence numerically
for protocols with two and three periods.

\subsection{Robustness}\label{sec:robustness}

\paragraph{Disorder, timing and dephasing.}
For the $\mathrm W_3$ junctions with $L=2$ and $3$,
we consider static disorder of the form
\begin{equation}\label{disorder}
J\to J(1+\epsilon),\qquad
B\to B+\zeta J_{\max},
\end{equation}
where $\epsilon$ and $\zeta$ are independent
Gaussian variables of zero mean and standard
deviation $\sigma=0.05$, drawn independently
for each coupling and field.
The resulting mean fidelities with the ideal
output $\psi_T$ are
\begin{equation}\label{fidelity}
F=\overline{|\langle\psi_T|\psi\rangle|^2}
=0.977\quad\text{and}\quad0.968.
\end{equation}
A timing error of $\pm5\%$ gives fidelities
of $0.976$ and $0.964$.

Pure dephasing at rate $\gamma$ on every site
gives fidelities of $0.864$ and $0.851$ at
$\gamma T=0.25$.
At $J_{\max}/2\pi=10$\,MHz, this corresponds
to dephasing times $1/\gamma$ of $0.2$ and
$0.3$\,\textmu s for the coherences between sites.
The single-qubit dephasing time is
$T_\phi=2/\gamma$ (Appendix~\ref{app:num}).
For $T_\phi=40$\,\textmu s, the infidelities
are only $1.5\times10^{-3}$ and $2.6\times10^{-3}$.

\begin{figure}[tb]
\centering\includegraphics{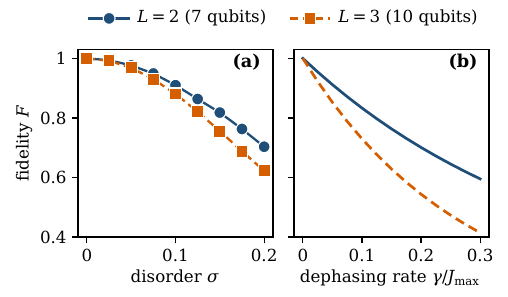}
\caption{Fidelity of the output state for the $\mathrm W_3$ junctions with $L=2$ (7 qubits) and $L=3$ (10 qubits) under (a) static disorder of relative width $\sigma$ on couplings and fields, averaged over $4000$ realizations, and (b) pure dephasing at rate $\gamma$ on every site, in units of the largest coupling.}
\label{figS3}
\end{figure}

The two-period protocols of Sec.~\ref{sec:attain}
with $\dd=1/2$ and $5$ and $9$ arms give mean
fidelities of $0.959$ and $0.970$ under the
same static disorder.
Table~\ref{tabS1} and Fig.~\ref{figS3} give
the fidelities for larger errors, and
Appendix~\ref{app:num} describes the
numerical methods.

\paragraph{Timing errors and the echo.}
Phase gates also protect the junctions against
timing errors. Suppose that every period lasts
$T(1+\tau)$ instead of $T$, with the same small
relative error $\tau$ each time.
With $U=\e^{-\ii TH}$ the ideal period, a period
is then
\begin{equation}\label{Utau}
U\e^{-\ii\tau TH}\simeq U(\id-\ii\tau TH).
\end{equation}
The error term depends on how $H$ acts on the ends.
For a junction with $L\ge2$, the action of $H$
on end $j$ is, by Eq.~\eqref{Hbulk} with $n=0$,
\begin{equation}\label{Hend}
H\ket{t_j}=B_0\ket{t_j}+J_1\ket{1^{(j)}}.
\end{equation}
Here $B_0$ is the field on the ends, the same
for all of them, and $J_1$ the coupling of an
end to its neighbour $1^{(j)}$.
The first term only multiplies all the ends
by the same phase, so that the error does not
change the relative phase $\Delta$ at first
order.
The second term produces leakage from the
target subspace. For an excitation launched
from one end, the amplitude of this leakage
has modulus $|\tau|TJ_1$ to first order,
and the resulting infidelity is
\begin{equation}\label{timingloss}
1-F\simeq(\tau TJ_1)^2,
\end{equation}
as in state transfer \cite{KKT2025}.

A phase $\pi$ on every end refocuses this leakage,
as a $\pi$ pulse refocuses dephasing in a spin
echo \cite{Hahn1950}.
Conjugation by this layer of phase gates
reverses the sign of the couplings between
the ends and their neighbours, and therefore
of the leakage term in \eqref{Hend}.
It leaves the ideal revival operator unchanged
on the target subspace.

In operator form, let $E=\sum_jE_j$ be the
projector on the ends and $D_\pi=\id-2E$
the layer of phase gates \eqref{Dgate}
with all the phases equal to $\pi$.
Since the ends are not directly coupled
and carry the same field, we have
$EHE=B_0E$, and hence
\begin{equation}\label{echoid}
D_\pi HE=(H-2B_0\id)E.
\end{equation}
The revival, $UE=EUE$, gives
$D_\pi UE=-UE$, and $H$ commutes with $U$.
Over two periods separated by $D_\pi$,
the term of first order in $\tau$ is therefore
\begin{equation}\label{echofirst}
\begin{split}
&-\ii\tau T\,(UHD_\pi U+UD_\pi UH)E\\
&\quad=-\ii\tau T
\big[-U^2HE+U^2HE-2B_0U^2E\big]\\
&\quad=-2\ii\tau TB_0\,UD_\pi UE.
\end{split}
\end{equation}
The leakage terms $U^2HE$ of the two periods
cancel, and what remains is $-2\ii\tau TB_0$
times the ideal operation $UD_\pi UE$,
for every state of the ends: a global phase.
Hence
\begin{equation}\label{echoloss}
1-F=O(\tau^4)
\end{equation}
for every input in the target subspace:
the echo protects the operation of the
multiport, not only one of its outputs.

With different errors in the two periods,
only their common part is cancelled.
The argument uses only the revival and
the condition $EHE=B_0E$.
It therefore applies irrespective of the
topology of the underlying network.
We checked it numerically on the Hahn
junctions with $L=1$ to $4$, on junctions
without a hub with $L\ge2$, and on the
junction with a distinguished arm.

Since
\begin{equation}\label{Vhalf}
V(\Delta/2)^2=V(\Delta),
\end{equation}
two periods of the junction with $\dd/2$,
separated by the phase $\pi$ on the ends,
act on them as one period of the junction
with $\dd$, up to a global phase.
To protect a prescribed multiport $V(\Delta)$
by this two-period echo, we therefore use
the junction with $\dd/2$.
In particular, two periods of the junction
with $\dd=1/2$, separated by $D_\pi$,
give the identity on the ends, up to a
global phase.

For $\mathrm W_3$ with $L=2$, two periods
of the junction with $\dd=1/6$ thus give
the state that the junction with $\dd=1/3$
gives in one, with $1-F=4.3\times10^{-4}$
instead of $2.4\times10^{-2}$ for a $5\%$
timing error, in $97$ instead of $50$\,ns.
\paragraph{Protocols with several periods.}
Replacing each period of the protocols of
Sec.~\ref{sec:attain} by two echo-protected
periods also makes these protocols insensitive
to timing errors at first order.
For the protocols with $\dd=1/2$ and $m=5$
and $9$, however, this approximately doubles
both their duration and their mean infidelity
under static disorder.

For $m=5$, a shorter robust protocol can be
realized on the original junction with
$\dd=1/2$ and $L=2$.
Three periods suffice to cancel the leakage
at first order, with the phases on the ends
determined numerically:
\begin{equation}
(3.905379,4.327992,1.955193,1.955193,1.955193)
\end{equation}
after the first period, the first entry
corresponding to the launching end, and
\begin{equation}
(0.190026,\pi,\pi,\pi,\pi)
\end{equation}
after the second.
For a $5\%$ timing error, this gives
$1-F=2.1\times10^{-3}$ instead of
$6.5\times10^{-2}$ for the two-period
protocol on the same junction, in $150$
instead of $100$\,ns, with comparable
sensitivity to static disorder.

\paragraph{Other errors.}
The fields of the hub junctions with
$\dd=1/2$ are uniform, so that a common
relative error on their couplings is
equivalent to a timing error, up to a
global phase.
The three-period sequence therefore
compensates for this error at first order
as well.
For the $\mathrm W_3$ junctions, whose
fields are not uniform, the echo reduces
the infidelity due to a $5\%$ error on
all the couplings from $2.3\times10^{-2}$
to $2.8\times10^{-3}$.

Static disorder, a detuning of the hub
and dephasing are not corrected by the echo.
The improvement in timing robustness must
therefore be weighed against the additional
exposure to dephasing resulting from the
longer duration of the protocol.
For a $2\%$ timing error, the longer
protocols are advantageous when the
dephasing time $1/\gamma$ exceeds about
$7$\,\textmu s for $\mathrm W_3$ and
$3$\,\textmu s for $m=5$
(Appendix~\ref{app:num}).

Timing errors in spin chains have previously
been addressed by engineering Hamiltonians
with reduced timing sensitivity, both for
state transfer and for fractional revival
\cite{KKT2025}, or by encoding the state
over several sites to protect against
systematic errors \cite{MKE2012} and
timing errors \cite{Kay2016}.
Our echo requires only phase gates on
the target sites, without additional
encoding or decoding operations.

\subsection{Two excitations}\label{sec:two}

The multiport construction concerns the
one-excitation sector.
Unlike on an XX chain, the Jordan--Wigner
transformation on a junction with $m\ge3$
arms does not in general lead to a free-fermion
Hamiltonian.
On three uniform arms whose sites next to the
junction are coupled to one another, without
a hub, the XX model is equivalent in the
continuum limit to a four-channel Kondo
model \cite{CT13}.

On the Hahn junction with three arms
($L=2$, $\dd=1/3$), we consider two excitations,
one initially localized on end $1$ and the
other on the hub, another end or an arm site.
At the revival time $T$ of the one-excitation
sector, between about one fifth and one half
of the total population lies on pairs of sites
that two noninteracting fermions evolving
under the same one-particle Hamiltonian
would not reach.
On the two-arm junction, which is an XX chain,
this population vanishes.
The extension of our multiport construction
to several excitations thus raises a distinct
many-body problem.
\section{Conclusion}\label{sec:conclusion}

We have shown how fractional revival on spin
junctions can be exploited to realize programmable
quantum dynamics between spatially separated qubits.
For junctions with identical arms, revival on the
ends is equivalent to the simultaneous periodicity,
up to phases, of two effective chains: the arm and
the arm extended by the hub.
Hahn polynomials solve the corresponding inverse
spectral problem in closed form for any number and
length of the arms, and a second family, without
a hub, is solved in the same way.

At each revival, the intermediate qubits return
to their ground states and the junction acts on
its ends as a symmetric multiport, the transformation
of equally coupled optical modes \cite{Jex1995},
here between qubits that are not coupled to one
another.
Interleaving revivals with phase gates on the ends
makes this multiport universal: for $m\ge3$, unless
the revival operator is proportional to the identity,
every unitary transformation of the single-excitation
states of the ends is a product of forward periods
and phase gates, with a number of periods bounded
independently of the transformation.
At least $m$ periods are needed in general, and
$m+1$ sufficed for every Haar-random target tested
with $m\le5$.
Since the proof uses only the form of the multiport,
universality holds on every network that realizes
it on its targets.

A single revival gives a balanced W state from
any end only for $m\le4$.
This bound follows from symmetry and unitarity
alone, and it holds on every network whose
symmetries act two-transitively on its targets.
Coupling one arm more strongly to the hub removes
the bound, at the price of a distinguished input
end; this construction contains the branched
Krawtchouk chain of Ref.~\cite{DLS2007}.

Phase gates on the ends overcome the bound without
breaking the symmetry of the junction.
The least number of periods for a balanced W state
launched from one end equals the least number of
queries of an exact quantum search among $m$ items,
and Hahn junctions attain it for every $m$
\cite{Letter}.
Run backwards, the protocols are exact searches by
amplitude amplification, and in the plane where
they act the bound is an extremal property of the
Chebyshev polynomials.

Identical phase gates on chosen ends also route the
excitation between any two ends, and decouple chosen
ends from the others while the junction acts on them
as a symmetric multiport.
On the four-arm junction with $\dd=1/2$, a single
Hamiltonian thus gives a $\mathrm W_4$ state in one
period, a beam splitter of adjustable ratio between
any two ends, routing included, in two periods, and
a $\mathrm W_3$ state on any three ends in three
periods; only the phases change from one program
to the next. Four periods also give every unitary
transformation of two chosen ends, the other two
being left unchanged, so that every transformation
of the four ends takes at most $24$ periods.

Phase gates also protect the multiport.
Two periods separated by the phase $\pi$ on every
end cancel at first order a timing error common to
both, for every input state of the ends.
The echo relies only on the revival and on the
restriction of the Hamiltonian to the ends being
proportional to the identity, and it therefore
applies to other networks as well.

The junctions with three and four arms are within
reach of superconducting processors.
At a largest coupling of $2\pi\times10$\,MHz, the
junction with three arms of two sites prepares a
$\mathrm W_3$ state on seven qubits in $50$\,ns,
with a mean fidelity of $0.977$ under $5\%$ static
disorder, and its hub has three neighbours, as the
nodes of degree three of the heavy-hexagon lattice.
It provides a promising candidate for an experimental
demonstration of programmable fractional revival.

Several questions remain open.
A constructive decomposition of every unitary into
a number of periods linear in $m$, as obtained with
discrete Fourier transforms \cite{GirouardQuesada},
is still lacking.
The optimality of the routing protocol, indicated
numerically for $m\le16$, remains to be proved.
Several excitations raise a distinct many-body
problem, since on junctions with three or more arms
their dynamics is no longer that of free fermions.
Cartesian products of junctions and chains, which
extend the products of chains of
Refs.~\cite{Wang2026,Romeiro2026}, offer a way to
distribute W states over larger networks.
Whether a balanced W state can be generated by
fractional revival on the two ends and the middle
site of a single chain is a question that we are
currently investigating \cite{FR3}.

Combined with phase gates on its ends, fractional
revival on a junction thus becomes a reusable
operation on distant qubits that are never coupled
directly: one fixed network performs every unitary
transformation of their single-excitation states,
prepares W states in the least possible number of
periods, and cancels a common timing error at
first order.

\FloatBarrier
\paragraph*{Data availability.} The scripts that produce the tables, figures, and numerical verifications of the statements of this paper are deposited at \href{https://doi.org/10.5281/zenodo.24980608}{doi:10.5281/zenodo.24980608}.

\begin{acknowledgments}
We thank N.~Crampé and A.~Zhedanov for fruitful
discussions.
The research of L.V. is supported in part by a
Discovery Grant from the Natural Sciences and
Engineering Research Council of Canada (NSERC).
L.M. holds a postdoctoral fellowship
supported by this grant.
R.I.N. is supported in part by the National
Science Foundation under Grants PHY 2310594
and PHY 2609869.
C.T. is supported by the National Science
Foundation under Grant ExpandQISE OSI 2427020.
\end{acknowledgments}

\paragraph*{AI Use Disclosure.}
Claude Opus 5.5, Claude Fable 5.1 (Anthropic)
and ChatGPT Pro (GPT-6.2, OpenAI) were used under
the direction of the authors.
They assisted with parts of the derivations and
with the preparation and revision of the manuscript,
and the Python scripts of the numerical calculations,
of the verifications and of the figures were written
with their assistance (Appendix~\ref{app:num}).
The authors checked the derivations and the
numerical results and take full responsibility
for the content of the article.

\appendix

\section{Jacobi matrices and orthogonal polynomials}
\label{app:block}

In this appendix, $|j\rangle$ denotes the state with one
excitation at site $j$, and $n^{(a)}$ the site at depth
$n$ of arm $a$, with $n=0$ the free end.
From \eqref{H1excitation} and Fig.~\ref{fig1}(a),
for the sites $0\le n<L-1$ of arm $a$ (all but the last),
\begin{equation}\label{Hbulk}
H|n^{(a)}\rangle = B_n |n^{(a)}\rangle
+ J_n |(n-1)^{(a)}\rangle
+ J_{n+1} |(n+1)^{(a)}\rangle\,,
\end{equation}
where $J_0=0$, so that the term $|(-1)^{(a)}\rangle$
is absent at the free end $n=0$.
For the last site,
\begin{equation}\label{Hlastsite}
\begin{split}
H|(L-1)^{(a)}\rangle ={}&
B_{L-1} |(L-1)^{(a)}\rangle
+ J_{L-1} |(L-2)^{(a)}\rangle\\
& + \frac{J_L}{\sqrt m}\, |c\rangle\,.
\end{split}
\end{equation}
For $L=1$, the term proportional to $J_{L-1}=J_0$
is absent, a convention that also applies to the
sector decomposition below.
For the hub, which carries the field $B_L$,
\begin{equation}\label{Hhub}
H|c\rangle = B_L|c\rangle
+ \frac{J_L}{\sqrt m}
\sum_{a=1}^m |(L-1)^{(a)}\rangle\,.
\end{equation}

The couplings and fields do not depend on $a$.
Hence, for the states
$|n\rangle_k =
m^{-1/2}\sum_a \omega^{-k(a-1)}|n^{(a)}\rangle$,
\begin{multline}\label{Hkbulk}
H|n\rangle_k = B_n |n\rangle_k
+ J_n |n-1\rangle_k
+ J_{n+1} |n+1\rangle_k\,,\\
0\le n<L-1\,,
\end{multline}
\begin{align}
H|L-1\rangle_k &=
B_{L-1} |L-1\rangle_k
+ J_{L-1} |L-2\rangle_k
+ J_L\,\delta_{k,0}\,|c\rangle\,,\label{Hklast}\\
H|c\rangle &= B_L|c\rangle
+ J_L\,|L-1\rangle_0\,,\label{Hkhub}
\end{align}
since
\begin{equation}\label{hubsum}
\frac{J_L}{\sqrt m}\cdot\frac{1}{\sqrt m}
\sum_{a=1}^m\omega^{-k(a-1)}
= J_L\,\delta_{k,0}.
\end{equation}
The hub is therefore coupled only to the symmetric
mode $k=0$.

It follows that $H$ is block diagonal.
In the basis $|0\rangle_0,\dots,|L-1\rangle_0,|c\rangle$
of the sector $k=0$, it is the $(L+1)\times(L+1)$
Jacobi matrix
\begin{equation}\label{Jplus}
J_+ = \begin{pmatrix}
B_0 & J_1 & & & \\
J_1 & B_1 & \ddots & & \\
 & \ddots & \ddots & J_{L-1} & \\
 & & J_{L-1} & B_{L-1} & J_L\\
 & & & J_L & B_L
\end{pmatrix},
\end{equation}
and in the basis $|0\rangle_k,\dots,|L-1\rangle_k$
of each sector $k\neq0$, it is the $L\times L$
matrix $J_-$, that is, $J_+$ without its last
row and column, which describes the bare arm.
We take the couplings $J_1,\ldots,J_L$ positive;
only $J_n\neq0$ matters below, since signs can
be removed by a diagonal gauge transformation.

\paragraph{Orthogonal polynomials.}
Define polynomials $\chi_n(x)$ of degree $n$,
for all $x$, by $\chi_0=1$ and
\begin{multline}\label{chirec}
J_{n+1}\chi_{n+1}(x)
=(x-B_n)\chi_n(x)-J_n\chi_{n-1}(x)\,,\\
n=0,\dots,L-1\,,
\end{multline}
with $J_0=0$.
The monic polynomials $P_n=J_1\cdots J_n\,\chi_n$
satisfy
\begin{equation}\label{Prec}
P_{n+1}(x)=(x-B_n)P_n(x)-J_n^2P_{n-1}(x)\,,
\end{equation}
for $n=0,\dots,L$, with $P_0=1$, $P_{-1}=0$.
The last step, $n=L$, defines $P_{L+1}$ and
involves only $B_L$ and $J_L$.
Expanding along the last row gives
\begin{equation}\label{Pdet}
P_n(x)=\det(x\,\id-J_{[0,n-1]}),
\end{equation}
where $J_{[0,n-1]}$ is the leading $n\times n$
block of $J_+$.
In particular, $P_{L+1}$ is the characteristic
polynomial of $J_+$, and $P_L$ that of $J_-$.

Let $v(x)=(\chi_0(x),\dots,\chi_L(x))^{\mathsf T}$.
Rows $0,\dots,L-1$ of $J_+v=xv$ are the recursion,
so they hold for every $x$, and the last row
leaves a remainder:
\begin{equation}\label{remainder}
J_+\,v(x)=x\,v(x)
-\frac{P_{L+1}(x)}{J_1\cdots J_L}\,|L\rangle\,,
\end{equation}
where $|L\rangle$ is the basis vector on the last site.
Hence $v(x)$ is an eigenvector if and only if
$P_{L+1}(x)=0$.

Conversely, a solution
$u=(u_0,\ldots,u_L)^{\mathsf T}$ of
$J_+u=\lambda u$ is determined by $u_0$
through the recursion, because $J_n\neq0$.
Thus every eigenspace is one-dimensional
and every eigenvector has $u_0\neq0$.
The eigenvalues are therefore simple,
$\lambda_0<\dots<\lambda_L$, with
$P_{L+1}(x)=\prod_s(x-\lambda_s)$.
Choosing the real orthonormal eigenvectors
$|\lambda_s\rangle$ with $\langle0|\lambda_s\rangle>0$
and writing $w_s=\langle0|\lambda_s\rangle^2>0$,
we get
\begin{equation}\label{eigvec}
\langle n|\lambda_s\rangle
=\sqrt{w_s}\,\chi_n(\lambda_s)\,.
\end{equation}
Inserting $\sum_s|\lambda_s\rangle
\langle\lambda_s|=\id$
into $\langle n|n'\rangle=\delta_{nn'}$
gives the orthogonality relation
\begin{equation}\label{orthogonality}
\sum_{s=0}^L w_s P_n(\lambda_s)P_{n'}(\lambda_s)
=h_n\,\delta_{nn'}\,,
\qquad h_n=(J_1\cdots J_n)^2\,,
\end{equation}
with $\sum_{s=0}^L w_s=1$; and inserting
$\sum_n|n\rangle\langle n|=\id$
into $\langle\lambda_s|\lambda_s\rangle=1$
gives
\begin{equation}\label{wsum}
w_s=\frac{1}{\sum_{n=0}^L\chi_n(\lambda_s)^2}.
\end{equation}

\paragraph{Christoffel--Darboux.}
Let
\begin{equation}\label{Dn}
D_n=\frac{P_{n+1}(x)P_n(y)-P_n(x)P_{n+1}(y)}
{h_n}.
\end{equation}
The recursion and $h_n=J_n^2h_{n-1}$ give
$(x-y)P_n(x)P_n(y)/h_n=D_n-D_{n-1}$,
with $D_{-1}=0$.
Summing over $n=0,\dots,L$,
\begin{equation}\label{CD}
\sum_{n=0}^L\chi_n(x)\chi_n(y)
=\frac{P_{L+1}(x)P_L(y)-P_L(x)P_{L+1}(y)}
{(x-y) h_L}\,.
\end{equation}
Letting $y\to x$, and then setting $x=\lambda_s$,
where $P_{L+1}$ vanishes,
\begin{gather}
\sum_{n=0}^L\chi_n(\lambda_s)^2
=\frac{P'_{L+1}(\lambda_s)\,P_L(\lambda_s)}{h_L}
\,,\label{CDdiag}\\
\text{so}\qquad
w_s=\frac{h_L}
{P'_{L+1}(\lambda_s)\,P_L(\lambda_s)}
\,.\label{weightformula}
\end{gather}
For the junction of Fig.~\ref{fig1}(a),
$P_{L+1}$ and $P_L$ are the characteristic
polynomials of $J_+$ and $J_-$, so the two
spectra determine the weights, and hence,
by the inverse problem, all the couplings
and fields.
In Sec.~\ref{sec:hahn}, the two spectra are
chosen to realize a prescribed relative
revival phase, see \eqref{spectra}.

\paragraph{Mirror-symmetric chains.}
Let $J$ be a Jacobi matrix with positive
off-diagonal entries on the sites $0,\dots,N$,
and let $R\ket n=\ket{N-n}$ be the reflection.
The chain is mirror-symmetric if $[R,J]=0$,
that is,
\begin{equation}\label{mirror}
B_n=B_{N-n},\qquad J_n=J_{N+1-n}.
\end{equation}

\emph{Sectors.}
The states
$\ket{n}_\pm=(\ket n\pm\ket{N-n})/\sqrt2$
are even and odd under $R$, and $J$ preserves
the two sectors they span.
\begin{itemize}[leftmargin=1.2em,itemsep=0pt]
\item For $N+1=2M+1$ sites, the symmetric sector
is the chain
$\ket{0}_+,\dots,\ket{M-1}_+,\ket M$,
with the fields $B_0,\dots,B_M$ and the couplings
$J_1,\dots,J_{M-1},\sqrt2\,J_M$.
The antisymmetric sector is the chain
$\ket{0}_-,\dots,\ket{M-1}_-$,
with the fields $B_0,\dots,B_{M-1}$ and the
couplings $J_1,\dots,J_{M-1}$.
\item For $N+1=2M$ sites, both sectors are the
chain of $M$ sites with the fields
$B_0,\dots,B_{M-1}$ and the couplings
$J_1,\dots,J_{M-1}$, except that the field
on the last site is $B_{M-1}\pm J_M$.
\end{itemize}
The two-arm junction ($m=2$) is the case $N=2L$:
its symmetric and antisymmetric sectors are
$J_+$ and $J_-$.

\emph{Parities.}
The spectrum is simple, so each eigenvector
$\ket{\lambda_s}$ is even or odd under $R$,
$R\ket{\lambda_s}=\varepsilon_s\ket{\lambda_s}$
with $\varepsilon_s=\pm1$.
The eigenvalues of the symmetric (antisymmetric)
sector are called symmetric (antisymmetric).
From $\langle N|\lambda_s\rangle
=\langle0|R|\lambda_s\rangle$ and \eqref{eigvec}
we get $\chi_N(\lambda_s)=\varepsilon_s$.
Since $\chi_N=P_N/(J_1\cdots J_N)$ and
the zeros of $P_N$ interlace the $\lambda_s$,
the parities alternate:
\begin{equation}\label{parities}
\varepsilon_s=(-1)^{N+s}
\qquad\text{for }\lambda_0<\dots<\lambda_N,
\end{equation}
with the highest eigenvector symmetric.

\emph{Weights.}
With $P_N(\lambda_s)=\varepsilon_s\sqrt{h_N}$,
the weight formula \eqref{weightformula} becomes
\begin{equation}\label{mirrorweights}
w_s=\frac{\sqrt{h_N}}{|P'_{N+1}(\lambda_s)|}.
\end{equation}
The factor $\sqrt{h_N}$ is determined by
the normalization $\sum_s w_s=1$.
The spectral weights thus depend only on
the spectrum, and a mirror-symmetric Jacobi
matrix is uniquely determined by its spectrum.

\emph{Revival at the ends.}
Expanding
$\ket0=\sum_s\sqrt{w_s}\ket{\lambda_s}$
and
$\ket N=\sum_s\sqrt{w_s}\,\varepsilon_s
\ket{\lambda_s}$,
the revival
\begin{equation}\label{mirrorrevival}
\e^{-\ii TJ}\ket0=\alpha\ket0+\gamma\ket N
\end{equation}
holds if and only if
$\e^{-\ii T\lambda_s}=\alpha+\gamma\,\varepsilon_s$
for all $s$.
Equivalently, the symmetric eigenvalues lie on
one lattice of spacing $2\pi/T$ and the
antisymmetric ones on another, with
$\alpha+\gamma=\e^{-\ii\theta_s}$ and
$\alpha-\gamma=\e^{-\ii\theta_a}$.
This is fractional revival \cite{GVZ2016},
the case $m=2$ of the revival condition
of Sec.~\ref{sec:revival}.
It is PST, $\alpha=0$ and $|\gamma|=1$,
when the two lattices are offset by $\pi/T$.
PST between the ends requires mirror symmetry
\cite{Kay2010}.

\section{Proof of the universality theorem}
\label{app:universality}

Recall that $E_j=\ket{t_j}\bra{t_j}$, and write
$E_{jk}=\ket{t_j}\bra{t_k}$.

\paragraph{The Lie algebra $\mathfrak u(m)$.}
Let $\mathfrak g\subseteq\mathfrak u(m)$ be the
real Lie algebra generated by the $\ii E_j$
and the $\ii VE_jV^{-1}$.
We show that the $\ii E_j$ and the single
generator
\begin{equation}\label{Fgen}
\ii F=\ii VE_1V^{-1}
=\ii\,V\ket{t_1}\bra{t_1}V^{-1}
\end{equation}
already generate $\mathfrak u(m)$.
From the expression of the multiport, we have
\begin{equation}\label{Vtj}
V\ket{t_1}=
\ket{t_1}+
\frac{\e^{-\ii\Delta}-1}{m}
\sum_{j=1}^m\ket{t_j}.
\end{equation}
The components on the other targets are nonzero
for $\Delta\notin2\pi\mathbb Z$, while the component
on $t_1$ vanishes only if
$\e^{-\ii\Delta}=1-m$, that is, for $m=2$
and $\Delta\equiv\pi$ modulo $2\pi$.

Under the hypotheses of the theorem, all the
components of $V\ket{t_1}$ are therefore nonzero.
Consequently, all the matrix elements
\begin{equation}
c_{jk}=\bra{t_j}F\ket{t_k}
=\bra{t_j}V\ket{t_1}
\overline{\bra{t_k}V\ket{t_1}}
\end{equation}
of the projector $F$ are nonzero.

For $j\neq k$, since $E_jE_k=0$ and
$c_{kj}=\bar c_{jk}$, we have
\begin{equation}\label{dcomm}
[\ii E_j,[\ii E_k,\ii F]]
=\ii\big(c_{jk}E_{jk}+\bar c_{jk}E_{kj}\big),
\end{equation}
and a further commutator with $\ii E_j$ gives
\begin{equation}\label{tcomm}
\begin{split}
&[\ii E_j,[\ii E_j,[\ii E_k,\ii F]]]\\
&\qquad=-c_{jk}E_{jk}+\bar c_{jk}E_{kj}.
\end{split}
\end{equation}
Since $c_{jk}\neq0$, these two matrices span
the two-dimensional real space of anti-Hermitian
matrices supported on the off-diagonal entries
$(j,k)$ and $(k,j)$.
Taking all pairs $j<k$ and including the
diagonal generators $\ii E_j$, we obtain
a basis of $\mathfrak u(m)$.
Hence $\mathfrak g=\mathfrak u(m)$.

\paragraph{Bounded products.}
Given a finite generating set of the Lie algebra
of a compact connected Lie group, every element
of the group can be expressed exactly as a product
of exponentials $\e^{tX}$, with $X$ in the
generating set and $t$ real.
Moreover, the number of factors is uniformly
bounded over the group \cite{DAlessandro2002}.
The argument does not give the value of this
bound (Sec.~\ref{sec:nperiods}).

Applied to $U(m)$ and to the generators
$\ii E_j$ and $\ii VE_jV^{-1}$ of
$\mathfrak u(m)$, this gives every unitary
transformation of $\mathcal E$ as a product
of a uniformly bounded number of phase gates
$\e^{\ii\varphi E_j}$ and conjugated phase gates
$V\e^{\ii\varphi E_j}V^{-1}$.

By Eq.~\eqref{Vinverse}, each conjugated gate
can be implemented with $m$ forward periods
and local phase gates.
For fixed $m$ and $\Delta$, the number of
forward periods is therefore bounded
independently of the transformation to be
realized.
\hfill$\square$
\section{Bipartite networks}\label{app:bipartite}

\begin{figure*}[!tb]
\centering
\includegraphics{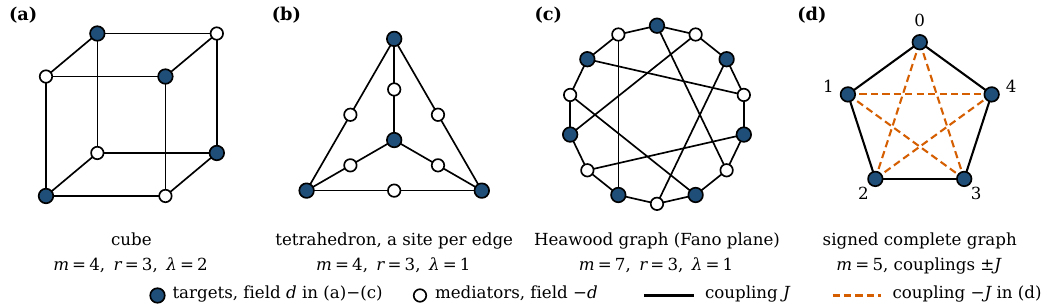}
\caption{(a)--(c) Bipartite networks with revival on
their targets (dark): (a) the cube, (b) the tetrahedron
with a site on each edge, and (c) the incidence graph
of the Fano plane (the Heawood graph), whose dark
sites are the points of the plane and white sites
its lines.
The targets carry the field $d$, the mediators
(white) the field $-d$, and all the couplings
are equal to $\Jc$.
With the fields and times of Table~\ref{tabbip},
one period acts on the targets as $2P-\id$,
$\id-2P$ and $2P-\id$, respectively.
(d) The signed complete graph on $\mathbb Z_5$
of Sec.~\ref{sec:others}, with couplings $+\Jc$
along the pentagon (solid) and $-\Jc$ along
the pentagram (dashed): at $\theta=2\pi/5$
and $4\pi/5$, an excitation launched from
any site is spread equally over the five sites.}
\label{figbip}
\end{figure*}

We describe here how the symmetric multiport
can arise from the incidence structure of
a bipartite network, without requiring a
two-transitive symmetry on its targets
(Sec.~\ref{sec:others}).

The sites are divided into two sets: the $m$
targets, with field $d$, and the mediators,
with field $-d$.
Couplings occur only between the two sets
and all have strength $\Jc$.
Let $N$ be the incidence matrix, with
$N_{ia}=1$ if target $i$ is coupled to
mediator $a$, and $N_{ia}=0$ otherwise.
The one-excitation Hamiltonian and its
square are
\begin{equation}\label{Hbip}
H=
\begin{pmatrix}
d\,\id & \Jc N\\
\Jc N^{\mathsf T} & -d\,\id
\end{pmatrix},
\end{equation}
\begin{equation}\label{Hbipsquare}
H^2=
\begin{pmatrix}
d^2\id+\Jc^2NN^{\mathsf T} & 0\\
0 & d^2\id+\Jc^2N^{\mathsf T}N
\end{pmatrix}.
\end{equation}
Let $\Omega$ be the positive square root
of the target block of $H^2$.
An excitation initially in the target
state $u$ evolves according to
\begin{equation}\label{bipevol}
\e^{-\ii tH}
\begin{pmatrix}u\\0\end{pmatrix}
=
\begin{pmatrix}
\big[\cos(t\Omega)-\ii d\,
\Omega^{-1}\sin(t\Omega)\big]u\\[2pt]
-\ii\Jc N^{\mathsf T}
\Omega^{-1}\sin(t\Omega)\,u
\end{pmatrix},
\end{equation}
where $\Omega^{-1}\sin(t\Omega)$ is understood
by continuity on the kernel of $\Omega$.
The matrix of transition amplitudes between
the targets is thus determined by
$NN^{\mathsf T}$ and $d$.

\paragraph{Incidence condition.}
Suppose that each target is coupled to exactly
$r$ mediators and that any two distinct targets
share exactly $\lambda$ mediators. Then
\begin{equation}\label{NNT}
\begin{split}
NN^{\mathsf T}
&=(r-\lambda)\id+\lambda\one\one^{\mathsf T}\\
&=[r+(m-1)\lambda]P
+(r-\lambda)(\id-P).
\end{split}
\end{equation}
With the targets as points and the mediators
as blocks, these are the conditions of a
balanced incomplete block design when all
the blocks also have the same size
\cite{CD2006}.
Incidence graphs of block designs have
also been considered in connection with
state transfer in discrete-time quantum
walks \cite{GuoSchmeits}.

The two eigenvalues of the target block
of $H^2$, on the uniform state and its
orthogonal complement, respectively, are
\begin{equation}\label{omegas}
\begin{split}
\omega_0^2&=d^2+\Jc^2[r+(m-1)\lambda],\\
\omega_1^2&=d^2+\Jc^2(r-\lambda).
\end{split}
\end{equation}
The matrix of transition amplitudes between
the targets is therefore a linear combination
of $\id$ and $P$ at all times.
The incidence condition \eqref{NNT} plays
here the role of two-transitivity in
Sec.~\ref{sec:symmetry}, and the one-period
bound $m\le4$ applies.

\paragraph{Revival and network design.}
When $r>\lambda$, the matrix $NN^{\mathsf T}$
is invertible.
Since $N^{\mathsf T}$ is then injective,
the mediator component in \eqref{bipevol}
vanishes for every target state if and only
if $\sin(T\Omega)=0$, that is,
\begin{equation}\label{revivalpq}
T\omega_0=p\pi,\qquad
T\omega_1=q\pi,
\qquad p,q\in\mathbb N_{>0}.
\end{equation}
The same condition follows from the revival
of an excitation launched from any single
target, since its projections onto both
eigenspaces of $\Omega$ are nonzero.

At these times, the evolution on the target
subspace is
\begin{equation}\label{Ubip}
\cos(T\Omega)
=(-1)^pP+(-1)^q(\id-P).
\end{equation}
If $p$ and $q$ have the same parity, this
is the identity up to a sign.
Otherwise, it is the reflection
$\pm(2P-\id)$, namely the symmetric multiport
with $\Delta=\pi$.
A balanced W state is then generated in
one period for $m=4$.

For $r>\lambda>0$, we have $\omega_0>\omega_1$.
Choosing integers $p>q$ of opposite parities,
Eqs.~\eqref{omegas} and \eqref{revivalpq}
give
\begin{equation}\label{designfield}
\begin{split}
\frac{d^2}{\Jc^2}
&=\frac{m\lambda q^2}{p^2-q^2}-(r-\lambda),\\
T\Jc
&=\pi\sqrt{\frac{p^2-q^2}{m\lambda}}.
\end{split}
\end{equation}
Taking $p=q+1$ and $q$ sufficiently large
ensures that $d^2$ is nonnegative.
Thus every incidence structure satisfying
$r>\lambda>0$ admits a realization of
the reflection multiport.

When $r=\lambda>0$, all targets are coupled
to the same mediators.
States orthogonal to the uniform target
state are then decoupled from the mediators,
and the revival condition reduces to
$T\omega_0\in\pi\mathbb Z$.
The relative revival phase can consequently
be tuned by varying $d/\Jc$.
With a single mediator, this recovers,
up to a uniform field, the star of single
spins of Sec.~\ref{sec:known}, with
$d=1/2-\dd$ and
$\Jc^2=\dd(1-\dd)/m$.

\paragraph{Examples.}
Table~\ref{tabbip} gives four incidence
structures realizing the reflection
multiport.
For each, the integers $(p,q)$ are chosen
to minimize $p^2-q^2$ subject to
\eqref{designfield}, thereby minimizing
the revival time at fixed $\Jc$.

In the cube, each target is coupled to
three of the four mediators, giving
$N=\one\one^{\mathsf T}-\id$ with a suitable
labelling.
In the tetrahedral example, the mediators
are placed on the edges of the tetrahedron.
The Heawood graph is the incidence graph
of the Fano plane.
These three examples are illustrated
in Fig.~\ref{figbip}.
On the Fano plane, an excitation launched
from any point revives on the seven points
with the populations of Table~\ref{tabbip};
two periods separated by the phase
\eqref{cosphi2} on the launching point give
a balanced $\mathrm W_7$ state, in the least
number of periods allowed by \eqref{kappa}.

An example without two-transitive symmetry
is provided by the Steiner triple system
on $\mathbb Z_{13}$ consisting of the
$26$ triples $\{x,x+1,x+4\}$ and
$\{x,x+2,x+7\}$, with $x\in\mathbb Z_{13}$
\cite{CD2006}.
It has $r=6$ and $\lambda=1$.
Its automorphism group has order $39$,
whereas a group acting two-transitively
on $13$ points must have an order divisible
by $13\times12$.
Nevertheless, Eq.~\eqref{designfield}
with $(p,q)=(3,2)$ gives the reflection
$\id-2P$ on its $13$ targets.

This example shows explicitly that the
symmetric multiport, and hence the
one-period bound, can arise from an
incidence condition rather than from
a two-transitive symmetry.

\begin{table}[tb]
\caption{Bipartite networks realizing the
reflection multiport, with field $d$ on the
targets, field $-d$ on the mediators and
uniform couplings $\Jc$.
The integers $(p,q)$ give the least value
of $p^2-q^2$ allowed by \eqref{designfield}.
The populations refer to the launching
target and to each other target, respectively.
The symmetry groups considered preserve
the set of targets.}
\label{tabbip}
\centering
\small
\setlength{\tabcolsep}{2pt}
\begin{tabular}{@{}lcccc@{}}
\toprule
 & cube & tetrahedron & Fano plane
 & Steiner, $\mathbb Z_{13}$\\
\midrule
targets $m$ & $4$ & $4$ & $7$ & $13$\\
mediators & $4$ & $6$ & $7$ & $26$\\
$(r,\lambda)$ & $(3,2)$ & $(3,1)$ & $(3,1)$ & $(6,1)$\\
$(p,q)$ & $(2,1)$ & $(3,2)$ & $(2,1)$ & $(3,2)$\\
$d^2/\Jc^2$ & $5/3$ & $6/5$ & $1/3$ & $27/5$\\
$T\Jc$ & $\pi\sqrt{3/8}$ & $\pi\sqrt5/2$
& $\pi\sqrt{3/7}$ & $\pi\sqrt{5/13}$\\
period & $2P-\id$ & $\id-2P$
& $2P-\id$ & $\id-2P$\\[2pt]
populations & $\tfrac14,\tfrac14$
& $\tfrac14,\tfrac14$
& $\tfrac{25}{49},\tfrac{4}{49}$
& $\tfrac{121}{169},\tfrac{4}{169}$\\[2pt]
symmetries & $24$ & $24$ & $168$ & $39$\\
two-transitive & yes & yes & yes & no\\
\bottomrule
\end{tabular}
\end{table}

\section{Signed complete graphs}\label{app:paley}

We construct here a family of networks showing
that transitivity alone does not imply the
one-period bound of Sec.~\ref{sec:symmetry}.

Let $p$ be a prime with $p\equiv1\pmod4$,
and couple every two distinct sites $x,y$
of $\mathbb Z_p$ with strength $\Jc\chi(x-y)$,
where $\chi$ is the quadratic character,
\begin{equation}\label{chi}
\chi(z)=
\begin{cases}
1 & \text{if $z$ is a nonzero square},\\
-1 & \text{if $z$ is a nonsquare},\\
0 & \text{if $z=0$}.
\end{cases}
\end{equation}
Unlike the junctions, these networks have no
intermediate sites: every site is a target
and is directly coupled to all the others.

The maps $x\mapsto ax+b$, with $a$ a nonzero
square, preserve the couplings and act
transitively on the sites.
The permutation symmetry is not two-transitive,
since a permutation preserving the Hamiltonian
cannot map a positively coupled pair to a
negatively coupled one.

\paragraph{Evolution and uniform mixing.}
The one-excitation Hamiltonian is $\Jc Q$,
where $Q=[\chi(x-y)]$ is the Jacobsthal
matrix of $\mathbb Z_p$ \cite{Paley1933}.
It is symmetric, since $-1$ is a square
when $p\equiv1\pmod4$, and satisfies
\begin{equation}\label{Qsquare}
Q\one=0,\qquad
Q^2=p\,\id-\one\one^{\mathsf T}.
\end{equation}
Indeed, each row of $Q$ contains $(p-1)/2$
entries of each sign, giving $Q\one=0$
and $(Q^2)_{xx}=p-1$.
For $x\neq y$, the multiplicativity of
the quadratic character gives
\begin{equation}\label{charsum}
(Q^2)_{xy}
=\sum_{z\neq y}
\chi\Big(\frac{x-z}{y-z}\Big)=-1,
\end{equation}
since $(x-z)/(y-z)$ takes every value
except $1$ exactly once as $z$ runs over
the sites other than $y$, and the values
of $\chi$ sum to zero.

The matrix $Q$ therefore has eigenvalue
$0$ on the uniform state and eigenvalues
$\pm\sqrt p$ on its orthogonal complement,
with corresponding projectors
\begin{equation}\label{Epm}
E_\pm=\frac12
\Big(\id-P\pm\frac{Q}{\sqrt p}\Big).
\end{equation}
The evolution operator is consequently
\begin{equation}\label{expQ}
\begin{split}
\e^{-\ii t\Jc Q}
&=P+\e^{-\ii\theta}E_+
+\e^{\ii\theta}E_-\\
&=P+(\id-P)\cos\theta
-\frac{\ii\sin\theta}{\sqrt p}\,Q,
\end{split}
\end{equation}
where $\theta=\sqrt p\,\Jc t$.

Its diagonal entries are
$[1+(p-1)\cos\theta]/p$, while its
off-diagonal entries are
$(1-\cos\theta)/p\mp\ii\sin\theta/\sqrt p$,
depending on the sign of the coupling.
Unlike in the two-transitive case, the
transition amplitudes between distinct
targets take two different values.
These are complex conjugates and hence
have equal moduli.

By unitarity, all entries of the evolution
operator have modulus $1/\sqrt p$ whenever
its diagonal entries do.
The balance condition is therefore
$[1+(p-1)\cos\theta]^2=p$, or
\begin{equation}\label{costhetap}
\cos\theta=\frac{1}{1\pm\sqrt p}.
\end{equation}
At these times, an excitation launched
from any site is distributed equally over
all the $p$ sites, yielding a balanced
W state up to local phases.
The matrix $\sqrt p\,\e^{-\ii t\Jc Q}$ is
then a complex Hadamard matrix, and the
network exhibits instantaneous uniform
mixing \cite{GMR2017}.

\paragraph{Examples and generalization.}
For $p=5$, the positive couplings lie along
a pentagon and the negative ones along
the inscribed pentagram [Fig.~\ref{figbip}(d)].
The permutation symmetry group is the
dihedral group of order $10$.
The balance condition is satisfied at
$\theta=2\pi/5$ and $4\pi/5$.
At $\theta=4\pi/5$, the evolution reproduces,
up to complex conjugation, the five-mode
optical multiport of Ref.~\cite{Markiewicz2021},
which provides a signed-coupling counterpart
to the four-mode limit of Ref.~\cite{Jex1995}.

The construction extends directly to the
finite field $\mathbb F_q$ for every prime
power $q\equiv1\pmod4$, with $\chi$ the
quadratic character of $\mathbb F_q$
\cite{Paley1933}.
Equations \eqref{Qsquare}--\eqref{costhetap}
hold with $p$ replaced by $q$, giving
balanced multiports for arbitrarily large
numbers of targets.

These examples establish that equivalence
of the input sites alone does not enforce
the four-target bound.
They achieve uniform mixing through direct
signed couplings between every pair of sites,
in contrast to the sparse connectivity
of the junctions.

\section{A distinguished arm}\label{app:arm}

The one-period bound can be overcome by breaking
the symmetry of the junction while retaining its
geometry. The price paid is the loss of equivalent
input ports.

Let the arms remain identical, but couple arm $1$
to the hub with strength $K_1$ and arms $2,\dots,m$
with strength $K$, where
\begin{equation}\label{K1K}
K_1=\frac{J_L}{\sqrt2},\qquad
K=\frac{J_L}{\sqrt{2(m-1)}}.
\end{equation}
Note that $K_1^2+(m-1)K^2=J_L^2$, so that
the total squared coupling to the hub is unchanged.

The symmetric combinations of the sites of
arms $2,\dots,m$,
\begin{equation}\label{nprime}
\ket{n}'_0=
\frac{1}{\sqrt{m-1}}\sum_{a=2}^m\ket{n^{(a)}},
\end{equation}
form an effective arm whose coupling to the hub
is $\sqrt{m-1}\,K=K_1$.
In the basis formed by the sites of arm $1$,
the hub, and the states $\ket{n}'_0$, the
Hamiltonian is therefore that of a mirror-symmetric
chain of $2L+1$ sites, with couplings
\begin{equation}\label{armchain}
\begin{split}
(&J_1,\dots,J_{L-1},J_L/\sqrt2,\\
 &J_L/\sqrt2,J_{L-1},\dots,J_1).
\end{split}
\end{equation}
By Appendix~\ref{app:block}, its symmetric
and antisymmetric sectors, spanned by
$\ket{n}_\pm=(\ket{n^{(1)}}\pm\ket{n}'_0)/\sqrt2$
(together with $\ket c$ for the symmetric sector),
are precisely the chains $J_+$ and $J_-$.
The remaining combinations of arms $2,\dots,m$
give copies of $J_-$ decoupled from the hub,
on which an excitation launched from arm $1$
has no component.

\paragraph{Balanced revival.}
Suppose that the two effective chains satisfy
the revival conditions of Sec.~\ref{sec:revival},
\begin{equation}
\e^{-\ii TJ_+}=\e^{-\ii\theta_0}\id,\qquad
\e^{-\ii TJ_-}=\e^{-\ii\theta_1}\id.
\end{equation}
Then
\begin{equation}\label{armU}
U\ket{0^{(1)}}=
\frac{\e^{-\ii\theta_0}\ket{0}_+
+\e^{-\ii\theta_1}\ket{0}_-}{\sqrt2},
\end{equation}
or, in the basis of the ends,
\begin{gather}
U\ket{0^{(1)}}=
\alpha\ket{0^{(1)}}+
\beta\sum_{a=2}^m\ket{0^{(a)}}\,,
\label{armoutput}\\
\alpha=
\frac{\e^{-\ii\theta_0}+\e^{-\ii\theta_1}}{2},
\qquad
\beta=
\frac{\e^{-\ii\theta_0}-\e^{-\ii\theta_1}}
{2\sqrt{m-1}}\,.
\label{armamp}
\end{gather}
The corresponding probabilities are
\begin{equation}\label{armprob}
|\alpha|^2=\cos^2\frac{\Delta}{2},\qquad
|\beta|^2=\frac{1}{m-1}\sin^2\frac{\Delta}{2}.
\end{equation}
The revival is balanced if and only if
\begin{equation}\label{armbalance}
\sin^2\frac{\Delta}{2}=\frac{m-1}{m},
\end{equation}
which has a solution for every $m$.

For the Hahn arms of Sec.~\ref{sec:hahn},
$\Delta=2\pi\dd$, and the balance condition
becomes $\sin^2(\pi\dd)=(m-1)/m$.
For $m=2$, the two hub couplings coincide
and we recover the balanced revival with
$\dd=1/4$.
For $m=4$, one may take $\dd=1/3$.
For $m=3$, choosing $\dd\approx0.304$
gives the output
\begin{equation}\label{armW3}
\begin{split}
\frac13\Big[&
(1+\ii\sqrt2)\ket{0^{(1)}}\\
&+(\sqrt2-\ii)
\big(\ket{0^{(2)}}+\ket{0^{(3)}}\big)\Big].
\end{split}
\end{equation}

For $m>2$, the balanced W state is obtained
only from the distinguished end.
Indeed, with the choice \eqref{armbalance},
the transition probability between two distinct
ends other than the distinguished one is
$1/[m(m-1)]$, which is smaller than $1/m$.
An excitation launched from any of these
ends still revives exclusively on the ends,
but with unequal populations.
For example, for $m=3$, the probabilities
on the distinguished end, the launching end,
and the remaining end are
$1/3$, $1/2$, and $1/6$, respectively.

\paragraph{Relation to branched chains.}
For $\dd=1/2$, we have $|\alpha|^2=0$
and $|\beta|^2=1/(m-1)$: the distinguished
end empties, and the excitation is shared
equally among the other $m-1$ ends.

The corresponding two-arm junction is the
Krawtchouk chain of $2L+1$ sites
(Sec.~\ref{sec:known}).
The construction thus recovers the branched
chain of D'Amico, Lovett and Spiller
\cite{DLS2007}, obtained by replicating
one half of the Krawtchouk chain $m-1$
times and dividing the couplings from the
middle site to these halves by $\sqrt{m-1}$.
More generally, the same branching construction
works with any chain exhibiting PST between
its ends.

Our construction extends this mechanism
from perfect state transfer to fractional
revival, allowing the launching end itself
to participate in the balanced W state.

For $L=1$, the junction reduces to a star
with weighted edges.
Weighted stars are known to realize arbitrary
probability distributions through a suitable
choice of couplings \cite{Carlson2007}.
The present construction realizes a balanced
distribution on the ends of a junction with
arms of arbitrary length.

\section{Hahn polynomials and junction parameters}
\label{app:hahn}

We derive here the spectral weights and the recurrence
coefficients underlying the two families of Hahn
junctions of Secs.~\ref{sec:hahn} and \ref{sec:nohub}.

\paragraph{Weights.}
We use the Pochhammer symbol, $(a)_0=1$ and
$(a)_k=a(a+1)\cdots(a+k-1)$ for $k\ge1$, with
the identities
\begin{equation}\label{pochhammer}
(a)_k=\frac{\Gamma(a+k)}{\Gamma(a)}
=(-1)^k\frac{\Gamma(1-a)}{\Gamma(1-a-k)},
\end{equation}
understood by continuity when necessary.

By Appendix~\ref{app:block} (see also \cite{Chihara}),
the spectral weights of $J_+$ at its first site
are given by \eqref{weightformula}, with
$h_L=(J_1\cdots J_L)^2$ and $P_{L+1}$, $P_L$
the characteristic polynomials of $J_+$ and $J_-$.

For the spectra \eqref{spectra}, we have
$\lambda_s=s$,
$P_{L+1}(x)=\prod_{k=0}^L(x-k)$ and
$P_L(x)=\prod_{k=1}^L(x-k+\dd)$.
Hence
\begin{align}
P'_{L+1}(s)
&=(-1)^{L-s}s!\,(L-s)!\,,\label{Pprime}\\
P_L(s)
&=\prod_{j=0}^{s-1}(j+\dd)
\prod_{j=1}^{L-s}(\dd-j)\notag\\
&=(-1)^{L-s}(\dd)_s(1-\dd)_{L-s}\,.
\label{PLs}
\end{align}
It follows that
\begin{equation}\label{PPprime}
\begin{split}
P_L(s)P'_{L+1}(s)
={}&(\dd)_s(1-\dd)_{L-s}\\
&\times s!\,(L-s)!>0,
\end{split}
\end{equation}
for $0<\dd<1$.
Using
$(\dd)_s=\Gamma(s+\dd)/\Gamma(\dd)$ and
$(1-\dd)_{L-s}
=\Gamma(L-s+1-\dd)/\Gamma(1-\dd)$
in \eqref{weightformula} gives the weights
\eqref{weights}.

\paragraph{Identification with the Hahn polynomials.}
The Hahn polynomials $Q_n(x;a,b,L)$
\cite{KLS} are orthogonal on $\{0,\dots,L\}$
with respect to the weight
\begin{equation}\label{hahnweight}
\binom{a+s}{s}\binom{b+L-s}{L-s}
=\frac{(a+1)_s(b+1)_{L-s}}{s!\,(L-s)!}.
\end{equation}
For the parameters
$(a,b)=(-L-1+\dd,-L-\dd)$,
the second identity in \eqref{pochhammer} gives
\begin{equation}\label{pochhahn}
\begin{gathered}
(-L+\dd)_s
=(-1)^s
\frac{\Gamma(L+1-\dd)}
{\Gamma(L+1-\dd-s)},\\
(-L+1-\dd)_{L-s}
=(-1)^{L-s}
\frac{\Gamma(L+\dd)}
{\Gamma(s+\dd)}.
\end{gathered}
\end{equation}
The Hahn weight is therefore proportional to
\begin{equation}
\frac{(-1)^L}
{\Gamma(s+\dd)\Gamma(L-s+1-\dd)\,
s!\,(L-s)!},
\end{equation}
which, after normalization, coincides with
\eqref{weights}.
This is the case $a,b<-L$ of Ref.~\cite{KLS},
in which the weight has constant sign and
can be normalized to give a positive measure.

A positive measure on $\{0,\dots,L\}$
determines a unique Jacobi matrix with positive
off-diagonal entries.
The matrix $J_+$ is therefore the Jacobi matrix
associated with these Hahn polynomials.

\paragraph{Recurrence coefficients.}
The monic Hahn polynomials $p_n(x)$ satisfy
the recurrence relation \cite{KLS}
\begin{equation}\label{hahnrec}
\begin{split}
x\,p_n(x)={}&p_{n+1}(x)
+(A_n+C_n)\,p_n(x)\\
&+A_{n-1}C_n\,p_{n-1}(x),
\end{split}
\end{equation}
where
\begin{align}
A_n&=
\frac{(n+a+b+1)(n+a+1)(L-n)}
{(2n+a+b+1)(2n+a+b+2)}\,,
\label{An}\\
C_n&=
\frac{n(n+a+b+L+1)(n+b)}
{(2n+a+b)(2n+a+b+1)}\,.
\label{Cn}
\end{align}
Comparing with \eqref{Prec}, we identify the
fields and squared couplings as
$B_n=A_n+C_n$ and $J_n^2=A_{n-1}C_n$.

With $a+b+1=-2L$, $a+1=-L+\dd$ and
$b=-L-\dd$, the factors $L-n$ cancel for
$0\le n\le L-1$, giving
\begin{equation}\label{ANCN}
\begin{split}
A_n&=
\frac{(2L-n)(L-n-\dd)}
{2(2L-2n-1)}\,,\\
C_n&=
\frac{n(L-n+\dd)}
{2(2L-2n+1)}\,.
\end{split}
\end{equation}
These expressions yield the fields and couplings
\eqref{Bn}--\eqref{Jn} along the arms.
In particular,
$A_{L-1}=(L+1)(1-\dd)/2$.

The coefficients at the hub require special
care. At $n=L$, both $A_L$ and $C_L$ in
\eqref{An}--\eqref{Cn} have the indeterminate
form $0/0$ for the chosen parameters.
To evaluate them, keep $a=-L-1+\dd$ fixed,
set $b=-L-\dd+\epsilon$, and let
$\epsilon\to0$.
The Hahn weights and the corresponding
recurrence coefficients are continuous
in this limit, since the limiting measure
is positive on its full support.

The factor $L-n$ in the numerator of $A_n$
gives $A_L=0$, whereas
\begin{equation}
C_L=
\lim_{\epsilon\to0}
\frac{L\epsilon(-\dd+\epsilon)}
{(-1+\epsilon)\epsilon}
=L\dd.
\end{equation}
Consequently,
\begin{equation}\label{hubfromhahn}
\begin{split}
B_L&=L\dd,\\
J_L^2&=A_{L-1}C_L
=\tfrac12\dd(1-\dd)L(L+1),
\end{split}
\end{equation}
as in \eqref{hub}.

The hub parameters can also be obtained
directly from the two spectra, without
taking a limit.
Since $J_-$ is obtained from $J_+$ by
removing its last row and column,
\begin{equation}\label{traces}
\begin{split}
\operatorname{tr}J_+
-\operatorname{tr}J_-&=B_L,\\
\operatorname{tr}(J_+^2)
-\operatorname{tr}(J_-^2)&=B_L^2+2J_L^2.
\end{split}
\end{equation}
Using the spectra \eqref{spectra}, we have
\begin{equation}\label{tracesvalues}
\begin{gathered}
\sum_{s=0}^Ls-\sum_{k=1}^L(k-\dd)=L\dd,\\
\sum_{k=1}^L\big[k^2-(k-\dd)^2\big]
=\dd L(L+1)-L\dd^2.
\end{gathered}
\end{equation}
Hence $B_L=L\dd$ and
\begin{equation}
\begin{split}
2J_L^2
&=\dd L(L+1)-L\dd^2-L^2\dd^2\\
&=\dd(1-\dd)L(L+1),
\end{split}
\end{equation}
in agreement with \eqref{hubfromhahn}.

\paragraph{The arm as a Hahn chain.}
We now show that $J_--(1-\dd)\id$ is the
Jacobi matrix of the Hahn polynomials
$Q_n(x;b,a,L-1)$, with the parameters $a$
and $b$ exchanged and $L-1$ in place of $L$.

A Jacobi matrix with positive off-diagonal
entries is determined by its spectrum and
its spectral weights at the first site.
The spectrum of $J_--(1-\dd)\id$ is
\begin{equation}\label{armspectrum}
\{k-\dd-(1-\dd)\}_{k=1}^L
=\{0,\dots,L-1\},
\end{equation}
which is the support of the Hahn polynomials
in question.
It remains to determine the spectral weights
$w^-_k$ of $J_-$ at the free end,
$k=1,\dots,L$.

The weight formula \eqref{weightformula}
cannot be used directly, since it would
require the spectrum of $J_-$ with its
last site removed.
Instead, we exploit the mirror symmetry
of the corresponding two-arm junction
$H_2$, a chain of $2L+1$ sites.

In the basis of symmetric and antisymmetric
states, $H_2$ has the two blocks $J_+$ and
$J_-$, so that its characteristic polynomial is
\begin{equation}\label{DH2}
\begin{split}
D(x)&=\det(x\id-H_2)\\
&=\det(x\id-J_+)\det(x\id-J_-)\\
&=P_{L+1}(x)P_L(x).
\end{split}
\end{equation}
Its spectrum is simple, since the spectra
of $J_+$ and $J_-$ strictly interlace.
By the weight formula for mirror-symmetric
chains, Eq.~\eqref{mirrorweights}, its
spectral weights at the first site are
\begin{equation}
W(\lambda)\propto\frac{1}{|D'(\lambda)|}.
\end{equation}
At an antisymmetric eigenvalue
$\mu_k=k-\dd$, the eigenvector of $H_2$
is obtained from that of $J_-$ using
the antisymmetric basis states $\ket{n}_-$.
Its component at the first site is
$1/\sqrt2$ times that of the eigenvector
of $J_-$, and hence
$W(\mu_k)=w^-_k/2$.

Since $P_L(\mu_k)=0$, we have
$D'(\mu_k)=P_{L+1}(\mu_k)P'_L(\mu_k)$,
with
\begin{align}
|P_{L+1}(\mu_k)|
&=\prod_{j=0}^{L}|k-\dd-j|\notag\\
&=(1-\dd)_k(\dd)_{L+1-k}\,,
\label{PLplus1mu}\\
|P'_L(\mu_k)|
&=\prod_{j\neq k}|k-j|\notag\\
&=(k-1)!\,(L-k)!\,.
\label{PLprimemu}
\end{align}
Setting $x=k-1$ gives
\begin{multline}\label{wminus}
w^-_{x+1}\propto
\frac{1}
{x!\,(L-1-x)!\,
\Gamma(x+2-\dd)\,\Gamma(L-x+\dd)}
\,,\\
x=0,\dots,L-1.
\end{multline}
At the symmetric eigenvalues, the same
argument recovers the weights of $J_+$.

The Hahn polynomials $Q_n(x;a',b',N)$
have the weight \cite{KLS}
\begin{equation}\label{hahnweight2}
\begin{split}
&\binom{a'+x}{x}
\binom{b'+N-x}{N-x}\\
&\qquad=
\frac{(a'+1)_x(b'+1)_{N-x}}
{x!\,(N-x)!}.
\end{split}
\end{equation}
For $N=L-1$, $a'=b=-L-\dd$ and
$b'=a=-L-1+\dd$, the identities
\eqref{pochhammer} give
\begin{equation}\label{pocharm}
\begin{gathered}
(1-L-\dd)_x
=(-1)^x
\frac{\Gamma(L+\dd)}
{\Gamma(L+\dd-x)},\\
(-L+\dd)_{L-1-x}
=(-1)^{L-1-x}
\frac{\Gamma(L+1-\dd)}
{\Gamma(x+2-\dd)}.
\end{gathered}
\end{equation}
The resulting weight is proportional to
\begin{equation}
\frac{(-1)^{L-1}}
{x!\,(L-1-x)!\,
\Gamma(L+\dd-x)\,\Gamma(x+2-\dd)},
\end{equation}
and coincides, after normalization, with
\eqref{wminus}.
It has constant sign since $a',b'<-N$.

The spectra and spectral weights agree.
We conclude that $J_--(1-\dd)\id$ is
the Jacobi matrix of the Hahn polynomials
$Q_n(x;b,a,L-1)$.

\paragraph{Junctions without a hub.}
We finally derive the couplings and fields
of the junctions of Sec.~\ref{sec:nohub}.
Unlike the preceding construction, the two
effective chains $\mathcal J_+$ and
$\mathcal J_-$ have the same dimension and
differ by a rank-one perturbation,
Eq.~\eqref{rankone}.

Since the perturbation acts on the last
site, the inverse spectral problem is
naturally formulated in terms of the
spectral weights at that site.
A chain read from its last site is again
described by a Jacobi matrix, and its
spectrum and spectral weights there
determine all its coefficients.

Let
$u_s=|\langle L-1|\mu_s\rangle|^2$
be the spectral weights of the last site
of $\mathcal J_-$.
They are positive, since every eigenvector
of a Jacobi matrix with nonzero couplings
has a nonzero component at either end
(Appendix~\ref{app:block}).

Expanding the resolvent in the eigenbasis
of $\mathcal J_-$ gives
\begin{equation}\label{resolvent}
\begin{split}
F(z)&\equiv
\bra{L-1}(\mathcal J_--z\id)^{-1}
\ket{L-1}\\
&=\sum_s\frac{u_s}{\mu_s-z}.
\end{split}
\end{equation}
By the matrix determinant lemma,
\begin{equation}\label{detlemma}
\det(A+g\,ee^{\mathsf T})
=\det A\,(1+g\,e^{\mathsf T}A^{-1}e),
\end{equation}
with $A=\mathcal J_--z\id$,
$e=\ket{L-1}$ and $g=mJ_K$, we obtain
\begin{equation}
\begin{split}
\det(\mathcal J_+-z\id)
={}&\det(\mathcal J_--z\id)\\
&\times\big(1+mJ_K F(z)\big).
\end{split}
\end{equation}
Equivalently,
\begin{equation}\label{secular}
1+mJ_K\sum_{s=1}^L\frac{u_s}{\mu_s-z}
=\frac{\prod_k(\lambda_k-z)}
{\prod_k(\mu_k-z)}.
\end{equation}
Comparing the coefficients of
$(\mu_s-z)^{-1}$ at $z=\mu_s$, we find
\begin{equation}\label{residues}
\begin{split}
mJ_K\,u_s
&=\frac{\prod_k(\lambda_k-\mu_s)}
{\prod_{k\neq s}(\mu_k-\mu_s)}\\
&=\dd\,
\frac{(1-\dd)_{s-1}(1+\dd)_{L-s}}
{(s-1)!\,(L-s)!}>0,
\end{split}
\end{equation}
where we have used the spectra
\eqref{nohubspectra}.

With $x=s-1$ and $N=L-1$, the weights are
therefore proportional to
\begin{equation}\label{nohubweights}
\begin{split}
&\frac{(1-\dd)_x(1+\dd)_{N-x}}
{x!\,(N-x)!}\\
&\qquad=
\binom{x-\dd}{x}
\binom{N-x+\dd}{N-x},
\end{split}
\end{equation}
which is the weight of the Hahn polynomials
$Q_n(x;-\dd,\dd,N)$ \cite{KLS}.

In contrast to the junctions with a hub,
we are now in the usual Hahn orthogonality
domain, with both parameters larger than
$-1$ and a positive weight.
Since the spectrum of $\mathcal J_-$ is
$\{x+1-\dd\}_{x=0}^{N}$, the matrix
$\mathcal J_-$, with its sites numbered
from the last one, is the Jacobi matrix
of these Hahn polynomials plus
$(1-\dd)\id$.

For the parameters $(-\dd,\dd)$, the
coefficients \eqref{An}--\eqref{Cn},
with $N=L-1$ in place of $L$, become
\begin{equation}\label{nohubAC}
\begin{gathered}
A_n=
\frac{(n+1-\dd)(N-n)}
{2(2n+1)},\\
C_n=
\frac{(n+N+1)(n+\dd)}
{2(2n+1)}
\quad(n\ge1),\qquad C_0=0.
\end{gathered}
\end{equation}
The value $C_0=0$ is understood as the
boundary coefficient of the recurrence.

With $n$ counted from the last site,
the diagonal entries are
\begin{equation}
A_0=\frac{(1-\dd)(L-1)}2
\end{equation}
and
\begin{equation}
A_n+C_n=\frac{L-1+\dd}{2},
\qquad n\ge1.
\end{equation}
The squared off-diagonal entries are
\begin{equation}\label{nohuboff}
A_{n-1}C_n
=\frac{(n^2-\dd^2)(L^2-n^2)}
{4(4n^2-1)},
\qquad 1\le n\le L-1.
\end{equation}
Reversing the labelling of the sites,
so that $n=0$ is again the free end as
in Sec.~\ref{sec:junctions}, gives the
couplings \eqref{nohubJ}.

Adding $(1-\dd)\id$ to the Jacobi matrix
gives the fields of $\mathcal J_-$:
$(L+1-\dd)/2$ on every site except the
last, and $(1-\dd)(L+1)/2$ on the last.
The physical field on the last site
of each arm is that of $\mathcal J_-$
plus $J_K$.

Removing the uniform field
$(L+1-\dd)/2$ and using $J_K=L\dd/m$
from \eqref{JK}, we obtain
\begin{equation}
B_{L-1}
=-\frac{L\dd}{2}+\frac{L\dd}{m}
=-\frac{(m-2)L\dd}{2m},
\end{equation}
in agreement with \eqref{nohubB}.
The fields on all the other sites vanish.

\section{Phase matching and selective multiports}
\label{app:rotation}

\paragraph{Phase matching.}
We show that the product $G_{-\Delta}V$ of
Sec.~\ref{sec:attain} is, up to a global phase,
a rotation of the Bloch sphere by
$4\tilde\vartheta$, with $\tilde\vartheta$
given by \eqref{thetatilde}, and that its
powers take $\ket{t_1}$ to $\ket{\mathrm W_m}$
under the condition \eqref{thetamatch}.

In the plane \eqref{Wplane}, let
\begin{equation}\label{Sigmas}
\Sigma_{\mathrm W}=2P-\id,\qquad
\Sigma_1=2E_1-\id,
\end{equation}
where $\id$ denotes the identity on this plane.
These operators play the role of Pauli matrices
along the Bloch axes of $\ket{\mathrm W_m}$
and $\ket{t_1}$, respectively:
both square to $\id$ and have zero trace.

Up to global phases, the period
$V=\e^{-\ii\Delta P}$ and the gate
$G_{-\Delta}=\e^{-\ii\Delta E_1}$ are
\begin{equation}\label{tworotations}
\begin{split}
\e^{-\ii(\Delta/2)\Sigma_{\mathrm W}}
&=\cos\tfrac\Delta2\,\id
-\ii\sin\tfrac\Delta2\,\Sigma_{\mathrm W},\\
\e^{-\ii(\Delta/2)\Sigma_1}
&=\cos\tfrac\Delta2\,\id
-\ii\sin\tfrac\Delta2\,\Sigma_1,
\end{split}
\end{equation}
which are rotations of the Bloch sphere by
the angle $\Delta$ about the two axes.
Their product is a rotation whose angle
$\gamma$ is determined by its trace,
$2\cos(\gamma/2)$.

Using $\operatorname{tr}\Sigma_{\mathrm W}
=\operatorname{tr}\Sigma_1=0$ and
\begin{equation}
\begin{split}
\operatorname{tr}(\Sigma_{\mathrm W}\Sigma_1)
&=4|\langle t_1|\mathrm W_m\rangle|^2-2\\
&=4\sin^2\vartheta-2,
\end{split}
\end{equation}
we obtain
\begin{equation}
\begin{split}
\cos\frac\gamma2
&=1-2\sin^2\frac\Delta2\,\sin^2\vartheta\\
&=\cos2\tilde\vartheta,
\end{split}
\end{equation}
so that $\gamma=4\tilde\vartheta$.

The state reached after $k$ steps can also
be determined from this trace.
Let
\begin{equation}\label{Sdef}
S=\e^{\ii\Delta}G_{-\Delta}V
\end{equation}
be the product of the two rotations
\eqref{tworotations}.
On the plane, it has determinant one
and trace $2\cos2\tilde\vartheta$.
By the Cayley--Hamilton theorem,
\begin{equation}
S^2-2\cos2\tilde\vartheta\,S+\id=0.
\end{equation}
The normalized state in the plane orthogonal
to $\ket{\mathrm W_m}$ is
\begin{equation}
\ket{\mathrm W_\perp}
=\cos\vartheta\ket{t_1}
-\sin\vartheta\ket{\mathrm W'}.
\end{equation}
The amplitudes
$\psi^\perp_k=\bra{\mathrm W_\perp}
S^k\ket{t_1}$ therefore satisfy
\begin{equation}\label{psiperprec}
\psi^\perp_{k+2}
=2\cos2\tilde\vartheta\,\psi^\perp_{k+1}
-\psi^\perp_k.
\end{equation}

The first two amplitudes determine the
solution of this recurrence.
We have $\psi^\perp_0=\cos\vartheta$.
Using
\begin{equation}
V\ket{t_1}
=\ket{t_1}
+(\e^{-\ii\Delta}-1)
\sin\vartheta\ket{\mathrm W_m},
\end{equation}
and applying $G_{-\Delta}$, we obtain
\begin{equation}
\begin{split}
\psi^\perp_1
&=\cos\vartheta
\left[1-4\sin^2\frac\Delta2
\sin^2\vartheta\right]\\
&=\cos\vartheta
\left(2\cos2\tilde\vartheta-1\right).
\end{split}
\end{equation}
The solution of \eqref{psiperprec} with
these initial values is
\begin{equation}\label{psiperp}
\psi^\perp_k
=\cos\vartheta\,
\frac{\cos\big((2k+1)\tilde\vartheta\big)}
{\cos\tilde\vartheta}.
\end{equation}
The component orthogonal to
$\ket{\mathrm W_m}$ thus vanishes when
$(2k+1)\tilde\vartheta=\pi/2$.
Under this condition, the state
\begin{equation}
(G_{-\Delta}V)^k\ket{t_1}
=\e^{-\ii k\Delta}S^k\ket{t_1}
\end{equation}
coincides with $\ket{\mathrm W_m}$
up to a global phase.
This establishes the phase-matching
condition \eqref{thetamatch}.

\paragraph{Gates on a subset of the ends.}
The rotation angle \eqref{selgamma} of
Sec.~\ref{sec:selective} follows from
the same trace calculation.

In the plane of $\ket{\mathrm W_S}$ and
$\ket{\mathrm W_{\bar S}}$, let
$\Sigma_S=2P_S-\id$, with $\id$ the
identity on this plane.
After removal of the global phase
$\e^{\ii(\varphi-\Delta)/2}$,
the period followed by the gates
$\e^{\ii\varphi E_S}$ acts there as
\begin{equation}\label{selrot}
\e^{\ii(\varphi/2)\Sigma_S}\,
\e^{-\ii(\Delta/2)\Sigma_{\mathrm W}},
\end{equation}
a rotation by $\Delta$ about the axis
of $\ket{\mathrm W_m}$ followed by a
rotation by $-\varphi$ about that of
$\ket{\mathrm W_S}$.

Since
\begin{equation}\label{trSW}
\begin{split}
\operatorname{tr}(\Sigma_S\Sigma_{\mathrm W})
&=4|\langle\mathrm W_S|\mathrm W_m\rangle|^2-2\\
&=-2\cos2\vartheta_r,
\end{split}
\end{equation}
half the trace of \eqref{selrot} is
\begin{equation}
\cos\frac\Delta2\cos\frac\varphi2
-\cos2\vartheta_r
\sin\frac\Delta2\sin\frac\varphi2,
\end{equation}
which gives Eq.~\eqref{selgamma}.

\paragraph{Selective W states on three- and four-arm junctions.}
We give here the explicit phase sequences
for the three-period programs of
Sec.~\ref{sec:selective} and prove that
two periods do not suffice on the
corresponding junctions.

A period adds the same number,
\begin{equation}
\frac{\e^{-\ii\Delta}-1}{m}\sum_l x_l,
\end{equation}
to the amplitudes $x_j$ of all the ends.
If an end $e$ is left empty after this
period, the added number must be $-x_e$,
and the amplitudes of the other ends
become $x_j-x_e$.

On the two junctions considered here,
the first period gives every end the
population $1/m$.
Let $x_j$, with $|x_j|=1/\sqrt m$,
be the amplitudes after the gates
that follow the first period, and
$\psi_j$ the amplitudes after the
second period.

\emph{Four arms.}
For $m=4$ and $\dd=1/2$, a W state on
ends $1$, $2$ and $3$ requires the
fourth end to be empty, that is,
\begin{equation}\label{fourempty}
x_1+x_2+x_3=x_4,
\end{equation}
and then $\psi_j=x_j-x_4$ for $j=1,2,3$.
Since $|x_j|=1/2$, the conditions
$|\psi_j|^2=1/3$ give
\begin{equation}\label{fourphases}
x_j\bar x_4
=\frac1{12}\pm\frac{\ii\sqrt2}{6},
\qquad j=1,2,3.
\end{equation}
By Eq.~\eqref{fourempty}, these three
numbers must add up to $|x_4|^2=1/4$,
which is real.
However, three imaginary parts equal
to $\pm\sqrt2/6$ cannot cancel.
Two periods therefore cannot generate
a balanced W state on three of the
four ends.

Three periods suffice.
After the first period, apply the phases
$\pi+\arccos(1/3)$ on the launching
end and $\pi$ on the fourth end.
After the second period, apply the phases
$\pi$ and $\pi-\arccos(1/3)$ on these
same two ends, respectively.
All other phase gates are the identity.
After the third period, the fourth end
is empty, and the excitation is shared
equally among the other three ends,
with equal phases.

\emph{Three arms.}
For $m=3$ and $\dd=1/3$, we have
$\e^{-\ii\Delta}-1
=\sqrt3\,\e^{-5\pi\ii/6}$.
The third end is empty after the second
period when
\begin{equation}\label{threeempty}
x_1+x_2=\e^{-\ii\pi/3}x_3,
\end{equation}
and then $\psi_j=x_j-x_3$ for $j=1,2$.
Since $x_1$, $x_2$ and their sum have
the same modulus, the angle between
$x_1$ and $x_2$ is $2\pi/3$.
Equation \eqref{threeempty} then implies
that one of them equals $x_3$ and the
other equals $\e^{-2\pi\ii/3}x_3$.

Consequently, one of the amplitudes
$\psi_1$ and $\psi_2$ vanishes, and
the excitation is entirely localized
on one end.
Launched from end $1$, it has either
returned to that end or been routed
to end $2$ (Sec.~\ref{sec:route}).
Two periods therefore cannot generate
a Bell pair on two of the three ends.

Three periods suffice.
After the first period, apply the phase
$\pi/6+\arcsin(1/4)$ on the launching end.
After the second period, apply the phases
$\pi/2-\arcsin(1/4)$ on the launching end
and $2\pi/3$ on the other end of the pair.
All other phase gates are the identity.
After the third period, the excitation
is shared equally between the two chosen
ends, yielding a Bell pair up to local
phases.

\section{Numerical methods}\label{app:num}

The calculations described below, the checks
of the statements of the paper and the figures
use Python scripts written with AI assistance
(see the AI Use Disclosure); the scripts are
deposited as stated under Data availability.

\paragraph{Ideal output.}
For a single revival period, the ideal output
\begin{equation}\label{psiT}
\ket{\psi_T}=\e^{-\ii TH}\ket{0^{(1)}}
\end{equation}
is computed by exact diagonalization of the
one-excitation Hamiltonian.
For the ideal revivals studied in this paper,
the largest amplitude on the sites other than
the ends, $\max_{n\ne t_1,\dots,t_m}|\langle n|\psi_T\rangle|$,
is below $10^{-13}$, at the level of rounding
errors.

The robustness of the output is measured by
the fidelity
$F=|\langle\psi_T|\psi\rangle|^2$
of the actual output $\ket{\psi}$ with the
ideal output $\ket{\psi_T}$.
We first describe the calculations for the
two $\mathrm W_3$ junctions of Sec.~\ref{sec:hahn}:
$m=3$, $\dd=1/3$ and $L=2$ or $3$
($7$ and $10$ qubits, respectively).
For protocols with several periods, the
reference state is the ideal output of the
complete sequence of periods and phase gates.

\paragraph{Disorder.}
Every coupling is multiplied by $1+\epsilon$,
and every field is shifted by $\zeta J_{\max}$,
where $\epsilon$ and $\zeta$ are independent
Gaussian variables of zero mean and standard
deviation $\sigma$, drawn independently for
each coupling and each field.
With $H'$ the disordered Hamiltonian, the
fidelity
\begin{equation}\label{Fdisorder}
F=|\langle\psi_T|
\e^{-\ii TH'}\ket{0^{(1)}}\rangle|^2
\end{equation}
is averaged over $4000$ realizations.
The standard error of the mean is below
$10^{-3}$ at $\sigma=0.05$ and below
$4\times10^{-3}$ at $\sigma=0.1$ and $0.2$.

\paragraph{Timing.}
The evolution is stopped at $T(1+\tau)$
instead of $T$, where $\tau$ is the relative
timing error.
The fidelity is
\begin{equation}\label{Ftiming}
F=|\langle\psi_T|
\e^{-\ii T(1+\tau)H}\ket{0^{(1)}}\rangle|^2.
\end{equation}

\paragraph{Dephasing and relaxation.}
Independent pure dephasing on every site is
described by the master equation
\begin{equation}\label{lindblad}
\begin{split}
\dot\rho={}&-\ii[H,\rho]\\
&+\gamma\sum_j
\Big(P_j\rho P_j-\tfrac12\{P_j,\rho\}\Big),
\end{split}
\end{equation}
where $P_j=\ket j\bra j$.
The dissipative term causes the coherences
$\rho_{ij}$, $i\neq j$, to decay at rate
$\gamma$, while leaving the populations
unchanged.

With this convention, the coherence of an
individual qubit decays at rate $\gamma/2$.
Thus $1/\gamma$, the dephasing time of the
coherences between sites, is half of the
single-qubit dephasing time
$T_\phi=2/\gamma$.

The dissipator conserves the number of
excitations, so the one-excitation sector
is closed and $\rho$ is a matrix of the
same size as $H$.
The fidelity
$F=\langle\psi_T|\rho(T)|\psi_T\rangle$
is obtained by exponentiating the
Liouvillian associated with
\eqref{lindblad}.

Relaxation at the same rate $1/T_1$ on
every site transfers population from the
one-excitation sector to the vacuum,
which has no overlap with $\ket{\psi_T}$.
Within the one-excitation sector, the
relaxation term is simply $-\rho/T_1$.
It therefore multiplies the density
matrix obtained in the absence of
relaxation by $\e^{-t/T_1}$, and hence
multiplies the fidelity by the same
factor.
Here $t$ is the total evolution time:
$T$ for a single period or $2T$ for
the protocols with two periods.

\paragraph{Protocols with two periods.}
For the protocols of Sec.~\ref{sec:attain}
with $m=5$ and $9$ arms
($\dd=1/2$, $L=2$, and a phase gate on
the launching end after the first period),
the same realization of static disorder
is used during both periods.
For timing errors, both periods last
$T(1+\tau)$.
For dephasing, the master equation
\eqref{lindblad} is applied during both
periods, with the phase gate acting on
the density matrix in between.
The parameter $\gamma T$ refers to
one period.

In each case, the fidelity is calculated
with respect to the ideal output of
the complete protocol.
The disorder realizations for these
protocols are drawn after those for
the $\mathrm W_3$ junctions.
The results are collected in
Table~\ref{tabS1} and Fig.~\ref{figS3}.

The values quoted in Sec.~\ref{sec:attain}
for the phase-matched protocol with
$m=5$ and $L=2$ are obtained in the same
way, using the value $\dd\simeq0.243$
determined by \eqref{phasematching},
and the phase $-\Delta$ on the launching
end after the first period.
For this protocol, $4000$ disorder
realizations are drawn from a separate
random number generator.

\paragraph{Selective multiports.}
For the Bell pair of Sec.~\ref{sec:selective}
on the junction with four arms
($\dd=1/2$, $L=2$), the phase $\pi/2$
is applied to the two chosen ends after
the first period.
The fidelities are calculated as for
the preceding two-period protocols,
with $4000$ disorder realizations
drawn from a separate random number
generator.

\paragraph{Echo.}
For the sequences of Sec.~\ref{sec:robustness}
with $L=2$, every period lasts $T(1+\tau)$,
with $\tau=1\%$, $2\%$ and $5\%$.
A common coupling error is modelled by
multiplying all the couplings by $1.05$,
while leaving the fields unchanged.
The hub detuning is modelled by shifting
the field of the hub by $0.03J_{\max}$.
Static disorder is introduced as in
Table~\ref{tabS1}, with $\sigma=0.05$,
and the fidelity is averaged over
$500$ realizations.
For each sequence, the fidelity is
calculated with respect to its ideal
output.

At small dephasing rates, the infidelity
due to dephasing is linear in $\gamma$.
Writing this contribution as
\begin{equation}
1-F_{\mathrm{deph}}=a\gamma+O(\gamma^2),
\end{equation}
the coefficient $a$ has dimensions of
time and depends on the protocol.

Let $a_{\mathrm{long}}$ and
$a_{\mathrm{short}}$ be the corresponding
coefficients for the longer and shorter
protocols, and let $F_{\mathrm{long}}^{(\tau)}$
and $F_{\mathrm{short}}^{(\tau)}$ be their
fidelities in the presence of a timing
error alone.
Balancing the gain in timing fidelity
against the additional dephasing loss
gives the estimate
\begin{equation}
\frac1{\gamma_{\mathrm c}}
=
\frac{a_{\mathrm{long}}-a_{\mathrm{short}}}
{F_{\mathrm{long}}^{(\tau)}
-F_{\mathrm{short}}^{(\tau)}}.
\end{equation}
The longer sequence is advantageous
when the dephasing time $1/\gamma$
exceeds this threshold, within the
first-order estimate.

The phases of the three-period sequence
for $m=5$ were found by least-squares
optimization, imposing equal target
populations of $1/5$ and the cancellation
of leakage at first order in the timing
error.
The resulting phases are given in
Sec.~\ref{sec:robustness}.

\paragraph{Physical and virtual phase gates.}
For the protocols of Sec.~\ref{sec:attain}
with $m=5$ and $9$ ($L=2$), the phase
gate on the launching end is replaced
by the evolution under $H-\Omega E_1$
during the rectangular pulse of duration
$t_p=\varphi/\Omega$ between the two
periods.
The fidelity is calculated with respect
to the ideal output obtained with
instantaneous phase gates.

For the parametric realization, let $D$
denote the accumulated layer of phase
gates, with diagonal entries
$\e^{\ii\Phi_j}$ on the ends and unity
on the other sites.
The Hamiltonian for each subsequent
period is then $D^\dagger H D$, as in
Eq.~\eqref{frame}.
Its matrix elements are
\begin{equation}
(D^\dagger H D)_{ij}
=\e^{\ii(\Phi_j-\Phi_i)}H_{ij},
\end{equation}
where $\Phi_j=0$ on the intermediate
sites.
After each phase update, the accumulated
phases determine the coupling phases
for the next period.
The output, including the final
accumulated layer of phase gates, is
compared with that of the corresponding
protocol with instantaneous gates.

\end{document}